\documentclass[11pt,letterpaper]{article}
\usepackage[margin=1in]{geometry}
\usepackage{amsmath,amsthm,amssymb,mathtools}
\usepackage[utf8]{inputenc}
\usepackage{graphicx}
\usepackage[dvipsnames,svgnames]{xcolor}
\usepackage{algorithm,algpseudocode,float}
\usepackage{tikz}
\usetikzlibrary{arrows,calc}
\tikzset{>=stealth}
\usepackage{array,booktabs,longtable,tabularx,calc}
\usepackage{enumitem}
\usepackage{microtype}
\usepackage{hyperref}
\usepackage{bookmark}
\usepackage{cleveref}
\usepackage{comment}
\usepackage{authblk}

\usepackage{tikz}
\usetikzlibrary{arrows,calc}
\definecolor{qhtink}{HTML}{152C43}
\definecolor{qhtteal}{HTML}{007F78}
\definecolor{qhtviolet}{HTML}{7964B8}
\definecolor{qhtblue}{HTML}{3975BC}
\definecolor{qhtochre}{HTML}{BD8628}
\definecolor{qhtcoral}{HTML}{C7475A}
\definecolor{qhtrule}{HTML}{CAD5DF}
\definecolor{qhtpale}{HTML}{F5F8FB}
\usepackage{array,booktabs,longtable,tabularx,calc}

\hypersetup{colorlinks=true,linkcolor=blue,citecolor=Blue,urlcolor=blue,
  pdftitle={Efficient Quantum Hermite Basis Synthesis via Circular Modes and SU(2) Oscillator Symmetry},
  pdfpagemode=UseNone}
  
\theoremstyle{plain}
\newtheorem{theorem}{Theorem}
\newtheorem{lemma}{Lemma}
\newtheorem{corollary}{Corollary}
\newtheorem{proposition}{Proposition}
\newtheorem{remark}{Remark}

\newtheorem*{claim*}{Claim}
\newtheorem*{fact}{Fact}
\theoremstyle{definition}
\newtheorem{definition}{Definition}
\theoremstyle{plain}

\numberwithin{equation}{section}
\setlist{itemsep=2pt,topsep=4pt}
\providecommand{\tightlist}{\setlength{\itemsep}{0pt}\setlength{\parskip}{0pt}}

\Crefname{appendix}{Appendix}{Appendices}
\Crefname{equation}{Eq.}{Eqs.}
\Crefname{claim}{Claim}{Claims}

\title{Efficient Quantum Hermite Transform via Circular Modes}
\author[1]{Chaowen Guan}
\author[2]{Akshit Katiyar}
\author[3]{Shengqiao Luo}
\affil[1]{Department of Computer Science, University of Cincinnati, OH, USA\vspace{2pt}}
\affil[2]{Department of Computer Science, Pennsylvania State University, University Park\vspace{2pt}}
\affil[3]{Department of Computer Science, University of Oxford, UK\vspace{2pt}}
\date{}
\begin{document}
\maketitle
\begin{abstract}
We use the circular modes of the two dimensional isotropic harmonic oscillator to construct a quantum Hermite transform (QHT). For \(N\ge2\) and \(0<\epsilon\le1/10\), the circuit coherently synthesizes the sampled Hermite expansion of any normalized superposition of the first \(N\) degree labels. The joint output is within norm distance \(\epsilon\) of the sampled expansion tensored with the all zero state of the auxiliary registers. A uniform grid with \(M=2^m\) points per coordinate suffices for \(M=\Theta(N+\log(N/\epsilon))\). On this grid, the circuit uses \(\widetilde O((\log N+\log(1/\epsilon))^3)\) two qubit gates and \(O((\log N+\log(1/\epsilon))^2)\) ancilla qubits. For \(N>\log(1/\epsilon)\) this sufficient grid is linear in \(N\), whereas the sufficient grid reported by Jain et al.\ scales as \(\Theta(N^{9/4}\epsilon^{-13/4})\). An annular proposal and coherent rejection sampling prepare a circular mode on the Cartesian grid. Phase estimation of angular rotations erases the degree label coherently. A fixed mode mixer converts the circular mode to a Cartesian Hermite state and a ground state factor, which the circuit unprepares.
\end{abstract}
\clearpage
\begingroup
\fontsize{10}{11.5}\selectfont
\tableofcontents
\endgroup
\clearpage

\section{Introduction}\label{sec:introduction}
\label{problem-notation-and-the-physically-realizable-target}

Hermite functions provide the energy eigenbasis of the quantum harmonic oscillator. 
Oscillator evolution is diagonal in this basis, whereas position amplitudes describe the spatial profile of a state. A quantum Hermite transform connects these descriptions by converting amplitudes stored in a degree register into amplitudes on a position grid. 
The essential requirement is coherence. 
The transformation must act on arbitrary superpositions of degrees and erase auxiliary degree information without measurement.

The physical starting point is the two dimensional isotropic oscillator. Adding a second oscillator in its ground state embeds each one mode Hermite state into this larger system. At fixed total occupation \(q\), the Cartesian and circular Fock bases span the same \((q+1)\)-dimensional energy eigenspace. 
Schwinger's construction identifies this space with the spin \(q/2\) representation of \(SU(2)\)~\cite{schwinger1952angular}. 
Bilinear couplings that exchange excitations between the modes generate these rotations. Lossless beam splitters provide their standard quantum optical realization~\cite{campos1989beam}. In particular, balanced mixing with suitable relative phases converts Cartesian oscillator states into circular modes~\cite{hu2010laguerre}.

The same transverse profiles occur as the Hermite Gaussian and Laguerre Gaussian modes of paraxial optics. 
Circular modes have a definite orbital angular momentum~\cite{allen1992orbital,nienhuis1993paraxial} and astigmatic mode converters implement the corresponding basis change using cylindrical lenses and relative Gouy phases~\cite{beijersbergen1993astigmatic}.

This established mode conversion physics motivates the algorithmic question addressed in this work: can the two mode \(SU(2)\) symmetry be exploited to implement the QHT coherently, using circular modes as an intermediate representation and uncomputing the degree label without measurement? More specifically, can this approach prepare the sampled Hermite states with a uniform full state error guarantee for arbitrary superpositions of degrees, on a small position grid, while retaining polylogarithmic gate and ancilla costs?

The ordinary creation operator recurrence prepares the $n$th Hermite state by $n$ successive raising steps. Such a sequential construction has a cost that grows with the degree; see, for example, the raising-operation approach in~\cite{somma2015simulations}. We instead use the two-mode oscillator symmetry to express the relevant amplitude as a Gaussian times the single monomial $(x-iy)^n$. Its magnitude and phase can be evaluated using arithmetic on the binary encoding of $n$.

\paragraph{Problem Statement.}
The normalized physicists' Hermite function is
\[
\psi_n(x)=\frac{H_n(x)e^{-x^2/2}}{\pi^{1/4}\sqrt{2^n n!}}.
\]

If \(|x\rangle\) denotes
the generalized position eigenstate, the corresponding normalized
continuum oscillator state is

\[
|\psi_n\rangle
:=\int_{\mathbb R}\psi_n(x)|x\rangle\,dx,
\qquad
\langle x|\psi_n\rangle=\psi_n(x).
\]

Throughout, \(A\) and \(B\) are system labels, used for both continuum
oscillator modes and their discretized representations on an \(M\)-point grid. In particular,
\(|\psi_n\rangle_A\) and \(|\psi_n\rangle_B\) denote continuum states of
the two systems. Hats distinguish continuum canonical operators from
their barred finite grid versions.

To specify the discretization, let \(M=2^m\) and define

\[
h=\sqrt{\frac{2\pi}{M}},\qquad x_j=jh,\qquad y_k=kh,
\qquad j,k=-\frac M2,\ldots,\frac M2-1.
\]

Write $\mathcal I_M=\{-M/2,\ldots,M/2-1\}$. We use the notation
of~\cite[Eqs.~(52)--(53)]{iyer2026sun}, with our grid size $M$
corresponding to $L$ there:
\begin{equation}\label{eq:finite-oscillator}
 \overline{\mathrm{H}}=\frac12(\overline{x}^{2}+\overline{p}^{2}),\qquad
 \overline{x}=h\,\operatorname{diag}_{j\in\mathcal I_M}(j),\qquad
 \overline{p}=F^{-1}\overline{x}F.
\end{equation}
We fix $(F)_{rj}=M^{-1/2}e^{-2\pi i rj/M}$ for the centered Fourier
transform. 
The transform target is defined by samples of the continuum Hermite
functions; we do not identify those samples with exact eigenvectors of
$\overline{\mathrm{H}}$. Define the Hermite Quantum State in register $A$ as

\begin{equation}
|\Psi_n^{(M)}\rangle_A
=\sqrt h\sum_{j=-M/2}^{M/2-1}\psi_n(x_j)|j\rangle_A.
\label{qs:hermite}
\end{equation}

Our goal is to implement, approximately and coherently, the map
$|n\rangle_D\mapsto|\Psi_n^{(M)}\rangle_A$ for $0\le n<N$.
Write

\begin{equation}
\Phi_{M,N}|n\rangle_D=|\Psi_n^{(M)}\rangle_A.
\label{qht}
\end{equation}

For coefficients satisfying \(\sum_{n=0}^{N-1}|\alpha_n|^2=1\), let
\(f(x)=\sum_{n=0}^{N-1}\alpha_n\psi_n(x)\). Then
\[
\begin{aligned}
\Phi_{M,N}\left(\sum_{n=0}^{N-1}\alpha_n|n\rangle_D\right)
=\sum_{n=0}^{N-1}\alpha_n|\Psi_n^{(M)}\rangle_A
=\sqrt h\sum_{j\in\mathcal I_M}f(x_j)|j\rangle_A.
\end{aligned}
\]
Thus the input amplitudes are Hermite coefficients, while the output
amplitudes sample the function obtained from their Hermite expansion.
Mathematically, this is \emph{Hermite basis synthesis}. The reverse
continuum operation, \emph{Hermite analysis}, recovers the coefficients
\(\alpha_n=\int_{\mathbb R}\overline{\psi_n(x)}f(x)\,dx\).
Following the terminology and forward-map convention of
Jain et al.~\cite[Sec.~1.1, Eq.~(3)]{jain2025hermite}, we call this
coherent synthesis task the \emph{quantum Hermite transform (QHT)}.

The map \(\Phi_{M,N}\) acts from the \(N\)-dimensional subspace
spanned by \(\{|n\rangle_D:0\le n<N\}\) to the \(M\)-dimensional
position register \(A\). Its columns need not be exactly orthonormal at finite \(M\), so the requested implementation is approximate. The error is measured directly against
\(\Phi_{M,N}|\alpha\rangle_D\), uniformly over normalized inputs,
including the return of all auxiliary registers to zero.
The sampling estimate in Section~\ref{qht-sampling} controls the
deviation from orthonormality.

\paragraph{Main result (informal).}
The circular mode identity is an exact continuum relation, but it is not by itself a digital state preparation algorithm. Its usefulness comes from separating the target amplitude into a radial magnitude and an angular phase. With the conventions of
\Cref{qht-lemma1,qht-lemma-recurrence}, let
\[
 S=\frac12(a_A^\dagger a_B+a_B^\dagger a_A),
 \qquad G=e^{-i\pi S/2}.
\]
The balanced two mode \(\mathrm{SU}(2)\) mixer satisfies
\[
 G\bigl(|\psi_n\rangle_A|\psi_0\rangle_B\bigr)
 =|\chi_n\rangle_{AB},
 \qquad
 \chi_n(x,y)=
 \frac{(x-iy)^n}{\sqrt{\pi n!}}\,
 e^{-(x^2+y^2)/2}.
\]
In polar coordinates, \(x-iy=re^{-i\theta}\), so the angular factor is \(e^{-in\theta}\). Since \(L_z=-i\partial_\theta\), the circular state carries the degree as angular momentum:
\[
 L_z|\chi_n\rangle_{AB}=-n|\chi_n\rangle_{AB},
 \qquad
 J|\chi_n\rangle_{AB}=\frac n2|\chi_n\rangle_{AB},
 \qquad J:=-\frac12L_z,
\]
as proved in \Cref{qht-lemma2}. The generators have distinct roles: \(S\) mixes the two oscillator modes, whereas \(L_z\) generates spatial rotations in the \((x,y)\) plane. The monomial form makes the radial magnitude and angular phase computable by reversible finite precision arithmetic from the degree and grid coordinate registers.

A preparation algorithm must still load the corresponding amplitudes on a finite grid. Using the notation introduced in \Cref{sampled-circular-states}, write \(f_{n,j,k}=\sqrt{w_{n,j,k}}e^{-in\theta_{jk}}\). We construct a radial proposal on the Cartesian grid whose accepted weights \(P_n(j,k)\) obey
\[
 w_{n,j,k}\le C_*P_n(j,k)
\]
uniformly for \(n<N\) and \((j,k)\in\mathcal I_M^2\) (\Cref{qht-lemma4a}). Its band, column, and row amplitudes are loaded coherently using circle area prefix sums and exact integer interval counts. A controlled acceptance rotation corrects the proposal magnitude, while a controlled phase supplies \(e^{-in\theta_{jk}}\). On the successful component the cancellation is
\[
 \sqrt{P_n(j,k)}
 \sqrt{\frac{w_{n,j,k}}{C_*P_n(j,k)}}\,
 e^{-in\theta_{jk}}
 =\frac{f_{n,j,k}}{\sqrt{C_*}}.
\]
The shell label is recovered from the output coordinates and erased reversibly on the accepted branch. The registers store Cartesian grid indices throughout.  Polar coordinates determine the radial proposal and the phase, not a change to a polar coordinate computational grid.

Algorithm~\ref{alg:prepare-circular} combines flagged annular preparation, amplitude and phase correction, workspace uncomputation on the corrected branch, and amplitude amplification. The success amplitude for degree \(n\) is \(\sqrt{Z_{n,M}}\sin(\pi/82)\). At \(Z_{n,M}=1\), twenty iterations bring the amplification angle to \(41\pi/82=\pi/2\). At finite \(M\), \(\lvert\sqrt{Z_{n,M}}-1\rvert\le\delta_{M,N}\) controls the full-state error (\Cref{qht-cor-circular-normalization,eq:prep-amplification-error}). The resulting unitary \(U_C\) prepares
\[
 \sum_{n=0}^{N-1}\alpha_n|n\rangle_D
 |\chi_n^{(M)}\rangle_{AB}
\]
with the degree register retained and all preparation ancillas approximately reset, as quantified by \Cref{qht-preparation}.

The complete QHT has three top-level stages, as in Algorithm~\ref{alg:qht-circ}. Stage~1 applies \(U_C\). Stage~2 erases the degree register coherently. To see the ideal mechanism, set
\(q=\lceil\log_2(2N)\rceil\), \(Q=2^q\), and
\[
 R_Q:=e^{i(4\pi/Q)J}.
\]
The angular momentum eigenvalue gives
\[
 R_Q|\chi_n\rangle_{AB}
 =e^{2\pi i n/Q}|\chi_n\rangle_{AB}.
\]
Thus phase estimation writes \(n\) into a \(q\)-qubit register \(E\). XORing its lowest \(q_D=\lceil\log_2N\rceil\) bits into \(D\), followed by inverse phase estimation, clears both \(D\) and \(E\)
in the ideal continuum description. On the finite grid the circular states are only approximate eigenstates of the implemented rotations. The resulting discretization and synthesis errors are bounded in
\Cref{qht-stage-erasure}. In Stage~3, the inverse mixer satisfies
\[
 G^\dagger|\chi_n\rangle_{AB}
 =|\psi_n\rangle_A|\psi_0\rangle_B
\]
in the continuum. Its finite grid implementation \(\widetilde G_M^\dagger\) is followed by \(U_0^\dagger\), which
unprepares the normalized finite grid ground state approximation in register \(B\). The conversion and cleanup errors are included in \Cref{qht-stage-conversion}. Hence the full algorithm has three stages. The four components above belong only to its first-stage circular-state preparer. No measurement or postselection is used: the flags are manipulated coherently and all auxiliary registers are returned approximately to zero.

\begin{theorem}[Informal statement of \Cref{thm:qht}]
Let \(N\ge2\), \(0<\epsilon\le1/10\), and let \(M=2^m\) satisfy the grid conditions in \Cref{eq:source-1-5}. There is a uniform circuit \(U_{M,N,\epsilon}\) such that, for every normalized input \(|\alpha\rangle_D=\sum_{n=0}^{N-1}\alpha_n|n\rangle_D\),
\[
\begin{aligned}
\Bigl\|&
 U_{M,N,\epsilon}
 \bigl(|\alpha\rangle_D|0\rangle_{A,B,\mathcal W}\bigr)
 -
 |0\rangle_{D,B,\mathcal W}\otimes
 \sum_{n=0}^{N-1}\alpha_n|\Psi_n^{(M)}\rangle_A
\Bigr\|\le\epsilon .
\end{aligned}
\]
The norm bound includes all auxiliary registers and is uniform over input superpositions. With \(B\) as in \Cref{eq:source-1-8}, the circuit uses \(\widetilde O(B^3)\) two qubit gates and \(O(B^2)\) ancilla qubits. For the smallest admissible dyadic grid,
\[
 M=\Theta\!\left(N+\log\frac{N}{\epsilon}\right),
 \qquad
 B=\Theta\!\left(\log N+\log\frac1\epsilon\right).
\]
\end{theorem}

\paragraph{Resource comparison.}
Table~\ref{tab:qht-comparison} compares our bounds with those of Jain et al.~\cite{jain2025hermite} in the regime \(N>\log(1/\epsilon)\) of their Theorem~19, where \(B=\Theta(\log N+\log(1/\epsilon))\) for either grid choice. Our theorem also covers smaller \(N\). Throughout, \(M\) counts grid nodes in one coordinate.

\begin{table}[H]
\centering
\small
\renewcommand{\arraystretch}{1.25}
\begin{tabularx}{\textwidth}{@{}l>{\centering\arraybackslash}X>{\centering\arraybackslash}X@{}}
\toprule
Quantity & Jain et al.~\cite{jain2025hermite} & This work \\
\midrule
Sufficient grid threshold \(M\) &
\(\Theta(N^{9/4}\epsilon^{-13/4})\) &
\(\Theta(N+\log(N/\epsilon))\) \\
Full QHT gate bound &
\(O(B^3\log(1/\epsilon))\) &
\(\widetilde O(B^3)\) \\
Gate convention &
Arbitrary two qubit gates treated as exact &
Finite-precision arithmetic and rotation synthesis included \\
\bottomrule
\end{tabularx}
\caption{Sufficient resource bounds for coherent Hermite synthesis in
the regime \(N>\log(1/\epsilon)\). Each grid threshold is the smallest
dyadic choice satisfying the respective sufficient condition (ours is
\Cref{eq:source-1-5}). Neither threshold is a lower bound for an
optimal QHT.}
\label{tab:qht-comparison}
\end{table}

\emph{Grid size.} Our grid grows linearly in \(N\) and only logarithmically in \(1/\epsilon\). The linear dependence on \(N\) cannot be improved: if \(\delta_{M,N}<1\), then \(\Phi_{M,N}\) has rank \(N\), so \(M\ge N\). The saving comes from the preparation target. The circular mode amplitude \((x-iy)^n e^{-r^2/2}/\sqrt{\pi n!}\) is exact and can be evaluated pointwise, and the annular proposal dominates it up to a constant factor (\Cref{qht-lemma4a}). We therefore prepare the sampled circular state directly by rejection sampling. The grid only has to satisfy \(M=\Omega(N)\) and \(\delta_{M,N}\le Ne^{-\gamma M}=O(\epsilon)\), which gives \(M=\Theta(N+\log(N/\epsilon))\). The later rotations and the mode conversion also have discretization errors exponentially small in \(M\) (\Cref{eq:source-9-3}). In~\cite{jain2025hermite}, the larger grid comes from the Plancherel--Rotach states that seed eigenstate filtering. Their weight above an oscillator cutoff \(N_{\mathrm{high}}\) is \(O(N/N_{\mathrm{high}})+O(N_{\mathrm{high}}^{9/4}/M)\) \cite[Lemma~21]{jain2025hermite}, and the choice \(N_{\mathrm{high}}=\Theta(N/\epsilon)\) forces \(M=\Theta(N^{9/4}\epsilon^{-13/4})\). The authors note that sharper quadrature estimates could improve this bound. Grid dimension is not qubit count: preparation uses two \(\log_2M\)-qubit position registers, and Stage~3 clears the second one. The constants, including the rotation constant of \Cref{qht-lemma-rotations}, are not evaluated numerically.

\emph{Gate count.} Jain et al.\ count arbitrary two qubit gates as exact~\cite[Sec.~2]{jain2025hermite}. Our bound includes finite-precision reversible arithmetic and rotation synthesis. The three stages cost
\[
 \widetilde O(B_C^3)
 +\widetilde O(B_E^2\log N)
 +\widetilde O(B_H^3)
 =\widetilde O(B^3),
\]
with precision parameters \(B_C,B_E,B_H=O(B)\). A fixed number of amplification rounds avoids an outer \(\log(1/\epsilon)\) iteration factor, but the precision inside each round still depends on \(\epsilon\). Because the gate conventions differ and the tilde hides logarithmic factors, the table does not establish a strict gate count advantage.

\paragraph{Related work.}
Jain et al.~\cite{jain2025hermite} construct a QHT with polylogarithmic circuit complexity. They prepare states with constant overlap with the Hermite states using Plancherel--Rotach asymptotics, refine them by eigenstate filtering and fixed point amplitude amplification, and use fast-forwarded oscillator evolution both for filtering and for coherent degree erasure. We reuse their sampling estimate, but the rest of our construction is different: the preparation target comes from an exact two-mode identity rather than an asymptotic approximation, and finite precision and discretization are controlled separately.

Beyond Hermite functions, quantum polynomial transforms map degree coefficients to suitably weighted polynomial evaluations. Early examples are quantum cosine and sine transforms~\cite{klappenecker2001cosine}. For Chebyshev polynomials, the identity \(T_k(\cos\theta)=\cos(k\theta)\) gives a transform at Chebyshev nodes~\cite{williams2023chebyshev}. For nodes uniform in \(x\), Guan and Katiyar~\cite{guan2026nonuniform} construct a Chebyshev block encoding whose normalized output costs depend on the success probability. Prakash et al.~\cite{prakash2026orthogonal} extend oscillator-based circuits~\cite{iyer2026sun} to Charlier, Meixner, Krawtchouk, and integer-order Laguerre transforms with polylogarithmic cost under their parameter and cutoff assumptions. Their Hahn transform costs linear time in the degree cutoff, and their proposed Jacobi transform still needs efficient erasure of an additional label. The \(SU(2)\) structure we use also underlies optical fractional Kravchuk transforms~\cite{stobinska2019interference}. These transforms differ from quantum singular value transformation~\cite{gilyen2018qsvt}, which applies polynomials to the singular values of a block-encoded operator rather than evaluating them on a grid.

\paragraph{Organization of the paper.}
Section~\ref{algebraic-core-circularizing-the-hermite-recurrence} develops
the circular mode identities.
Section~\ref{sampled-circular-states} constructs and analyzes the circuit
for preparing discrete circular mode quantum states.
Section~\ref{sec:qht} states the sampling estimate, describes the
finite grid rotation circuits, and presents the three QHT stages, the
complete algorithm, and the statement and proof of Theorem~\ref{thm:qht}.

Appendix~\ref{appendix:circular-implementation} gives the implementation
details and error analysis for preparing circular mode quantum states,
including the amplitude amplification theorem.
Appendix~\ref{appendix:qht-implementation} contains the rotation circuits,
the detailed proofs of the QHT stages, and the dependency graph in
Figure~\ref{fig:qht-dependencies}.
Appendix~\ref{apx:ladder_operators} derives the ladder operator identities.

\section{Algebraic core: Circularizing the Hermite Recurrence}\label{algebraic-core-circularizing-the-hermite-recurrence}

The algebraic framework of this section builds on established results
for the two-dimensional harmonic oscillator. In particular, the
circular-mode Fock construction, its Cartesian expansion, and the
degree-eigenvalue relation follow the oscillator description of
Hermite--Gaussian and Laguerre--Gaussian
modes~\cite{hu2010laguerre,nienhuis1993paraxial}. The two-mode conversion
preserves total occupation and acts on each \(\mathcal K_q\) as a
spin-\(q/2\) rotation in the Schwinger representation of \(SU(2)\)~\cite{schwinger1952angular,campos1989beam,nienhuis1993paraxial}.
This representation also underlies a digital Kravchuk transform~\cite{guan2026kravchuk}.
Our contribution in this section is a unified algebraic formulation
tailored to the QHT. We establish three compatible properties of the
same family \(|\chi_n\rangle_{AB}\): explicit formulas for the
position-space amplitudes, an eigenvalue that encodes the degree and an exact conversion to Cartesian Hermite states. These properties provide the algebraic ingredients for state preparation, degree erasure and basis conversion, respectively. Our self-contained derivations fix the normalization and relative phases consistently across all degrees, ensuring that the identities apply to arbitrary coherent superpositions.

\paragraph{Position and momentum operators.} More detailed coverage of the contents in this part can be found in \cite{arfken2011mathematical}. Let $\hat x_A,\hat x_B$ denote the position operators on modes $A$ and $B$, respectively, similarly consider the momentum operators $\hat p_A,\hat p_B$. On their respective operator domains in \(L^2(\mathbb R)\), the position
and momentum operators act as \(\hat x_A f(x)=xf(x)\) and
\(\hat p_A f(x)=-i\partial_x f(x)\). We use \(A,B\) both for the continuum modes and their \(M\)-point finite-grid discretizations. The continuum operators carry hats (\(\hat x_A,\hat p_A\)), their discrete counterparts carry bars (\(\overline{x}_A,\overline{p}_A\)) and sampled finite-grid states carry the superscript \((M)\), as in \(|\chi_n\rangle_{AB}\) versus \(|\chi_n^{(M)}\rangle_{AB}\).

For continuum mode \(A\), define the creation and annihilation operators, respectively,
\[
a_A^{\dagger}=\frac{\hat x_A-i\hat p_A}{\sqrt2},
\qquad
a_A=\frac{\hat x_A+i\hat p_A}{\sqrt2}.
\]
For a quantum state \(|\varphi\rangle_A\) in the domain of \(a_A^\dagger\), write
\(\varphi(x):={}_A\langle x|\varphi\rangle_A\).
Its creation-operator action in the position representation is
\begin{equation}
{}_A\langle x|a_A^{\dagger}|\varphi\rangle_A
=\frac{x-\partial_x}{\sqrt2}\varphi(x).
\label{eq:source-3-0b}
\end{equation}
The operators for continuum mode \(B\) are defined in the same way,
with coordinate \(y\) in place of \(x\).
The continuum oscillator Hamiltonian is
\(\hat H_A=(\hat x_A^2+\hat p_A^2)/2
=a_A^\dagger a_A+\frac12 I_A\), and
\(\hat H_A|\psi_n\rangle_A=(n+1/2)|\psi_n\rangle_A\).
Applying the creation and annihilation operators, repsectively, give
\begin{equation}
\begin{aligned}
|\psi_{n+1}\rangle_A
&=\frac{a_A^{\dagger}}{\sqrt{n+1}}|\psi_n\rangle_A,
&&n\ge0,\\[1mm]
|\psi_{n-1}\rangle_A
&=\frac{a_A}{\sqrt n}|\psi_n\rangle_A,
&&n\ge1.
\end{aligned}
\label{eq:source-3-2}
\end{equation}
The ground state satisfies \(a_A|\psi_0\rangle_A=0\).
On the finite Hermite span of each mode, the ladder relations imply
\begin{equation}
[a_A,a_A^\dagger]=I_A,
\qquad
[a_B,a_B^\dagger]=I_B.
\label{eq:cartesian-commutators}
\end{equation}
For keeping the writeup self-contained, a derivation of these properties from the definition and recurrence of Hermite functions is included in \Cref{apx:ladder_operators}.

\paragraph{Circular-mode operators and circular-mode Fock state.}
Define the two circular-mode operator pairs
\begin{align}
c^{\dagger}&=\frac{a_A^{\dagger}-i a_B^{\dagger}}{\sqrt2},
&\qquad c&=\frac{a_A+i a_B}{\sqrt2},
\label{eq:cir_ops}\\
d^{\dagger}&=\frac{a_A^{\dagger}+i a_B^{\dagger}}{\sqrt2},
&\qquad d&=\frac{a_A-i a_B}{\sqrt2}.
\label{eq:source-3-3a}
\end{align}
They obey
\begin{equation}
[c,c^\dagger]=[d,d^\dagger]=I_{AB},
\qquad
[c,d]=[c,d^\dagger]=0.
\label{eq:source-3-3b}
\end{equation}
Substituting the definitions of \(a_A^\dagger\) and \(a_B^\dagger\) gives
\begin{equation}
\begin{aligned}
c^\dagger
=\frac{1}{\sqrt2}
\left(
\frac{\hat x_A-i\hat p_A}{\sqrt2}
-i\frac{\hat x_B-i\hat p_B}{\sqrt2}
\right)
=\frac12
\left(
\hat x_A-i\hat x_B-i\hat p_A-\hat p_B
\right).
\end{aligned}
\label{cir_ops_sub}
\end{equation}

We also use the following useful fact in deriving results in this section.

\begin{fact}\label{fct:commutator_identity_c}
    For every integer \(n\ge1\), $[c,(c^\dagger)^n]=n(c^\dagger)^{n-1}.$
\end{fact}
\begin{proof}
Starting from the definition of the commutator, insert canceling
terms and factor each difference:
\[
\begin{aligned}
[c,(c^\dagger)^n]
&=c(c^\dagger)^n-(c^\dagger)^n c\\
&=\sum_{r=0}^{n-1}
\Bigl[
(c^\dagger)^r c(c^\dagger)^{n-r}
-(c^\dagger)^{r+1}c(c^\dagger)^{n-1-r}
\Bigr]\\
&=\sum_{r=0}^{n-1}
(c^\dagger)^r
\bigl(cc^\dagger-c^\dagger c\bigr)
(c^\dagger)^{n-1-r}\\
&=\sum_{r=0}^{n-1}
(c^\dagger)^r[c,c^\dagger](c^\dagger)^{n-1-r}.
\end{aligned}
\]
Next use \([c,c^\dagger]=I_{AB}\) in \Cref{eq:source-3-3b}. We have
\[
\begin{aligned}
[c,(c^\dagger)^n]
=\sum_{r=0}^{n-1}
(c^\dagger)^r(c^\dagger)^{n-1-r}
=\sum_{r=0}^{n-1}(c^\dagger)^{n-1}
=n(c^\dagger)^{n-1}.
\end{aligned}
\]
\end{proof}

A core step of our algorithm prepares a discrete finite-dimensional quantum state with the following amplitudes
\begin{equation}
\chi_n(x,y)
=\frac{(x-iy)^n}{\sqrt{\pi n!}}
 e^{-(x^2+y^2)/2}.
\label{eq:cir_amp}
\end{equation}
The normalization follows from polar coordinates
\(x=r\cos\theta\), \(y=r\sin\theta\):
\[
\int_{\mathbb R^2}|\chi_n(x,y)|^2\,dx\,dy
=\frac{2}{n!}\int_0^\infty r^{2n+1}e^{-r^2}\,dr
=1,
\]
where the last equality uses \(t=r^2\) and
\(\int_0^\infty t^n e^{-t}\,dt=n!\). 
We define the \emph{degree-$n$ circular-mode Fock state} as the following continuum quantum state
\begin{equation*}
|\chi_n\rangle_{AB}
:=\int_{\mathbb R^2}
\chi_n(x,y)|x\rangle_A|y\rangle_B\,dx\,dy
\end{equation*}
and therefore ${}_A\langle x|{}_B\langle y|\chi_n\rangle_{AB}
=\chi_n(x,y).$

\begin{remark}
    In dimensionless oscillator coordinates, \(\chi_n\) is the normalized
zero-radial-index (\(u=0\)), \(\ell=-n\) member of the Laguerre--Gaussian
family associated with the two-dimensional isotropic harmonic oscillator.
Nienhuis and Allen introduced the circular ladder operators and gave the general \((u,\ell)\) Laguerre--Gaussian form~\cite{nienhuis1993paraxial}.
Hu and Fan gave the corresponding general radial form in their Eq.~(20)
and derive its \(50{:}50\) beam-splitter realization~\cite{hu2010laguerre}.
In our convention the corresponding beam-splitter generator is \(S\).
Their angular-phase convention differs from ours.
\end{remark}

\paragraph{Position eigenstates and two-mode Fock states.}\label{position-eigenstates-and-two-mode-fock-states}

Let \(|x\rangle_A\) and \(|y\rangle_B\) denote the eigenstates (i.e. position basis) of position operators:
\[
\hat x_A|x\rangle_A=x|x\rangle_A,
\qquad
\hat x_B|y\rangle_B=y|y\rangle_B.
\]
The \emph{Cartesian two-mode Fock states} are the product states
\[
|\psi_r\rangle_A\otimes|\psi_s\rangle_B,
\qquad
r,s\in\mathbb N_0,
\]
which we write as \(|\psi_r\rangle_A|\psi_s\rangle_B\).
In particular, the amplitude of the two-mode ground state $|\psi_0\rangle_A|\psi_0\rangle_B$ is
\begin{equation}
{}_A\langle x|{}_B\langle y|\psi_0\rangle_A|\psi_0\rangle_B
=\pi^{-1/2}e^{-(x^2+y^2)/2}.
\label{eq:source-3-4e}
\end{equation}
At \(n=0\), the amplitude in \Cref{eq:cir_amp} coincides with that in \Cref{eq:source-3-4e}. By definition, the position-space amplitude of $|\chi_0\rangle_{AB}$ is
\[
\chi_0(x,y)
={}_A\langle x|{}_B\langle y|\chi_0\rangle_{AB}
=\psi_0(x)\psi_0(y)
=\pi^{-1/2}e^{-(x^2+y^2)/2}.
\] 
Hence, the ground circular-mode Fock state is equivalent to the ground two-mode Fock state, i.e.,
\begin{equation}
    |\chi_0\rangle_{AB}
=|\psi_0\rangle_A|\psi_0\rangle_B.
\label{eq:ground}
\end{equation}
Thus \(|\chi_0\rangle_{AB}\) is the joint ground state of
the two continuum oscillator modes \(A\) and \(B\). Since both
\(a_A\) and \(a_B\) annihilate this quantum state, the definitions in
\Cref{eq:cir_ops} and \Cref{eq:source-3-3a} give
\begin{equation}
    c|\chi_0\rangle_{AB}=c |\psi_0\rangle_A|\psi_0\rangle_B=d|\chi_0\rangle_{AB}=d|\psi_0\rangle_A|\psi_0\rangle_B=0.
    \label{eq:annihilate_ground}
\end{equation}
We can see these as follows. First, consider mode $A$. Using the position and momentum operators,
\[
{}_A\langle x|\hat p_A|\psi_0\rangle_A
=-i\,\partial_x\psi_0(x)
=ix\psi_0(x)
={}_A\langle x|i\hat x_A|\psi_0\rangle_A.
\]Thus, 
\[
\hat p_A|\psi_0\rangle_A=i\hat x_A|\psi_0\rangle_A.
\]The same relation holds for mode \(B\). Since
\(|\chi_0\rangle_{AB}=|\psi_0\rangle_A\otimes|\psi_0\rangle_B\),
\[
\begin{aligned}
a_A|\chi_0\rangle_{AB}
&=\frac{\hat x_A+i\hat p_A}{\sqrt2}|\chi_0\rangle_{AB}
=\frac{\hat x_A+i(i\hat x_A)}{\sqrt2}|\chi_0\rangle_{AB}=0,\\
a_B|\chi_0\rangle_{AB}
&=\frac{\hat x_B+i\hat p_B}{\sqrt2}|\chi_0\rangle_{AB}
=\frac{\hat x_B+i(i\hat x_B)}{\sqrt2}|\chi_0\rangle_{AB}=0.
\end{aligned}
\]Consequently,
\[
c|\chi_0\rangle_{AB}
=\frac{(a_A+i a_B)|\chi_0\rangle_{AB}}{\sqrt2}=0,
\qquad
d|\chi_0\rangle_{AB}
=\frac{(a_A-i a_B)|\chi_0\rangle_{AB}}{\sqrt2}=0.
\]

The position-space amplitude of \(|\psi_r\rangle_A|\psi_s\rangle_B\) is ${}_A\langle x|{}_B\langle y|\psi_r\rangle_A|\psi_s\rangle_B
=\psi_r(x)\psi_s(y).$
In the position basis, the operators act as
\[
\begin{aligned}
{}_A\langle x|{}_B\langle y|\hat x_A|\psi_r\rangle_A|\psi_s\rangle_B
&=x\,\psi_r(x)\psi_s(y),
&
{}_A\langle x|{}_B\langle y|\hat p_A|\psi_r\rangle_A|\psi_s\rangle_B
&=-i\,\partial_x\bigl[\psi_r(x)\psi_s(y)\bigr],\\
{}_A\langle x|{}_B\langle y|\hat x_B|\psi_r\rangle_A|\psi_s\rangle_B
&=y\,\psi_r(x)\psi_s(y),
&
{}_A\langle x|{}_B\langle y|\hat p_B|\psi_r\rangle_A|\psi_s\rangle_B
&=-i\,\partial_y\bigl[\psi_r(x)\psi_s(y)\bigr].
\end{aligned}
\]
These operator formulas extend by linearity to finite superpositions of Cartesian two-mode Fock states.

\begin{lemma}[Properties of circular-mode recurrence]\label{qht-lemma-recurrence}
For every \(n\in\mathbb N_0\) and \(x,y\in\mathbb R\), then the following hold:
\begin{enumerate}
    \item the amplitude of the degree-$n$ circular-mode Fock state \(|\chi_n\rangle_{AB}\) satisfies
    \begin{equation}
    \chi_n(x,y)
    =\frac{(x-iy)^n}{\sqrt{n!}}\chi_0(x,y).
    \label{eq:source-3-7}
    \end{equation}

    \item the degree-$n$ circular-mode Fock state satisfies 
    \begin{equation}
    |\chi_n\rangle_{AB} =\frac{(c^{\dagger})^n}{\sqrt{n!}}|\psi_0\rangle_A|\psi_0\rangle_B,
    \label{eq:source-3-4c}
    \end{equation}
    and these quantum states form an orthonormal family:
    \begin{equation*}
    {}_{AB}\langle\chi_r|\chi_n\rangle_{AB}=\delta_{rn}, \qquad r,n\in\mathbb N_0.
    \end{equation*}
\end{enumerate}

\end{lemma}

\begin{proof}
Applying the expansion of \(c^\dagger\) in terms of position and momentum operators from \Cref{cir_ops_sub} to the circular-mode quantum state yields
\begin{equation*}
\begin{aligned}
{}_A\langle x|{}_B\langle y|c^\dagger|\chi_n\rangle_{AB}
&=\frac12\Big[
x\chi_n(x,y)-iy\chi_n(x,y)
-i\bigl(-i\,\partial_x\chi_n(x,y)\bigr)
-\bigl(-i\,\partial_y\chi_n(x,y)\bigr)
\Big]\\
&=\frac12\left(x-iy-\partial_x+i\partial_y\right)\chi_n(x,y).
\end{aligned}
\end{equation*}
Let \(z=x-iy\). For every \(n\in\mathbb N_0\),
\[
\begin{aligned}
(\partial_x-i\partial_y)z^n&=0,\\
(-\partial_x+i\partial_y)e^{-(x^2+y^2)/2}
&=z\,e^{-(x^2+y^2)/2}.
\end{aligned}
\]
The product rule therefore gives
\begin{equation*}
\frac12\left(z-\partial_x+i\partial_y\right)
\left[z^n e^{-(x^2+y^2)/2}\right]
=z^{n+1}e^{-(x^2+y^2)/2}.
\end{equation*}
Including the normalization factor in \Cref{eq:cir_amp}, we obtain
\begin{equation}
{}_A\langle x|{}_B\langle y|c^\dagger|\chi_n\rangle_{AB}
=(x-iy)\chi_n(x,y).
\label{eq:source-3-5}
\end{equation}
Also note that for degree-$(n+1)$, \Cref{eq:cir_amp} gives
\begin{equation}
\begin{aligned}
\chi_{n+1}(x,y)
=\frac{(x-iy)^{n+1}}{\sqrt{\pi(n+1)!}}e^{-(x^2+y^2)/2}
&=\frac{x-iy}{\sqrt{n+1}}
\left[
\frac{(x-iy)^n}{\sqrt{\pi n!}}
e^{-(x^2+y^2)/2}
\right]
=\frac{x-iy}{\sqrt{n+1}}\chi_n(x,y).
\end{aligned}
\label{eq:source-3-6}
\end{equation}
For \(n\ge1\), repeated applications of \Cref{eq:source-3-6} give
\[
\chi_n(x,y)
=\left(\prod_{k=1}^{n}\frac{x-iy}{\sqrt{k}}\right)\chi_0(x,y)
=\frac{(x-iy)^n}{\sqrt{n!}}\chi_0(x,y),
\]
which proves \Cref{eq:source-3-7}.

Next, comparing \Cref{eq:source-3-5} and
\Cref{eq:source-3-6} identifies gives
\begin{equation*}
c^\dagger|\chi_n\rangle_{AB}
=\sqrt{n+1}\,|\chi_{n+1}\rangle_{AB},
\end{equation*}
which combines with the fact that \(|\chi_0\rangle_{AB}=|\psi_0\rangle_A|\psi_0\rangle_B\) in \Cref{eq:ground} to give
\[
(c^\dagger)^n|\psi_0\rangle_A|\psi_0\rangle_B
=\sqrt{n!}\,|\chi_n\rangle_{AB}.
\]
Then we obtain \Cref{eq:source-3-4c} by rearrangement.

Now we are left to verify their orthonormality. By the commutator identity from \Cref{fct:commutator_identity_c}, for \(n\ge1\), we have
\[
\begin{aligned}
c(c^\dagger)^n|\psi_0\rangle_A|\psi_0\rangle_B
=\Bigl((c^\dagger)^n c+n(c^\dagger)^{n-1}\Bigr)
|\psi_0\rangle_A|\psi_0\rangle_B
=n(c^\dagger)^{n-1}|\psi_0\rangle_A|\psi_0\rangle_B.
\end{aligned}
\]Repeating this \(r\) times, when \(r\le n\), yields
\begin{equation}
    c^r(c^\dagger)^n|\psi_0\rangle_A|\psi_0\rangle_B
=\frac{n!}{(n-r)!}
(c^\dagger)^{n-r}|\psi_0\rangle_A|\psi_0\rangle_B.
\label{eq:ca}
\end{equation}
Hence, we obtain 
\[
{}_{AB}\langle\chi_r|\chi_n\rangle_{AB}
=\frac{
{}_A\langle\psi_0|{}_B\langle\psi_0|
c^r(c^\dagger)^n|\psi_0\rangle_A|\psi_0\rangle_B
}{\sqrt{r!\,n!}}  
= \frac{n!
}{(n-r)!\sqrt{r!\,n!}}  
{}_A\langle\psi_0|{}_B\langle\psi_0|
(c^\dagger)^{n-r}|\psi_0\rangle_A|\psi_0\rangle_B.
\]
Recall that from \Cref{eq:annihilate_ground}, the two-mode ground state satisfies
\(c|\psi_0\rangle_A|\psi_0\rangle_B=0\). Taking its adjoint gives ${}_A\langle\psi_0|{}_B\langle\psi_0|c^\dagger=0.$ Now apply \Cref{eq:ca} and consider the three cases:
\begin{itemize}
    \item when \(r<n\): 
  \[
  {}_A\langle\psi_0|{}_B\langle\psi_0|(c^\dagger)^{n-r} |\psi_0\rangle_A|\psi_0\rangle_B
  =\Bigl({}_A\langle\psi_0|{}_B\langle\psi_0|c^\dagger\Bigr)
  (c^\dagger)^{n-r-1}|\psi_0\rangle_A|\psi_0\rangle_B
  =0.
  \]

    \item when \(r=n\): 
  \[
  {}_A\langle\psi_0|{}_B\langle\psi_0|
  c^n(c^\dagger)^n|\psi_0\rangle_A|\psi_0\rangle_B
  =n!\,{}_A\langle\psi_0|{}_B\langle\psi_0|\psi_0\rangle_A|\psi_0\rangle_B
  =n!.
  \]

    \item when \(r>n\):
  \[
  {}_A\langle\psi_0|{}_B\langle\psi_0|c^r(c^\dagger)^n|\psi_0\rangle_A|\psi_0\rangle_B
  =n!\,{}_A\langle\psi_0|{}_B\langle\psi_0|c^{r-n}|\psi_0\rangle_A|\psi_0\rangle_B=0.
  \]
\end{itemize}
Hence, the orthonormality is verified.
\end{proof}

We can see that \Cref{eq:source-3-7} is the recurrence fast-forwarding identity:
it replaces \(n\) successive raising steps by direct evaluation of the two-mode ground-state amplitude multiplied by a
monomial. The finite-precision arithmetic and
the cost of coherent preparation are analyzed in
the \hyperref[proof:circ-stepwise-summary]{\Cref*{qht-preparation} Proof}.

\begin{lemma}[Cartesian expansion of circular-mode Fock states]
\label{qht-lemma-circular-expansion}
For every \(n\in\mathbb N_0\), the degree-\(n\) circular-mode Fock state
has the Cartesian two-mode Fock expansion
\begin{equation}
|\chi_n\rangle_{AB}
=2^{-n/2}\sum_{r=0}^n
(-i)^{n-r}\sqrt{\binom nr}\,
|\psi_r\rangle_A|\psi_{n-r}\rangle_B.
\label{eq:source-3-12a}
\end{equation}
In particular, for all \(x,y\in\mathbb R\), its position-space amplitude is
\begin{equation}
\chi_n(x,y)
=2^{-n/2}\sum_{r=0}^n
(-i)^{n-r}\sqrt{\binom nr}
\psi_r(x)\psi_{n-r}(y).
\label{eq:source-3-12}
\end{equation}
\end{lemma}

\begin{proof}
The creation operators \(a_A^\dagger\) and \(a_B^\dagger\) commute
because they act on different modes. Substituting
\(c^\dagger=(a_A^\dagger-i a_B^\dagger)/\sqrt2\) into the
Fock-state representation \Cref{eq:source-3-4c} of
\Cref{qht-lemma-recurrence} and applying the binomial theorem gives
\[
|\chi_n\rangle_{AB}
=\frac{2^{-n/2}}{\sqrt{n!}}
\sum_{r=0}^n\binom nr(-i)^{n-r}
(a_A^\dagger)^r(a_B^\dagger)^{n-r}
|\psi_0\rangle_A|\psi_0\rangle_B.
\]
By the definition of the Cartesian Fock basis and \Cref{eq:source-3-2}, we have
\[
(a_A^\dagger)^r(a_B^\dagger)^{n-r}
|\psi_0\rangle_A|\psi_0\rangle_B
=\sqrt{r!(n-r)!}\,|\psi_r\rangle_A|\psi_{n-r}\rangle_B.
\]
Since
\[
\frac{\binom nr\sqrt{r!(n-r)!}}{\sqrt{n!}}
=\sqrt{\frac{n!}{r!(n-r)!}}
=\sqrt{\binom nr},
\]
this proves \Cref{eq:source-3-12a}. Taking the joint position
amplitude and using ${}_A\langle x|{}_B\langle y|\psi_r\rangle_A|\psi_{n-r}\rangle_B
=\psi_r(x)\psi_{n-r}(y)$
then proves \Cref{eq:source-3-12}.
\end{proof}


\subsection{\texorpdfstring{$SU(2)$ Mode Mixer}{SU(2) Mode Mixer}}\label{fixed-su2-mode-mixer}

Consider the following space spanned by the two-mode Fock states:
\begin{equation}
\mathcal D_{\mathrm{Fock}}
:=\operatorname{span}\left\{
|\psi_r\rangle_A|\psi_s\rangle_B:r,s\in\mathbb N_0
\right\}.
\label{eq:fock-domain}
\end{equation}
It is easy to verify that this space is invariant under the creation and annihilation operators
defined above. 
For each \(q\in\mathbb N_0\), define the following $(q+1)$-dimensional subspace spanned by two-mode
Fock states
\begin{equation*}
\mathcal K_q
:=\operatorname{span}\left\{
|\psi_r\rangle_A|\psi_{q-r}\rangle_B:0\le r\le q
\right\}.
\end{equation*}

For \(0\le r\le q\), the ladder relations give
\[
\begin{aligned}
S|\psi_r\rangle_A|\psi_{q-r}\rangle_B
={}&\frac12\sqrt{(r+1)(q-r)}
 |\psi_{r+1}\rangle_A|\psi_{q-r-1}\rangle_B\\
&+\frac12\sqrt{r(q-r+1)}
 |\psi_{r-1}\rangle_A|\psi_{q-r+1}\rangle_B,
\end{aligned}
\]
where a term with an index outside \(\{0,\ldots,q\}\) is zero.
Hence \(S\mathcal K_q\subseteq\mathcal K_q\). The restriction
\(S_q:=S|_{\mathcal K_q}\) is a finite-dimensional Hermitian matrix,
so \(G(\vartheta)|_{\mathcal K_q}=e^{-i\vartheta S_q}\) preserves
\(\mathcal K_q\). Thus \(G(\vartheta)\) preserves the
algebraic Fock domain. In the conjugation calculations below,
\(a_A^\dagger\) and \(a_B^\dagger\) map \(\mathcal K_q\) into
\(\mathcal K_{q+1}\), so the relevant exponentials may be evaluated
on the finite-dimensional invariant space
\(\mathcal K_q\oplus\mathcal K_{q+1}\).

Every two-mode Fock basis state
\(|\psi_r\rangle_A|\psi_s\rangle_B\) belongs to
\(\mathcal K_{r+s}\), and the subspaces \(\mathcal K_q\)
are mutually orthogonal.
Thus, \(D_{\mathrm{Fock}}\) is the algebraic direct sum
\[
D_{\mathrm{Fock}}=\bigoplus_{q=0}^{\infty}K_q.
\]
That is, every \(v\in D_{\mathrm{Fock}}\) has a unique decomposition \(v=\sum_{q\ge0}v_q\), where \(v_q\in K_q\) and only finitely many \(v_q\) are nonzero. Consequently, a linear operator
identity established on every \(\mathcal K_q\) extends to all
of \(\mathcal D_{\mathrm{Fock}}\) by linearity.


\begin{lemma}[50:50 mode mixer]
\label{qht-lemma1}
Let $S=\frac12(a_A^{\dagger}a_B+a_B^{\dagger}a_A)
=\frac12(\hat x_A\hat x_B+\hat p_A\hat p_B)$
and define for \(\vartheta\in\mathbb R\),
\begin{equation*}
G(\vartheta):=e^{-i\vartheta S},
\qquad
G:=G(\pi/2).
\end{equation*}

Then the following hold on \(\mathcal D_{\mathrm{Fock}}\).
\begin{enumerate}
\def\labelenumi{\arabic{enumi}.}
\tightlist
\item
  The two creation operators transform as \begin{equation}
  \begin{aligned}
  G(\vartheta)a_A^\dagger G(\vartheta)^\dagger
  &=\cos\frac\vartheta2\,a_A^\dagger
    -i\sin\frac\vartheta2\,a_B^\dagger,\\[1mm]
  G(\vartheta)a_B^\dagger G(\vartheta)^\dagger
  &=\cos\frac\vartheta2\,a_B^\dagger
    -i\sin\frac\vartheta2\,a_A^\dagger.
  \end{aligned}
\label{eq:source-3-9a}
\end{equation}
\item
  The two-mode Fock ground state is invariant under the mixer. More precisely, \begin{equation}
  G(\vartheta)|\psi_0\rangle_A|\psi_0\rangle_B
  =|\psi_0\rangle_A|\psi_0\rangle_B
  \qquad\text{for every }\vartheta\in\mathbb R.
\label{eq:source-3-9b}
\end{equation}
\item
  For every \(n\in\mathbb N_0\), the \(50{:}50\) mixer converts the
  two-mode Fock state into the circular-mode quantum state:
  \begin{equation}
  G|\psi_n\rangle_A|\psi_0\rangle_B
  =|\chi_n\rangle_{AB},
  \qquad
  G^\dagger|\chi_n\rangle_{AB}
  =|\psi_n\rangle_A|\psi_0\rangle_B.
\label{eq:source-3-11}
\end{equation}
\end{enumerate}
\end{lemma}

\begin{proof}

The canonical commutation relations and commutativity of operators
on distinct modes give
\begin{equation*}
\begin{aligned}
[S,a_A^\dagger]
=\frac12\bigl([a_A^\dagger a_B,a_A^\dagger]
             +[a_B^\dagger a_A,a_A^\dagger]\bigr)
=\frac12\bigl(0+a_B^\dagger[a_A,a_A^\dagger]\bigr)
 =\frac12a_B^\dagger,\\[1mm]
[S,a_B^\dagger]
=\frac12\bigl([a_A^\dagger a_B,a_B^\dagger]
             +[a_B^\dagger a_A,a_B^\dagger]\bigr)
=\frac12\bigl(a_A^\dagger[a_B,a_B^\dagger]+0\bigr)
 =\frac12a_A^\dagger.
\end{aligned}
\end{equation*}
Adding and subtracting these identities yields
\[
\begin{aligned}
[S,a_A^\dagger\pm a_B^\dagger]
=[S,a_A^\dagger]\pm[S,a_B^\dagger]
=\frac12(a_B^\dagger\pm a_A^\dagger)
 =\pm\frac12(a_A^\dagger\pm a_B^\dagger).
\end{aligned}
\]
Equivalently,
\[
S(a_A^\dagger\pm a_B^\dagger)
=(a_A^\dagger\pm a_B^\dagger)
 \left(S\pm\frac12 I_{AB}\right).
\]
Repeated application therefore yields
\[
S^k(a_A^\dagger\pm a_B^\dagger)
=(a_A^\dagger\pm a_B^\dagger)
\left(S\pm\frac12I_{AB}\right)^k,
\qquad k\ge0.
\]
Substituting into the exponential series then gives
\[
\begin{aligned}
G(\vartheta)(a_A^\dagger\pm a_B^\dagger)
&=\sum_{k=0}^{\infty}\frac{(-i\vartheta)^k}{k!}
 S^k(a_A^\dagger\pm a_B^\dagger)\\
&\overset{(1)}{=}(a_A^\dagger\pm a_B^\dagger)
 \sum_{k=0}^{\infty}\frac{(-i\vartheta)^k}{k!}
 \left(S\pm\frac12 I_{AB}\right)^k\\
&\overset{(2)}{=}(a_A^\dagger\pm a_B^\dagger)
 e^{-i\vartheta(S\pm I_{AB}/2)}\\
&=e^{\mp i\vartheta/2}
 (a_A^\dagger\pm a_B^\dagger)G(\vartheta),
\end{aligned}
\]
where step $(1)$ follows by summing the preceding power identity, and step $(2)$
uses the definition of the matrix exponential.
Multiplying on the right by \(G(\vartheta)^\dagger\), we obtain
\[
G(\vartheta)(a_A^\dagger\pm a_B^\dagger)G(\vartheta)^\dagger
=e^{\mp i\vartheta/2}(a_A^\dagger\pm a_B^\dagger).
\]
Adding these two identities and dividing by \(2\) gives
\[
\begin{aligned}
G(\vartheta)a_A^\dagger G(\vartheta)^\dagger
=\frac12\Bigl[
e^{-i\vartheta/2}(a_A^\dagger+a_B^\dagger)
+e^{i\vartheta/2}(a_A^\dagger-a_B^\dagger)
\Bigr]
=\cos\frac{\vartheta}{2}\,a_A^\dagger
-i\sin\frac{\vartheta}{2}\,a_B^\dagger.
\end{aligned}
\]
Subtracting instead gives
\[
G(\vartheta)a_B^\dagger G(\vartheta)^\dagger
=\cos\frac{\vartheta}{2}\,a_B^\dagger
-i\sin\frac{\vartheta}{2}\,a_A^\dagger.
\]
These together prove \Cref{eq:source-3-9a}. In particular, at \(\vartheta=\pi/2\), this yields 
\begin{equation}
    G a_A^\dagger G^\dagger
=(a_A^\dagger-i a_B^\dagger)/{\sqrt2}
=c^\dagger
\label{eq:GaG_is_c}
\end{equation}
by \Cref{eq:cir_ops}.

For the second part, the relations $a_A|\psi_0\rangle_A|\psi_0\rangle_B
=a_B|\psi_0\rangle_A|\psi_0\rangle_B=0$
imply \(S|\psi_0\rangle_A|\psi_0\rangle_B=0\).
Consequently, every positive power of \(S\) annihilates $|\psi_0\rangle_A|\psi_0\rangle_B$, and then
the exponential series gives \Cref{eq:source-3-9b} as follows:
\begin{equation*}
\begin{aligned}
G(\vartheta)|\psi_0\rangle_A|\psi_0\rangle_B
=\sum_{k=0}^{\infty}
\frac{(-i\vartheta)^k}{k!}S^k
|\psi_0\rangle_A|\psi_0\rangle_B
=|\psi_0\rangle_A|\psi_0\rangle_B.
\end{aligned}
\end{equation*}

Now consider the third part. By definition of the Cartesian two-mode Fock basis and \Cref{eq:source-3-2}, we have
\begin{equation*}
|\psi_n\rangle_A|\psi_0\rangle_B
=\frac{(a_A^\dagger)^n}{\sqrt{n!}}
|\psi_0\rangle_A|\psi_0\rangle_B.
\end{equation*}
Also note that $G(a_A^\dagger)^nG^\dagger
=\bigl(Ga_A^\dagger G^\dagger\bigr)^n.$
Then using the preceding two identities, we obtain
\begin{equation*}
\begin{aligned}
G|\psi_n\rangle_A|\psi_0\rangle_B
=\frac1{\sqrt{n!}}
G(a_A^\dagger)^nG^\dagger
G|\psi_0\rangle_A|\psi_0\rangle_B
\overset{(1)}{=}\frac1{\sqrt{n!}}
\bigl(Ga_A^\dagger G^\dagger\bigr)^n
|\psi_0\rangle_A|\psi_0\rangle_B
\overset{(2)}{=}\frac{(c^\dagger)^n}{\sqrt{n!}}
|\psi_0\rangle_A|\psi_0\rangle_B
=|\chi_n\rangle_{AB},
\end{aligned}
\end{equation*}
where step $(1)$ applies \Cref{eq:source-3-9b}, step $(2)$ uses \Cref{eq:GaG_is_c}, and the last equality follows from the circular-mode Fock-state identity \Cref{eq:source-3-4c} in \Cref{qht-lemma-recurrence}.
Applying the unitary \(G^\dagger\) to both sides gives the reverse identity
in \Cref{eq:source-3-11}. This completes the proof.
\end{proof}

\subsection{Circular-Mode Fock States as Eigenstates}\label{degree-as-an-angular-momentum-eigenvalue}
This is the standard circular-mode decomposition of the orbital angular momentum \(L_z\) of the two-dimensional isotropic oscillator, see~\cite{hu2010laguerre,nienhuis1993paraxial}.

\begin{lemma}[Circular-mode Fock states as angular-momentum eigenstates]
\label{qht-lemma2}
Let $\mathcal D_{\mathrm{Fock}}$ be the algebraic two-mode Fock domain in \Cref{eq:fock-domain}.
On $\mathcal D_{\mathrm{Fock}}$, define
\begin{equation*}
L_z:=\hat x_A\hat p_B-\hat x_B\hat p_A,
\qquad
J:=-\frac12L_z.
\end{equation*}
Then:
\begin{enumerate}
\def\labelenumi{\arabic{enumi}.}
\tightlist
\item
  In the joint position-space representation, using polar coordinates \(x=r\cos\theta\) and \(y=r\sin\theta\), we have
  \begin{equation}
L_z=-i(x\partial_y-y\partial_x)=-i\partial_\theta;
\label{eq:source-3-13a}
\end{equation}
\item
  In terms of the Cartesian ladder operators, \begin{equation}
L_z=i(a_B^\dagger a_A-a_A^\dagger a_B);
\label{eq:source-3-13b}
\end{equation}

\item The circular-mode Fock states are eigenvectors of the rescaled angular-momentum generators $J$. More concretely,
\begin{equation}
J|\chi_n\rangle_{AB}=\frac n2|\chi_n\rangle_{AB}.
\label{eq:source-3-14}
\end{equation}
\end{enumerate}
\end{lemma}

\begin{proof}
    All calculations below are carried out on \(\mathcal D_{\mathrm{Fock}}\), the space of finite linear combinations of two-mode Fock states. The position and momentum operators map this space into itself, so the operator products, commutators, and position-space derivatives used below are well defined.

Recall that, for any
\(|\varphi\rangle_{AB}\in\mathcal D_{\mathrm{Fock}}\), $\varphi(x,y)
={}_A\langle x|{}_B\langle y|\varphi\rangle_{AB}.$
In the joint position representation, the position operators act
by multiplication by \(x\) and \(y\), while the momentum operators
act as \(-i\partial_x\) and \(-i\partial_y\), respectively.
Using \(L_z=\hat x_A\hat p_B-\hat x_B\hat p_A\), we obtain
\begin{equation}
\begin{aligned}
{}_A\langle x|{}_B\langle y|L_z|\varphi\rangle_{AB}
=\left[x(-i\partial_y)-y(-i\partial_x)\right]\varphi(x,y)
=-i(x\partial_y-y\partial_x)\varphi(x,y).
\end{aligned}
\label{eq:source-3-13e}
\end{equation}
In polar coordinates \(x=r\cos\theta\) and \(y=r\sin\theta\), the chain
rule gives $\partial_\theta
=\frac{\partial x}{\partial\theta}\partial_x
 +\frac{\partial y}{\partial\theta}\partial_y
=x\partial_y-y\partial_x.$ Substituting this into \Cref{eq:source-3-13e} proves \Cref{eq:source-3-13a}.

The second part can be derived from using the representations of position and momentum operators in terms of ladder operators. Substitute $\hat x_A=\frac{a_A+a_A^\dagger}{\sqrt2}, \hat p_A=\frac{a_A-a_A^\dagger}{i\sqrt2}$
and the analogous expressions for mode \(B\). 
Then
\begin{equation*}
\begin{aligned}
L_z
&=\frac{1}{2i}
\Bigl[
(a_A+a_A^\dagger)(a_B-a_B^\dagger)
-(a_B+a_B^\dagger)(a_A-a_A^\dagger)
\Bigr].
\end{aligned}
\end{equation*}
Operators belonging to different modes commute. 
Therefore, the above identity becomes
\begin{equation*}
\begin{aligned}
L_z
=\frac{1}{2i}
\Bigl[
2a_A^\dagger a_B-2a_B^\dagger a_A
\Bigr]
=i(a_B^\dagger a_A-a_A^\dagger a_B),
\end{aligned}
\end{equation*}
which proves \Cref{eq:source-3-13b}.

Now consider the third part. In polar coordinates,
\(x=r\cos\theta\) and \(y=r\sin\theta\), and then
\[
\chi_n(x,y) = \chi_n(r,\theta)
=\frac{r^n}{\sqrt{\pi n!}}e^{-r^2/2}e^{-in\theta}.
\]
Since \(L_z\) acts as \(-i\partial_\theta\) from \Cref{eq:source-3-13a}, we have
\[
-i\partial_\theta\chi_n(r,\theta)
=-i(-in)\chi_n(r,\theta)
=-n\chi_n(r,\theta).
\]
Therefore, using \(J=-L_z/2\), we obtain
\[
L_z|\chi_n\rangle_{AB}
=-n|\chi_n\rangle_{AB},
\qquad
J|\chi_n\rangle_{AB}
=\frac n2|\chi_n\rangle_{AB},
\]
which proves \Cref{eq:source-3-14}.
\end{proof}

\begin{remark}
    We define \(J:=-L_z/2\), choosing the sign so that its eigenvalue on \(|\chi_n\rangle_{AB}\) is \(n/2\), with the same normalization convention as \(S\).
\end{remark}

\section{Discrete Circular Mode Quantum States}\label{sampled-circular-states}

We first study the concentration of the target circular mode and annular quantum states in \Cref{circular-concentration}. We then construct the annular state preparation circuit in \Cref{radial-proposal} and use it to prepare the discrete circular mode quantum state in \Cref{radial-correction}.

All circuit registers below consist of qubits and their labels appear as subscripts on quantum states. The \emph{degree register} has computational basis states \(|n\rangle_D\), where \(n\) is the degree of the Hermite state and its corresponding circular mode Fock state. The output position registers have basis states \(|j\rangle_A\) and \(|k\rangle_B\), which store integer grid indices. We write \(|j,k\rangle_{AB}:=|j\rangle_A|k\rangle_B\). The ancilla qubits \(\mathcal W_{\mathrm{prep}}\) store the candidate coordinates, acceptance bit, and auxiliary information retained during preparation, including all arithmetic and gate-synthesis workspace. The one qubit register \(F\) marks successful amplitude correction.
Write \(\mathcal W=(\mathcal W_{\mathrm{prep}},F)\) for all ancilla qubits. The output registers and ancilla qubits start in \(|0\rangle_{A,B,\mathcal W}\), and every operation retains the degree register basis state \(|n\rangle_D\). The band, coordinate, and arithmetic registers are specified in \Cref{radial-proposal}.

\paragraph{Grid and quantum states.}
Let \(N\ge2\) be the number of retained degrees and \(M=2^m\) the number of grid points in each coordinate. Recall $ h=\sqrt{\frac{2\pi}{M}}$ and $\mathcal I_M=\{-M/2,\ldots,M/2-1\}$. The \(m\)-qubit registers \(A,B\) store \(j,k\in\mathcal I_M\), respectively, with physical node values
\begin{equation*}
 x_j=jh\quad\text{for register }A,\qquad
 y_k=kh\quad\text{for register }B.
\end{equation*}

To simplify the normalization and rejection-sampling analysis, define the scaled sampling coefficients $f_{n,j,k}:=h\chi_n(x_j,y_k)$, where $\chi_n(x_j,y_k)$ is defined in \Cref{eq:cir_amp}.  For each grid node, let \(r_{jk}=\sqrt{x_j^2+y_k^2}\) and \(\theta_{jk}=\operatorname{atan2}(y_k,x_j)\), with \(\theta_{0,0}=0\). The formula for the circular mode Fock state gives

\[
w_{n,j,k}:=|f_{n,j,k}|^2
 =\frac{h^2}{\pi n!}e^{-r_{jk}^2}r_{jk}^{2n},
 \quad \hbox{and}\quad
f_{n,j,k}=\sqrt{w_{n,j,k}}\,e^{-in\theta_{jk}}.
\]

Here we use the convention \(0^0=1\). Define the total squared weight and the discrete quantum state by
\begin{equation}
 Z_{n,M}:=\sum_{j,k\in\mathcal I_M}|f_{n,j,k}|^2
 =h^2\sum_{j,k\in\mathcal I_M}|\chi_n(x_j,y_k)|^2,
 \label{eq:source-4-1a}
\end{equation}
\begin{equation}
 |\chi_{n}^{(M)}\rangle_{AB}
 :=\frac1{\sqrt{Z_{n,M}}}
   \sum_{j,k\in\mathcal I_M}f_{n,j,k}|j,k\rangle_{AB}.
 \label{eq:source-4-1b}
\end{equation}
Substituting \(f_{n,j,k}=h\chi_n(x_j,y_k)\) and \Cref{eq:source-4-1a} into \Cref{eq:source-4-1b} makes the cancellation of the common factor \(h>0\) explicit:
\[
 \begin{aligned}
 |\chi_{n}^{(M)}\rangle_{AB}
 =\frac{h\sum_{j,k\in\mathcal I_M}
       \chi_n(x_j,y_k)|j,k\rangle_{AB}}
       {h\sqrt{\sum_{j,k\in\mathcal I_M}|\chi_n(x_j,y_k)|^2}}
 =\frac{\sum_{j,k\in\mathcal I_M}
       \chi_n(x_j,y_k)|j,k\rangle_{AB}}
       {\sqrt{\sum_{j,k\in\mathcal I_M}|\chi_n(x_j,y_k)|^2}}.
 \end{aligned}
\]

Thus the coefficients \(f_{n,j,k}\) give exactly the same discrete quantum state as the direct samples \(\chi_n(x_j,y_k)\) of the continuum wavefunction. Here \(|\chi_n\rangle_{AB}\) denotes the continuum quantum state and \(|\chi_{n}^{(M)}\rangle_{AB}\) its discrete counterpart. Both have unit norm. The factor \(h\) accounts for the grid cell area \(h^2\) and makes \(Z_{n,M}\) close to one under the sampling conditions below (\Cref{qht-cor-circular-normalization}), simplifying the normalization and
success probability analysis.

Write the sampling error as \(\delta_{M,N}:=\|\Phi_{M,N}^{\dagger}\Phi_{M,N}-I_N\|\), where \((\Phi_{M,N})_{jn}=\sqrt h\,\psi_n(x_j)\).

\begin{corollary}[normalization of discrete circular mode quantum states]
\label{qht-cor-circular-normalization}
If \(\delta_{M,N}<1\), then for every \(0\le n<N\),
\begin{equation*}
 (1-\delta_{M,N})^2\le Z_{n,M}\le(1+\delta_{M,N})^2.
\end{equation*}
Equivalently,
\[
 \bigl|\sqrt{Z_{n,M}}-1\bigr|\le\delta_{M,N}.
\]
In particular, \(\delta_{M,N}\le1/2\) implies
\(1/4\le Z_{n,M}\le9/4\), uniformly over \(n<N\).
\end{corollary}

The proof is given in Appendix~\ref{appendix:circular-implementation}.
This scalar estimate will make the rejection success amplitude nearly
independent of the degree, allowing one amplification circuit to work
coherently for all \(n<N\).

\subsection{Concentration Phenomenon}
\label{circular-concentration}

In this subsection, we first establish the concentration of the target circular mode quantum state near \(r=\sqrt n\). Guided by this concentration, we introduce concentric radial bands, define the annular quantum state, and prove that its probability mass concentrates near the same radius.

The recurrence fast-forwarding identity \Cref{eq:source-3-7} from \Cref{qht-lemma-recurrence} permits direct evaluation of the target coefficients \(f_{n,j,k}\), but does not itself provide an efficient way to load them into quantum amplitudes. For \(n>0\), multiplication by \((x-iy)^n/\sqrt{n!}\) is nonunitary and cannot be applied directly as a quantum gate. Rejection sampling from a uniform quantum state over all \(M^2\) grid nodes has a success probability that decreases with \(M\), already for \(n=0\). We therefore seek an efficiently preparable initial quantum state adapted to the magnitudes of the target amplitudes.

For a fixed degree \(n\), the squared magnitudes of the target amplitudes are proportional to \(e^{-r^2}r^{2n}\), where \(r^2=x^2+y^2\). As shown in \Cref{qht-lemma-annular-concentration}, the target circular mode quantum state's probability mass concentrates in a band of constant radial width around \(r=\sqrt n\). For \(n=0\), this corresponds to concentration near the origin. This motivates an annular construction based on a distribution that is uniform within concentric radial bands of constant width, with weights that decrease geometrically with distance from the target band.

Throughout the construction, we assume the grid conditions of \Cref{qht-preparation}. In particular, $M = 2^m$ and \(h=\sqrt{\frac{2\pi}{M}}\le1\). The following lemma establishes the target circular mode quantum state's concentration near \(r=\sqrt n\). Its radial width bound motivates the band width chosen below.

\begin{lemma}[annular concentration of circular mode quantum states]
\label{qht-lemma-annular-concentration}
Assume the grid conditions of \Cref{qht-preparation}. For \(0\le n<N\),
put \(R=\sqrt n\) and \(r=\sqrt{x^2+y^2}\).

For every \(\lambda\ge0\), the continuum
circular mode quantum state and its finite grid representation satisfy
\begin{equation}
 \int_{\{|r-R|\ge\lambda\}}|\chi_n(x,y)|^2\,dx\,dy
 \le 3e^{-\lambda^2},
 \label{eq:circular-annulus-tail}
\end{equation}
\begin{equation}
 \frac1{Z_{n,M}}
 \sum_{\substack{j,k\in\mathcal I_M\\|r_{jk}-R|\ge\lambda}}w_{n,j,k}
 \le \frac{16}{Z_{n,M}}e^{-\lambda^2/2}.
 \label{eq:grid-annulus-tail}
\end{equation}
In particular, if \(\delta_{M,N}\le1/2\), then for every
\(0<\eta<1\), measuring
\(|\chi_{n}^{(M)}\rangle_{AB}\) gives a grid node
in the annulus
\begin{equation}
 |r_{jk}-\sqrt n|\le\sqrt{2\log(64/\eta)}
 \label{eq:circular-annulus-width}
\end{equation}
with probability at least \(1-\eta\). For fixed \(\eta\), the radial half-width in
\Cref{eq:circular-annulus-width} is independent of \(n\) and \(M\).
\end{lemma}

The proof is given in Appendix~\ref{appendix:circular-implementation}. The concentration established above motivates an annular initial quantum state with most of its probability mass near \(r=\sqrt n\). We construct it using concentric radial bands of constant width in the \((x,y)\) coordinates, with equal amplitudes within each band and geometric decay away from the target band. The target circular mode amplitudes generally vary within each radial band. The subsequent amplitude and phase correction accounts for this variation.

\paragraph{Radial bands.}
Let \(d_M\) be a band width in grid-index units. Since the physical width is \(h d_M\), the concentration estimate suggests choosing
\(h d_M=\Theta(1)\). For a binary implementation, take
\[
 d_M:=2^{\lfloor m/2\rfloor},\qquad K_M:=M/d_M,
\]
so that \(K_M\) is a power of two and
\(\sqrt\pi\le h d_M\le\sqrt{2\pi}\). Define
\begin{equation}
\begin{aligned}
 \mathcal S_a&:=\{(j,k)\in\mathcal I_M^2:
       a^2d_M^2\le j^2+k^2<(a+1)^2d_M^2\},
       &&0\le a<K_M,\\
 a(j,k)&:=\left\lfloor
       \frac{\sqrt{j^2+k^2}}{d_M}\right\rfloor .
\end{aligned}
\label{eq:radial-shells}
\end{equation}

Since \(\sqrt{j^2+k^2}<M=K_Md_M\) on \(\mathcal I_M^2\), these bands partition the grid. The index \(a(j,k)\) is computed by an integer square root followed by a bit shift.

For each degree, let \(b_n\) approximate the band containing \(\sqrt n\). To avoid a floating-point square root near a band boundary, choose
\[
 p=\lceil\log_2(NM)\rceil+2,\qquad
 0\le\frac1{2\pi}-a_p<2^{-p},
\]
where \(a_p\) is a binary rational, and set
\begin{equation}
 \nu_n:=\lfloor nM a_p\rfloor,\qquad
 b_n:=\left\lfloor\frac{\sqrt{\nu_n}}{d_M}\right\rfloor.
 \label{eq:radial-center}
\end{equation}
Then \(0\le n/h^2-\nu_n<2\) and
\[
 b_n\le\frac{\sqrt n}{h d_M}<b_n+2.
\]
Thus \(b_n\) is at most one band below the band containing \(\sqrt n\), and \(0\le b_n<K_M\) under the grid conditions of \Cref{qht-preparation}.

\begin{definition}[annular quantum state]
\label{def:annular-proposal-state}
Let \(a(j,k)\) be the unique index for which \((j,k)\in\mathcal S_{a(j,k)}\) in \Cref{eq:radial-shells}, and let \(b_n\) be the target band index from \Cref{eq:radial-center}. On the temporary coordinate registers \(Q=(Q_j,Q_k)\), use the tensor-product basis
\(|j,k\rangle_Q:=|j\rangle_{Q_j}\otimes|k\rangle_{Q_k}\).
For \(0\le n<N\), the annular quantum state is
\begin{equation*}
 |\mathrm{Ann}_{n,M}\rangle_Q
 :=
 \frac{\displaystyle\sum_{j,k\in\mathcal I_M}
       2^{-\frac12|a(j,k)-b_n|}|j,k\rangle_Q}
      {\displaystyle\sqrt{\sum_{j,k\in\mathcal I_M}
       2^{-|a(j,k)-b_n|}}}.
\end{equation*}
All nodes in the same band have equal amplitudes, and the squared amplitude decreases geometrically with the band distance from \(b_n\). The quantum state has positive amplitude at every grid node; the term \emph{annular} describes its concentration near radius \(\sqrt n\).
\end{definition}

\begin{figure}[H]
\centering
\begin{tikzpicture}[x=1cm,y=1cm,font=\fontsize{8}{9.5}\selectfont]
\path[use as bounding box] (0,0) rectangle (16.1,7.8);
\definecolor{qhtradheat0}{RGB}{0,0,4}
\definecolor{qhtradheat1}{RGB}{7,2,16}
\definecolor{qhtradheat2}{RGB}{14,4,28}
\definecolor{qhtradheat3}{RGB}{21,6,40}
\definecolor{qhtradheat4}{RGB}{28,8,52}
\definecolor{qhtradheat5}{RGB}{35,10,64}
\definecolor{qhtradheat6}{RGB}{42,12,75}
\definecolor{qhtradheat7}{RGB}{52,15,84}
\definecolor{qhtradheat8}{RGB}{61,17,92}
\definecolor{qhtradheat9}{RGB}{71,20,100}
\definecolor{qhtradheat10}{RGB}{80,22,108}
\definecolor{qhtradheat11}{RGB}{90,24,117}
\definecolor{qhtradheat12}{RGB}{99,27,125}
\definecolor{qhtradheat13}{RGB}{109,30,129}
\definecolor{qhtradheat14}{RGB}{120,34,128}
\definecolor{qhtradheat15}{RGB}{130,37,127}
\definecolor{qhtradheat16}{RGB}{140,41,126}
\definecolor{qhtradheat17}{RGB}{150,45,125}
\definecolor{qhtradheat18}{RGB}{161,48,124}
\definecolor{qhtradheat19}{RGB}{171,52,123}
\definecolor{qhtradheat20}{RGB}{180,57,121}
\definecolor{qhtradheat21}{RGB}{188,62,116}
\definecolor{qhtradheat22}{RGB}{195,67,111}
\definecolor{qhtradheat23}{RGB}{203,72,106}
\definecolor{qhtradheat24}{RGB}{211,78,101}
\definecolor{qhtradheat25}{RGB}{218,83,96}
\definecolor{qhtradheat26}{RGB}{226,88,91}
\definecolor{qhtradheat27}{RGB}{232,96,89}
\definecolor{qhtradheat28}{RGB}{235,106,91}
\definecolor{qhtradheat29}{RGB}{239,116,93}
\definecolor{qhtradheat30}{RGB}{242,127,95}
\definecolor{qhtradheat31}{RGB}{246,137,96}
\definecolor{qhtradheat32}{RGB}{250,147,98}
\definecolor{qhtradheat33}{RGB}{251,161,108}
\definecolor{qhtradheat34}{RGB}{251,176,122}
\definecolor{qhtradheat35}{RGB}{251,191,135}
\definecolor{qhtradheat36}{RGB}{252,207,149}
\definecolor{qhtradheat37}{RGB}{252,222,163}
\definecolor{qhtradheat38}{RGB}{252,238,177}
\definecolor{qhtradheat39}{RGB}{252,253,191}
\node[font=\bfseries\small] at (3.8,7.55) {Annular weights};
\node[font=\bfseries\small] at (11.25,7.55) {Target circular-state weights};
\begin{scope}[shift={(0.7,.85)}]
\begin{scope}
\clip (0,0) rectangle (6.2,6.2);
\node[inner sep=0pt] at (3.1,3.1)
 {\includegraphics[width=6.20429664cm,height=6.20429664cm]{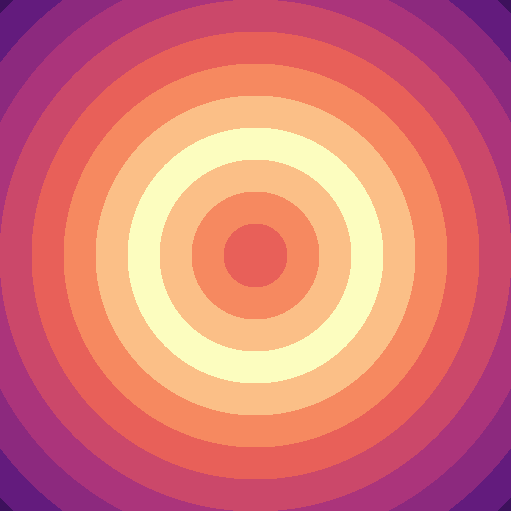}};
\end{scope}
\draw[qhtink!60,line width=.4pt] (0,0) rectangle (6.2,6.2);
\draw[qhtink!70] (0.00000,0)--(0.00000,-.09) node[below] {$-20$};
\draw[qhtink!70] (0,0.00000)--(-.09,0.00000) node[left] {$-20$};
\draw[qhtink!70] (1.55000,0)--(1.55000,-.09) node[below] {$-10$};
\draw[qhtink!70] (0,1.55000)--(-.09,1.55000) node[left] {$-10$};
\draw[qhtink!70] (3.10000,0)--(3.10000,-.09) node[below] {$0$};
\draw[qhtink!70] (0,3.10000)--(-.09,3.10000) node[left] {$0$};
\draw[qhtink!70] (4.65000,0)--(4.65000,-.09) node[below] {$10$};
\draw[qhtink!70] (0,4.65000)--(-.09,4.65000) node[left] {$10$};
\draw[qhtink!70] (6.20000,0)--(6.20000,-.09) node[below] {$20$};
\draw[qhtink!70] (0,6.20000)--(-.09,6.20000) node[left] {$20$};
\draw[cyan!40!white,dashed,line width=.55pt] (3.1,3.1) circle (1.24000);
\node[anchor=north west,text=white,inner sep=0pt] at (.16,6.03) {Dashed: $r=\sqrt n=8$};
\node[anchor=south west,text=white,fill=qhtradheat0,fill opacity=.7,text opacity=1,inner sep=3pt] at (.12,.12) {$P_n(j,k)\propto 2^{-|a(j,k)-b_n|}$};
\node at (3.1,-.52) {$x_j=hj$};
\node[anchor=east] at (0,6.42) {$y_k=hk$};
\end{scope}
\begin{scope}[shift={(8.15,.85)}]
\begin{scope}
\clip (0,0) rectangle (6.2,6.2);
\node[inner sep=0pt] at (3.1,3.1)
 {\includegraphics[width=6.20429664cm,height=6.20429664cm]{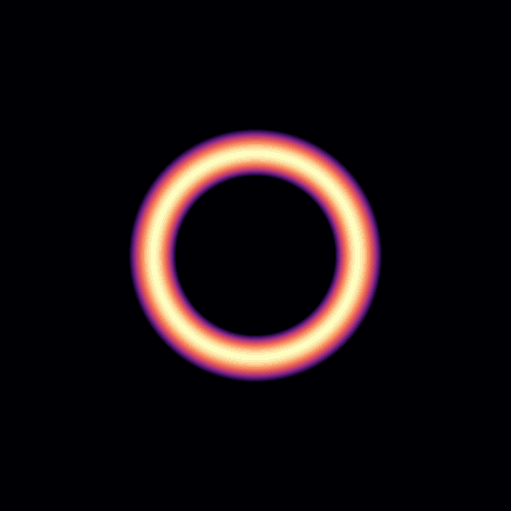}};
\end{scope}
\draw[qhtink!60,line width=.4pt] (0,0) rectangle (6.2,6.2);
\draw[qhtink!70] (0.00000,0)--(0.00000,-.09) node[below] {$-20$};
\draw[qhtink!70] (0,0.00000)--(-.09,0.00000) node[left] {$-20$};
\draw[qhtink!70] (1.55000,0)--(1.55000,-.09) node[below] {$-10$};
\draw[qhtink!70] (0,1.55000)--(-.09,1.55000) node[left] {$-10$};
\draw[qhtink!70] (3.10000,0)--(3.10000,-.09) node[below] {$0$};
\draw[qhtink!70] (0,3.10000)--(-.09,3.10000) node[left] {$0$};
\draw[qhtink!70] (4.65000,0)--(4.65000,-.09) node[below] {$10$};
\draw[qhtink!70] (0,4.65000)--(-.09,4.65000) node[left] {$10$};
\draw[qhtink!70] (6.20000,0)--(6.20000,-.09) node[below] {$20$};
\draw[qhtink!70] (0,6.20000)--(-.09,6.20000) node[left] {$20$};
\draw[cyan!40!white,dashed,line width=.55pt] (3.1,3.1) circle (1.24000);
\node[anchor=north west,text=white,inner sep=0pt] at (.16,6.03) {Dashed: $r=\sqrt n=8$};
\node[anchor=south west,text=white,fill=qhtradheat0,fill opacity=.7,text opacity=1,inner sep=3pt] at (.12,.12) {$w_{n,j,k}=|f_{n,j,k}|^2$};
\node at (3.1,-.52) {$x_j=hj$};
\node[anchor=east] at (0,6.42) {$y_k=hk$};
\end{scope}
\path[fill=qhtradheat0] (15.05,1.40000) rectangle (15.25,1.52750);
\path[fill=qhtradheat1] (15.05,1.52750) rectangle (15.25,1.65500);
\path[fill=qhtradheat2] (15.05,1.65500) rectangle (15.25,1.78250);
\path[fill=qhtradheat3] (15.05,1.78250) rectangle (15.25,1.91000);
\path[fill=qhtradheat4] (15.05,1.91000) rectangle (15.25,2.03750);
\path[fill=qhtradheat5] (15.05,2.03750) rectangle (15.25,2.16500);
\path[fill=qhtradheat6] (15.05,2.16500) rectangle (15.25,2.29250);
\path[fill=qhtradheat7] (15.05,2.29250) rectangle (15.25,2.42000);
\path[fill=qhtradheat8] (15.05,2.42000) rectangle (15.25,2.54750);
\path[fill=qhtradheat9] (15.05,2.54750) rectangle (15.25,2.67500);
\path[fill=qhtradheat10] (15.05,2.67500) rectangle (15.25,2.80250);
\path[fill=qhtradheat11] (15.05,2.80250) rectangle (15.25,2.93000);
\path[fill=qhtradheat12] (15.05,2.93000) rectangle (15.25,3.05750);
\path[fill=qhtradheat13] (15.05,3.05750) rectangle (15.25,3.18500);
\path[fill=qhtradheat14] (15.05,3.18500) rectangle (15.25,3.31250);
\path[fill=qhtradheat15] (15.05,3.31250) rectangle (15.25,3.44000);
\path[fill=qhtradheat16] (15.05,3.44000) rectangle (15.25,3.56750);
\path[fill=qhtradheat17] (15.05,3.56750) rectangle (15.25,3.69500);
\path[fill=qhtradheat18] (15.05,3.69500) rectangle (15.25,3.82250);
\path[fill=qhtradheat19] (15.05,3.82250) rectangle (15.25,3.95000);
\path[fill=qhtradheat20] (15.05,3.95000) rectangle (15.25,4.07750);
\path[fill=qhtradheat21] (15.05,4.07750) rectangle (15.25,4.20500);
\path[fill=qhtradheat22] (15.05,4.20500) rectangle (15.25,4.33250);
\path[fill=qhtradheat23] (15.05,4.33250) rectangle (15.25,4.46000);
\path[fill=qhtradheat24] (15.05,4.46000) rectangle (15.25,4.58750);
\path[fill=qhtradheat25] (15.05,4.58750) rectangle (15.25,4.71500);
\path[fill=qhtradheat26] (15.05,4.71500) rectangle (15.25,4.84250);
\path[fill=qhtradheat27] (15.05,4.84250) rectangle (15.25,4.97000);
\path[fill=qhtradheat28] (15.05,4.97000) rectangle (15.25,5.09750);
\path[fill=qhtradheat29] (15.05,5.09750) rectangle (15.25,5.22500);
\path[fill=qhtradheat30] (15.05,5.22500) rectangle (15.25,5.35250);
\path[fill=qhtradheat31] (15.05,5.35250) rectangle (15.25,5.48000);
\path[fill=qhtradheat32] (15.05,5.48000) rectangle (15.25,5.60750);
\path[fill=qhtradheat33] (15.05,5.60750) rectangle (15.25,5.73500);
\path[fill=qhtradheat34] (15.05,5.73500) rectangle (15.25,5.86250);
\path[fill=qhtradheat35] (15.05,5.86250) rectangle (15.25,5.99000);
\path[fill=qhtradheat36] (15.05,5.99000) rectangle (15.25,6.11750);
\path[fill=qhtradheat37] (15.05,6.11750) rectangle (15.25,6.24500);
\path[fill=qhtradheat38] (15.05,6.24500) rectangle (15.25,6.37250);
\path[fill=qhtradheat39] (15.05,6.37250) rectangle (15.25,6.50000);
\node[anchor=west] at (15.28,6.5) {$1$};
\node[anchor=west] at (15.28,4.8) {$10^{-1}$};
\node[anchor=west] at (15.28,3.1) {$10^{-2}$};
\node[anchor=west] at (15.28,1.4) {$10^{-3}$};
\node[align=center,font=\fontsize{8}{9.5}\selectfont] at (15.45,6.95) {Relative\\weight};
\end{tikzpicture}
\caption{Annular and target circular-state weights for
\(n=64\) and \(M=1024\), evaluated on the same Cartesian-grid nodes.
The annular weights \(P_n(j,k)\propto2^{-|a(j,k)-b_n|}\),
defined in \Cref{eq:radial-grid-proposal}, are constant within each radial band;
the target weights \(w_{n,j,k}=|f_{n,j,k}|^2\) follow the profile
\(e^{-r^2}r^{2n}\). Both panels use the same logarithmic color scale,
with each weight divided by its own panel's maximum; values at or below
\(10^{-3}\) are shown in the darkest color.
The dashed circle marks \(r=\sqrt n=8\). Only the window
\([-20,20]^2\) is displayed; the annular weights remain positive
at every node of the full grid.}
\label{fig:radial-annulus-proposal}
\end{figure}
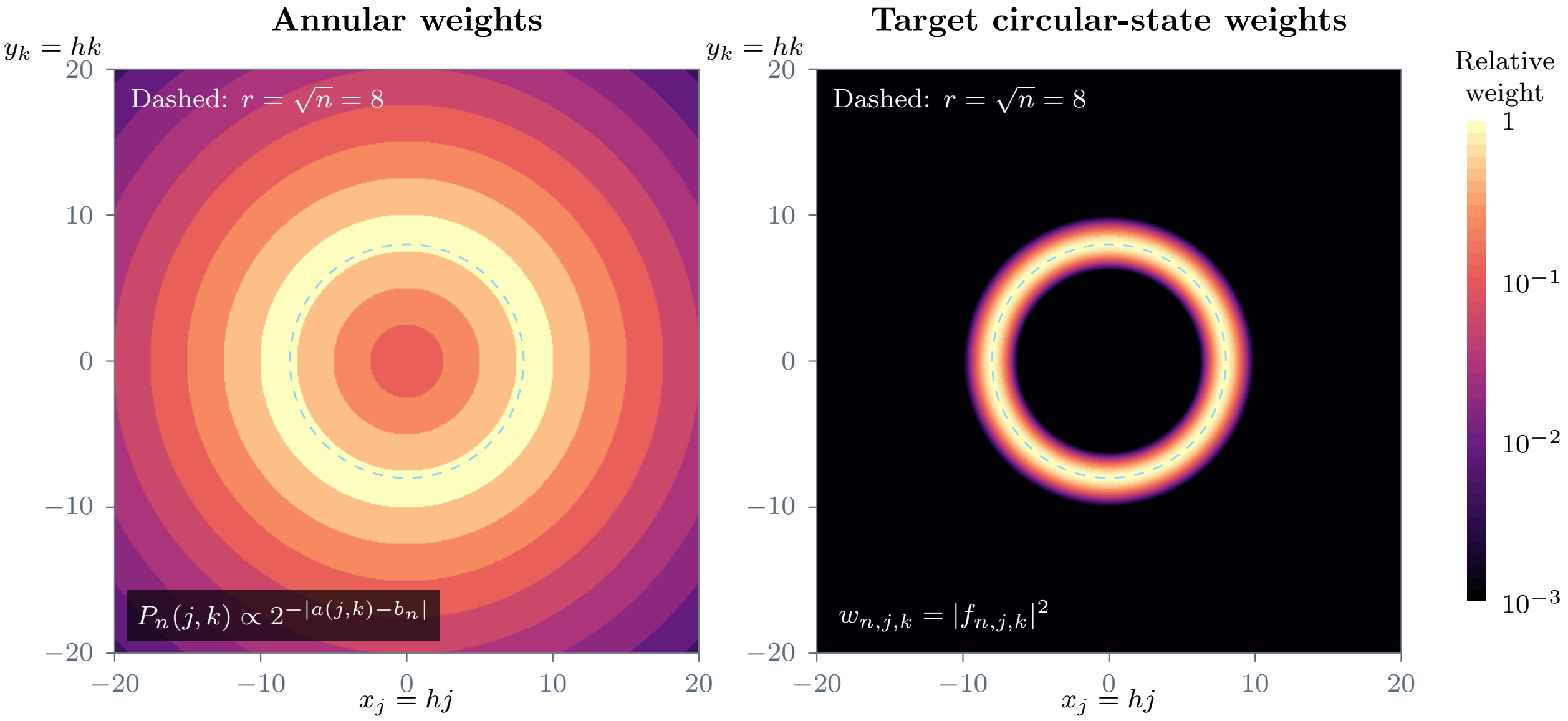

Figure~\ref{fig:radial-annulus-proposal} illustrates the shared annular geometry of the annular and target quantum states, despite their different radial profiles. The following lemma establishes concentration of the annular quantum state near \(r=\sqrt n\) for any $0 \leq n < N$, under the stated grid conditions, and its proof is given in Appendix~\ref{appendix:circular-implementation}.

\begin{lemma}[concentration of the annular quantum state]
\label{qht-lemma-annular-state-concentration}
Assume the grid conditions of \Cref{qht-preparation}. For \(0\le n<N\) and every integer \(L\ge1\), the annular quantum state \(|\mathrm{Ann}_{n,M}\rangle_Q\) of \Cref{def:annular-proposal-state} satisfies
\begin{equation}
 \sum_{\substack{j,k\in\mathcal I_M\\|a(j,k)-b_n|\ge L}}
 \left|{}_Q\langle j,k|\mathrm{Ann}_{n,M}\rangle_Q\right|^2
 \le16(L+2)2^{-L},
 \label{eq:proposal-shell-tail}
\end{equation}
and consequently
\begin{equation}
 \sum_{\substack{j,k\in\mathcal I_M\\
       |r_{jk}-\sqrt n|\ge hd_M(L+1)}}
 \left|{}_Q\langle j,k|\mathrm{Ann}_{n,M}\rangle_Q\right|^2
 \le16(L+2)2^{-L},
 \label{eq:proposal-annulus-tail}
\end{equation}
where $
r_{jk}=h\sqrt{j^2+k^2}$ is the actual radius of the grid point with index $(j,k)$.
Thus, for \(0<\eta<1\), setting
\(L_\eta=\lceil2\log_2(32/\eta)\rceil\) gives 
\begin{equation}
\sum_{\substack{j,k\in\mathcal I_M\\
       |r_{jk}-\sqrt n|\ge \sqrt{2\pi}(L_\eta+1)}}
 \left|{}_Q\langle j,k|\mathrm{Ann}_{n,M}\rangle_Q\right|^2
 \le \eta.
 \label{eq:proposal-annulus-width}
\end{equation}
For fixed \(\eta\), this radial half-width is bounded independently of
\(n\) and \(M\).
\end{lemma}

The bound has geometric tails, whereas the target bounds in \Cref{qht-lemma-annular-concentration} have Gaussian tails. A region whose inner radius reaches zero is a disk, as occurs for \(n=0\).
The annular quantum state is efficiently preparable, and \Cref{qht-lemma4a} bounds the magnitude of each target amplitude by a constant multiple of the corresponding accepted annular amplitude. This bound enables a rejection-sampling correction with constant success probability.


\subsection{Preparing the annular quantum state}
\label{radial-proposal}

Recall the definition of the annular quantum state from \cref{def:annular-proposal-state}. The band register \(T\) uses \(\log_2K_M\) qubits. The signed coordinate register \(Q_j\) uses \(m+2\) bits, covering \(\{-2M,\ldots,2M-1\}\) so that the padded annuli fit without modular wraparound. \(Q_k\) uses \(m\) bits for \(\mathcal I_M\). The flags \(H_{\mathrm{prop}}\) and \(F_{\mathrm{corr}}\) are single qubits, and \(\mathcal R\) holds reversible arithmetic scratch. Arithmetic scratch is uncomputed after each evaluation.

For \(n<N\), the ideal accepted component of \(\mathsf{PrepareAnnular}\) is the first term of \Cref{eq:annular-preparation-action}; the full unitary also retain the rejected branch. For each subroutine with error \(0<e\le1/100\), use \(B=\Theta(\log M+\log N+\log(1/e))\) bits of precision.

The desired squared amplitude is proportional to \(2^{-|a-b_n|}\) for every node in band \(a\). We first prepare the band distribution
\begin{equation}
 q_n(a):=\frac{(2a+1)2^{-|a-b_n|}}{\Sigma_{b_n}},
 \qquad
 \Sigma_b:=\sum_{a=0}^{K_M-1}(2a+1)2^{-|a-b|}.
 \label{eq:radial-shell-law}
\end{equation}
The factor \(2a+1\) is the area factor for an annulus of index space radii \(ad_M\) and \((a+1)d_M\), whose area is \(\pi d_M^2(2a+1)\). The later acceptance rotation corrects the difference between this continuous area proxy and the exact number of grid points in each band.

\begin{lemma}[band preparation]
\label{qht-lemma-prep-proposal}
The subroutine \(\mathsf{PrepareBand}\) implements
\[
 |n\rangle_D|0\rangle_T
 \longmapsto |n\rangle_D
 \sum_{a=0}^{K_M-1}\sqrt{q_n(a)}\,|a\rangle_T,
\]
with error at most \(e_{\rm band}\),
\(\widetilde O(B^3)\) gates, and \(O(B^2)\) ancilla qubits, uniformly
for \(n<N\).
\end{lemma}

After band preparation, the quantum state is
\[
 |\Omega_{1a}^{(n)}\rangle
 =|n\rangle_D\sum_{a=0}^{K_M-1}\sqrt{q_n(a)}\,|a\rangle_T
 |0\rangle_{Q,H_{\mathrm{prop}},A,B,F_{\mathrm{corr}}}.
\]
The band label has amplitude \(\sqrt{q_n(a)}\), while the coordinate registers remain at zero. We next distribute this amplitude among the coordinates associated with that band. To obtain equal amplitudes at all grid points in a band, columns containing more of those points must receive more total probability. We prepare the first coordinate \(j\), conditioned on \(a\), using continuous strip areas whose cumulative sums are efficiently computable. The later acceptance step corrects the difference between these areas and the discrete point counts. For this construction, enlarge the band by one index unit on either side:
\begin{equation}
\begin{aligned}
 L_a&:=\max\{a d_M-1,0\},&
 U_a&:=(a+1)d_M+1,\\
 A_a&:=\pi(U_a^2-L_a^2).
\end{aligned}
 \label{eq:radial-padded-annulus}
\end{equation}
Here \(L_a,U_a\) are the inner and outer radii of the enlarged annulus in index units; the corresponding radii in the \((x,y)\) coordinates are \(hL_a,hU_a\). The quantity \(A_a\) is its area in index coordinates.

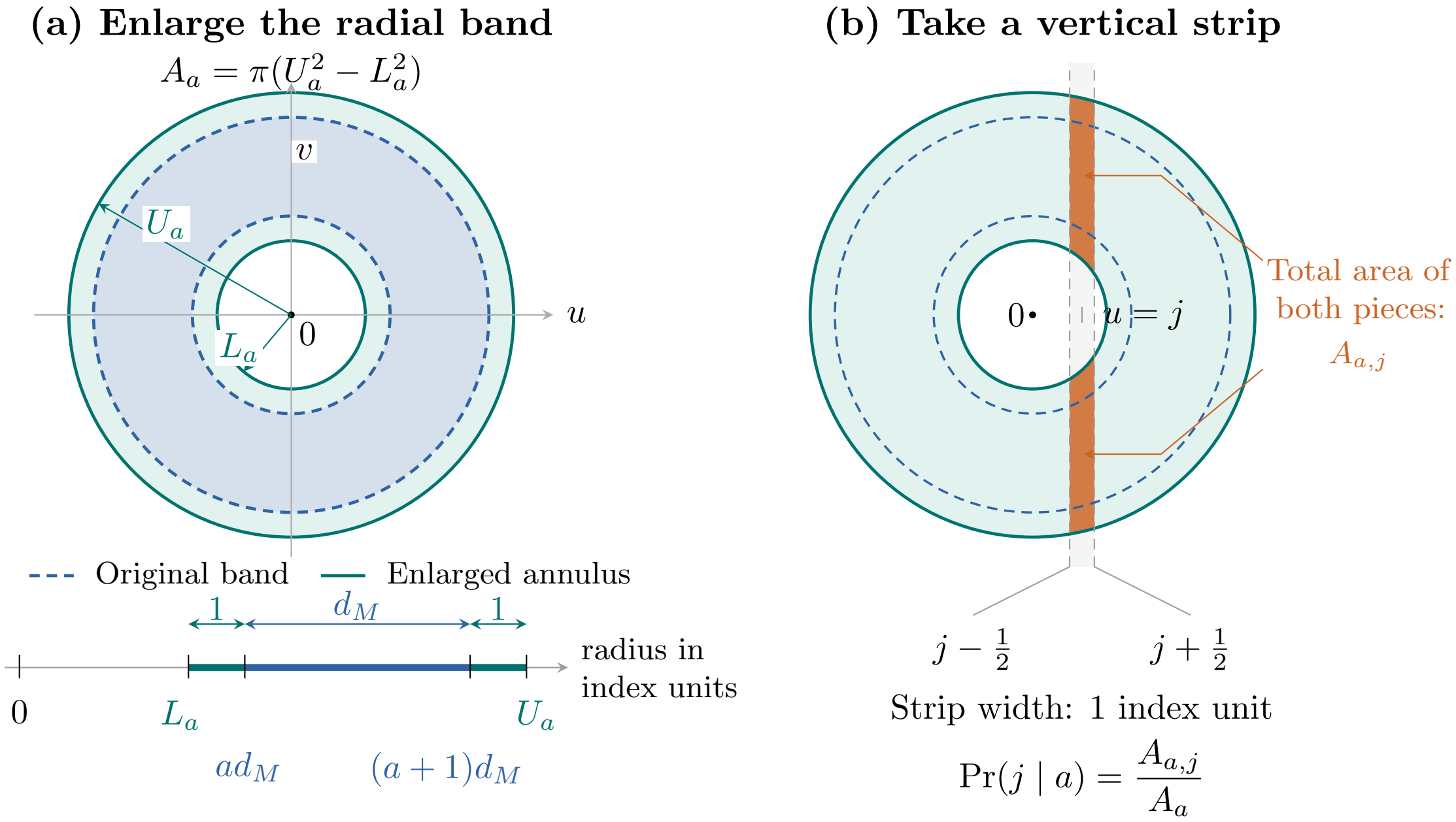
\begin{figure}[H]
\centering
\begin{tikzpicture}[x=1cm,y=1cm,font=\small,>=stealth]
\path[use as bounding box] (0,0) rectangle (15.6,8.4);
\definecolor{stripteal}{RGB}{0,115,110}
\definecolor{strippale}{RGB}{225,242,239}
\definecolor{stripblue}{RGB}{48,99,163}
\definecolor{striporange}{RGB}{203,100,35}
\node[font=\bfseries] at (3.55,8.05) {(a) Enlarge the radial band};
\node[font=\bfseries] at (11.25,8.05) {(b) Take a vertical strip};
\node at (3.55,7.58) {$A_a=\pi(U_a^2-L_a^2)$};
\begin{scope}[shift={(3.55,5.12)}]
  \fill[even odd rule,strippale]
    (0,0) circle (2.25) (0,0) circle (0.75);
  \fill[even odd rule,stripblue!20]
    (0,0) circle (2) (0,0) circle (1);
  \draw[stripteal,line width=0.9pt] (0,0) circle (2.25);
  \draw[stripteal,line width=0.9pt] (0,0) circle (0.75);
  \draw[stripblue,densely dashed,line width=0.9pt] (0,0) circle (1);
  \draw[stripblue,densely dashed,line width=0.9pt] (0,0) circle (2);
  \draw[->,gray!65] (-2.6,0)--(2.65,0) node[right,text=black] {$u$};
  \draw[->,gray!65] (0,-2.45)--(0,2.35);
  \node[right,fill=white,inner sep=1pt] at (0,1.65) {$v$};
  \fill (0,0) circle (1pt);
  \node[below right,inner sep=2pt] at (0,0) {$0$};
  \draw[->,stripteal] (0,0)--(150:2.25)
    node[pos=0.65,above,fill=white,inner sep=1pt] {$U_a$};
  \draw[->,stripteal] (0,0)--(230:0.75)
    node[pos=0.58,left,fill=white,inner sep=1pt] {$L_a$};
\end{scope}
\draw[stripblue,densely dashed,line width=0.9pt] (0.9,2.48)--(1.35,2.48);
\node[anchor=west,font=\footnotesize] at (1.43,2.48) {Original band};
\draw[stripteal,line width=0.9pt] (3.85,2.48)--(4.3,2.48);
\node[anchor=west,font=\footnotesize] at (4.38,2.48) {Enlarged annulus};
\draw[->,gray!75] (0.65,1.55)--(6.35,1.55) node[right,text=black,font=\footnotesize,align=left] {radius in\\index units};
\draw[stripblue,line width=2pt] (3.08,1.55)--(5.36,1.55);
\draw[stripteal,line width=2pt] (2.51,1.55)--(3.08,1.55);
\draw[stripteal,line width=2pt] (5.36,1.55)--(5.93,1.55);
\foreach \x in {0.8,2.51,3.08,5.36,5.93}
  \draw (\x,1.44)--(\x,1.68);
\draw[<->,stripteal] (2.51,1.99)--(3.08,1.99)
  node[midway,above,inner sep=1pt] {$1$};
\draw[<->,stripblue] (3.08,1.99)--(5.36,1.99)
  node[midway,above,inner sep=1pt] {$d_M$};
\draw[<->,stripteal] (5.36,1.99)--(5.93,1.99)
  node[midway,above,inner sep=1pt] {$1$};
\node[below] at (0.8,1.35) {$0$};
\node[below,text=stripteal] at (2.43,1.35) {$L_a$};
\node[below,text=stripblue] at (3.12,0.83) {$a d_M$};
\node[below,text=stripblue] at (5.12,0.83) {$(a+1)d_M$};
\node[below,text=stripteal] at (6.03,1.35) {$U_a$};
\begin{scope}[shift={(11.05,5.12)}]
  \fill[even odd rule,strippale]
    (0,0) circle (2.25) (0,0) circle (0.75);
  \fill[gray!8] (0.375,-2.55) rectangle (0.625,2.55);
  \begin{scope}
    \clip (0.375,-2.55) rectangle (0.625,2.55);
    \fill[even odd rule,striporange!85]
      (0,0) circle (2.25) (0,0) circle (0.75);
  \end{scope}
  \draw[stripteal,line width=0.9pt] (0,0) circle (2.25);
  \draw[stripteal,line width=0.9pt] (0,0) circle (0.75);
  \draw[stripblue,densely dashed,line width=0.65pt] (0,0) circle (1);
  \draw[stripblue,densely dashed,line width=0.65pt] (0,0) circle (2);
  \draw[gray!75,densely dashed] (0.375,-2.55)--(0.375,2.55);
  \draw[gray!75,densely dashed] (0.625,-2.55)--(0.625,2.55);
  \fill (0,0) circle (1pt);
  \node[left,inner sep=2pt] at (0,0) {$0$};
  \draw[gray!75] (0.5,-0.08)--(0.5,0.08);
  \node[right,inner sep=2pt] at (0.63,0) {$u=j$};
\end{scope}
\node[align=center,text=striporange,font=\footnotesize,text width=1.9cm]
  at (14.35,5.12) {Total area of\\both pieces:\\[2pt]$A_{a,j}$};
\draw[->,striporange] (13.38,5.67)--(12.35,6.53)--(11.57,6.53);
\draw[->,striporange] (13.38,4.57)--(12.35,3.71)--(11.57,3.71);
\draw[gray!75] (11.425,2.57)--(10.45,2.08);
\draw[gray!75] (11.675,2.57)--(12.65,2.08);
\node[below] at (10.45,2.08) {$j-\tfrac12$};
\node[below] at (12.65,2.08) {$j+\tfrac12$};
\node at (11.55,1.12) {Strip width: \(1\) index unit};
\node at (11.55,0.43) {$\displaystyle \Pr(j\mid a)=\frac{A_{a,j}}{A_a}$};
\end{tikzpicture}
\caption{Geometry for preparing the first coordinate, illustrated for
\(a=1\), \(d_M=4\), and \(j=2\).
The diagram uses index coordinates \(u=x/h\) and \(v=y/h\).
(a) In index units, the original radial band has inner and outer
radii \(a d_M\) and \((a+1)d_M\); enlarging it by one index unit
on each side gives radii \(L_a\) and \(U_a\) in the same units.
The corresponding radii in the \((x,y)\) coordinates are
\(a h d_M,(a+1)h d_M\) and \(hL_a,hU_a\), respectively.
(b) The unit-width strip at \(j\) intersects the enlarged annulus in
two orange pieces whose combined area is \(A_{a,j}\).
Dividing by the total area \(A_a\) gives the first-coordinate
probability. For \(a=0\), \(L_a=0\) and the enlarged region is a disk.}
\label{fig:annular-strip-geometry}
\end{figure}

Let \(A_{a,j}\) be the area of the enlarged annulus inside the vertical strip \([j-\tfrac12,j+\tfrac12]\times\mathbb R\). Before the acceptance correction, the ideal probability of preparing column \(j\), conditioned on band \(a\), is
\[
 \Pr(j\mid a)=\frac{A_{a,j}}{A_a},
 \qquad j\in\{-2M,\ldots,2M-1\}.
\]
The strips partition the enlarged annulus, so these probabilities sum to one. The corresponding nonnegative amplitude of \(|j\rangle_{Q_j}\) is \(\sqrt{\Pr(j\mid a)}=\sqrt{A_{a,j}/A_a}\). The strip areas and their prefix sums are differences of elementary circle-area formulas. Figure~\ref{fig:annular-strip-geometry} illustrates the enlargement and the strip area used in this distribution.

\begin{samepage}
\begin{lemma}[first-coordinate preparation]
\label{qht-lemma-prep-column}
For \(0\le a<K_M\), the subroutine \(\mathsf{PrepareColumn}\) implements
\[
 |a\rangle_T|0\rangle_{Q_j}
 \longmapsto |a\rangle_T
 \sum_{j=-2M}^{2M-1}\sqrt{\frac{A_{a,j}}{A_a}}\,|j\rangle_{Q_j},
\]
with error at most \(e_j\), \(\widetilde O(B^3)\) gates, and
\(O(B^2)\) ancilla qubits. The signed range includes every strip
intersecting the padded annulus.
\end{lemma}
\end{samepage}

Combining the first two lemmas gives amplitude \(\sqrt{q_n(a)A_{a,j}/A_a}\) on \(|a,j\rangle_{T,Q_j}\) for each fixed \(n\), while \(Q_k\) remains at zero. Within each chosen column, the required equal amplitudes are obtained by preparing the second coordinate \(k\) uniformly over the allowed indices, conditioned on \((a,j)\):
\[
 \mathcal J_{a,j}:=\{k\in\mathcal I_M:(j,k)\in\mathcal S_a\},
 \qquad
 \kappa_{a,j}:=|\mathcal J_{a,j}|,
\]
with \(\mathcal J_{a,j}=\varnothing\) and \(\kappa_{a,j}=0\)
when \(j\notin\mathcal I_M\). For \(\kappa_{a,j}>0\), this gives
\[
 \Pr(k\mid a,j)=\frac1{\kappa_{a,j}},
 \qquad k\in\mathcal J_{a,j}.
\]
Thus all allowed \(k\) values in the same column have the same conditional amplitude \(1/\sqrt{\kappa_{a,j}}\). These indices form at most two integer intervals. Their endpoints are obtained by solving the band inequalities for the positive and negative values of \(k\), using exact integer square roots, and intersecting the resulting intervals with \(\mathcal I_M\). When \(\kappa_{a,j}=0\), keep \(Q_k\) at zero; the acceptance step below rejects these columns. The \(k\) coordinate remains in \(\mathcal I_M\), and coordinates are never reduced modulo \(M\).

\begin{lemma}[second-coordinate preparation]
\label{qht-lemma-prep-row}
For \(\kappa_{a,j}>0\), the subroutine \(\mathsf{PrepareRow}\) implements
\[
 |a\rangle_T|j\rangle_{Q_j}|0\rangle_{Q_k}
 \longmapsto
 |a\rangle_T|j\rangle_{Q_j}
 \frac1{\sqrt{\kappa_{a,j}}}
 \sum_{k\in\mathcal J_{a,j}}|k\rangle_{Q_k}.
\]
For \(\kappa_{a,j}=0\), it acts as the identity on \(Q_k\). It has error at most \(e_k\), uses \(\widetilde O(B^3)\) gates and \(O(B^2)\) ancilla qubits, and computes all interval endpoints and support tests exactly.
\end{lemma}

After the band and coordinate preparations, a grid point \((j,k)\in\mathcal S_a\) with \(\kappa_{a,j}>0\) has amplitude
\[
 \sqrt{q_n(a)}\sqrt{\frac{A_{a,j}}{A_a}}\,
 \frac1{\sqrt{\kappa_{a,j}}}.
\]
This is constant within each column, but the factor \(A_{a,j}/\kappa_{a,j}\) can vary between columns. The acceptance rotation removes this remaining variation. To also obtain the desired geometric decay between bands, choose the following acceptance scale proportional to \(2a+1\):

\begin{equation}
 \widehat A_a:=\pi(d_M+1)^2(2a+1).
 \label{eq:radial-acceptance-area}
\end{equation}
We choose \(\widehat A_a\) to bound the area \(A_a\) of the enlarged annulus while retaining the factor \(2a+1\) in the band distribution. Indeed, substituting \(L_a,U_a\) gives
\[
 A_a=
 \begin{cases}
  \pi(d_M+1)^2,&a=0,\\[1mm]
  \pi d_M(d_M+2)(2a+1),&a\ge1.
 \end{cases}
\]
Since \(d_M(d_M+2)=(d_M+1)^2-1\), this proves \(A_a\le\widehat A_a\). Among bounds of the form \(A_a\le c(2a+1)\) with \(c\) independent of \(a\), the coefficient \(c=\pi(d_M+1)^2\) is the smallest possible, because the band \(a=0\) already requires this value. Moreover, \(\widehat A_0=A_0\), and
\[
 \frac{\widehat A_a}{A_a}
 =1+\frac1{d_M(d_M+2)}
 \qquad(a\ge1).
\]
Thus the factor \(A_a/\widehat A_a\) used in the acceptance rotation of \Cref{eq:radial-flattening} is at most one and introduces only a small additional loss in acceptance probability.

The factor \(2a+1\) also gives the desired radial dependence: as established in \Cref{qht-lemma-prep-candidate}, each accepted grid point in band \(a\) has squared amplitude
\[
 \frac{q_n(a)}{\widehat A_a}
 =\frac{(2a+1)2^{-|a-b_n|}}
        {\Sigma_{b_n}\,\pi(d_M+1)^2(2a+1)}
 =\frac{2^{-|a-b_n|}}{\pi(d_M+1)^2\Sigma_{b_n}}.
\]
The area factor therefore cancels, leaving the required geometric decay \(2^{-|a-b_n|}\) in the squared amplitudes.

Every unit square centered at a grid node of \(\mathcal S_a\) lies inside the enlarged annulus, because its points are at distance less than one from its center. Thus \(\kappa_{a,j}\le A_{a,j}\). For \(\kappa_{a,j}>0\), the current squared amplitude is \(q_n(a)A_{a,j}/(A_a\kappa_{a,j})\). To obtain the desired accepted squared amplitude \(q_n(a)/\widehat A_a\), we use the ratio of the desired value to the current value as the acceptance probability. Rotate the acceptance flag \(|0\rangle_{H_{\mathrm{prop}}}\) so that its probability of being one is
\begin{equation}
 \gamma_{a,j}:=\frac{\kappa_{a,j} A_a}{A_{a,j}\widehat A_a}\le1.
 \label{eq:radial-flattening}
\end{equation}

Set \(\gamma_{a,j}=0\) when \(\kappa_{a,j}=0\). The following lemma shows that applying this rotation after the three preparation subroutines gives the required annular amplitudes on the accepted component, with constant acceptance probability.

\begin{lemma}[annular-state acceptance]
\label{qht-lemma-prep-candidate}
Assume the grid conditions of \Cref{qht-preparation}.
The subroutine \(\mathsf{AcceptAnnularState}\) has ideal action
\[
 |a\rangle_T|j,k\rangle_Q|0\rangle_{H_{\mathrm{prop}}}
 \longmapsto
 |a\rangle_T|j,k\rangle_Q
 \bigl(\sqrt{1-\gamma_{a,j}}\,|0\rangle_{H_{\mathrm{prop}}}
       +\sqrt{\gamma_{a,j}}\,|1\rangle_{H_{\mathrm{prop}}}\bigr),
\]
where \(\gamma_{a,j}\) is given by \Cref{eq:radial-flattening}
and is zero on empty columns. This rotation can be implemented
with error at most \(e_{\rm accept}\), using
\(\widetilde O(B^2)\) gates and \(O(B^2)\) ancilla qubits,
with all arithmetic ancilla qubits cleared.

For each \(0\le n<N\), the ideal composition of
\(\mathsf{PrepareBand}\), \(\mathsf{PrepareColumn}\),
\(\mathsf{PrepareRow}\), and this rotation produces
\Cref{eq:radial-proposal-action}. In its accepted component,
the basis state
\[
 |a(j,k)\rangle_T|j,k\rangle_Q|1\rangle_{H_{\mathrm{prop}}}
\]
has nonnegative amplitude \(\sqrt{P_n(j,k)}\), where
\begin{equation}
 P_n(j,k):=
 \frac{2^{-|a(j,k)-b_n|}}
      {\pi(d_M+1)^2\Sigma_{b_n}},
 \qquad (j,k)\in\mathcal I_M^2.
 \label{eq:radial-grid-proposal}
\end{equation}
Thus \(P_n(j,k)\) is the joint probability of observing the
coordinate pair \((j,k)\) and the acceptance outcome
\(H_{\mathrm{prop}}=1\). The total acceptance probability is
\[
 p_{n,M}^{\mathrm{ann}}
 =\Pr(H_{\mathrm{prop}}=1)
 =\sum_{j,k\in\mathcal I_M}P_n(j,k)
 \in[4/75,1].
\]
After the exact band erasure of
\Cref{qht-lemma-prep-shell-erasure}, this outcome heralds
\(|\mathrm{Ann}_{n,M}\rangle_Q\) of
\Cref{def:annular-proposal-state}, whose normalized amplitude
at \((j,k)\) is \(\sqrt{P_n(j,k)/p_{n,M}^{\mathrm{ann}}}\).
These amplitudes and probabilities refer to the ideal circuit;
the preparation algorithm retains both flag outcomes coherently. 
\end{lemma}

Combining band preparation, coordinate preparation, and acceptance gives the intermediate quantum state before band erasure:
\begin{equation}
\begin{aligned}
 |\Omega_{1b}^{(n)}\rangle
 =|n\rangle_D\Biggl[
 \sum_{j,k\in\mathcal I_M}\sqrt{P_n(j,k)}
 |a(j,k)\rangle_T|j,k\rangle_Q|1\rangle_{H_{\mathrm{prop}}}
 +|\mathrm{fail}_n\rangle_{T,Q}|0\rangle_{H_{\mathrm{prop}}}
 \Biggr]|0\rangle_{A,B,F_{\mathrm{corr}}}.
\end{aligned}
 \label{eq:radial-proposal-action}
\end{equation}
The failure vector is not normalized separately. Its squared norm is \(1-p_{n,M}^{\mathrm{ann}}\).

To see why the accepted amplitudes are equal within each band, consider an accepted \((j,k)\in\mathcal S_a\). Its squared amplitude is
\begin{equation*}
 q_n(a)\,
 \frac{A_{a,j}}{A_a}\,
 \frac1{\kappa_{a,j}}\,
 \frac{\kappa_{a,j} A_a}{A_{a,j}\widehat A_a}
 =\frac{q_n(a)}{\widehat A_a}
 =P_n(j,k).
\end{equation*}
The area and count factors cancel. Since all accepted amplitudes are nonnegative, the amplitude at each grid point is
\[
 \sqrt{P_n(j,k)}
 =\frac{2^{-|a(j,k)-b_n|/2}}
        {\sqrt{\pi(d_M+1)^2\Sigma_{b_n}}}.
\]
This realizes both requirements stated at the start: points in the same band have equal amplitudes, and the common amplitude decreases geometrically with distance from the target band. Normalizing the accepted component multiplies all these amplitudes by the same factor, preserving both properties. Every grid point has positive amplitude. The accepted component is subnormalized because the circuit retains the \(H_{\mathrm{prop}}=0\) component. Equivalently, the annular quantum state of \Cref{def:annular-proposal-state} can be written as
\begin{equation}
 |\mathrm{Ann}_{n,M}\rangle_Q
 =
 \frac{\displaystyle\sum_{j,k\in\mathcal I_M}
       \sqrt{P_n(j,k)}\,|j,k\rangle_Q}
      {\displaystyle\sqrt{\sum_{j,k\in\mathcal I_M}P_n(j,k)}}.
 \label{eq:annular-proposal-weights}
\end{equation}

The accepted amplitudes now have the desired annular profile, but the band label remains in \(T\). Since \(a=a(j,k)\) on each accepted grid point, the next subroutine recovers this label from the coordinates and erases it. Computing \(a(j,k)\) and XORing it into \(T\) resets the redundant label without measuring it. This leaves the annular quantum state on \(Q\) while preserving its amplitudes and their coherence.

\begin{lemma}[exact band erasure]
\label{qht-lemma-prep-shell-erasure}
The subroutine \(\mathsf{EraseBand}\) implements the exact map
\[
 |a\rangle_T|j,k\rangle_Q|1\rangle_{H_{\mathrm{prop}}}
 \longmapsto
 |a\mathbin{\oplus}a(j,k)\rangle_T|j,k\rangle_Q|1\rangle_{H_{\mathrm{prop}}}
\]
on \(n<N\) and \(j,k\in\mathcal I_M\), and acts as the identity otherwise, including on \(H_{\mathrm{prop}}=0\). It uses \(\widetilde O(B^2)\) gates and \(O(B^2)\) reusable ancilla qubits, all of which are cleared. On the ideal accepted component produced by the preceding steps, it resets \(T\) to zero and preserves the rejection vector, giving \Cref{eq:annular-preparation-action}.
\end{lemma}

The final band-erasure step gives the ideal action of the complete
\(\mathsf{PrepareAnnular}\) subroutine:
\begin{equation}
\begin{aligned}
 |n\rangle_D|0\rangle_{A,B,\mathcal W}
 \longmapsto |n\rangle_D\Bigl[
 \sqrt{p_{n,M}^{\mathrm{ann}}}\,
 |0\rangle_T|\mathrm{Ann}_{n,M}\rangle_Q|1\rangle_{H_{\mathrm{prop}}}
 +|\mathrm{fail}_n\rangle_{T,Q}|0\rangle_{H_{\mathrm{prop}}}
 \Bigr]|0\rangle_{A,B,\mathcal R,F_{\mathrm{corr}}}.
\end{aligned}
 \label{eq:annular-preparation-action}
\end{equation}
Its accepted coefficient at each node remains \(\sqrt{P_n(j,k)}\).
Thus the construction of the circular mode quantum state uses the full
flagged output quantum state, with no intermediate measurement or normalization.

The five lemmas now specify a complete construction: band and coordinate preparation assign the initial amplitudes, acceptance corrects them to the annular profile, and band erasure removes the remaining auxiliary label. Algorithm~\ref{alg:prepare-annular} composes these subroutines in this order and retains both flag outcomes coherently. It performs no intermediate postselection and does not evaluate the normalization sum in \Cref{eq:annular-proposal-weights}. \Cref{qht-lemma-prefix-implementation} in Appendix~\ref{appendix:circular-implementation} establishes the shared precision and resource bounds for these subroutines, including arithmetic, angle approximation, and gate-synthesis errors.

\paragraph{Annular-state preparation algorithm.}
Algorithm~\ref{alg:prepare-annular} is a unitary subroutine: it retains its acceptance flag and all rejection components, so it can be called coherently and inverted within amplitude amplification. All steps act as the identity on degree labels \(n\ge N\).\ The quantum-state descriptions below refer to the ideal operations.

\begin{algorithm}[H]
\caption{\(\mathsf{PrepareAnnular}\): coherent preparation of an annular quantum state}
\label{alg:prepare-annular}
\small
\begin{algorithmic}[1]
\Require Input quantum state \(\sum_{n<N}\alpha_n|n\rangle_D|0\rangle_{\mathcal W_{\mathrm{prep}}}\), with \(\sum_n|\alpha_n|^2=1\), and the conditions of \Cref{qht-lemma-radial-proposal}.
\Ensure A unitary approximation to \Cref{eq:annular-preparation-action}, extended linearly in \(n\), with error at most \(e_{\rm prop}\).
\Statex Displays describe ideal operations. The last two show accepted components. Rejected components remain coherent.
\Statex Unless restricted further, sums use \(0\le n<N\), \(0\le a<K_M\), and \(-2M\le j<2M\).

\Procedure{PrepareAnnular}{$D,T,Q,H_{\mathrm{prop}},\mathcal R;M,N,e_{\rm prop}$}
 \State Set \(e_{\rm band}=e_j=e_k=e_{\rm accept}=e_{\rm prop}/4\)
 and \(B=\Theta(\log M+\log N+\log(1/e_{\rm prop}))\)
 as in \Cref{qht-lemma-prefix-implementation}.
 \State Use \Cref{qht-lemma-prep-proposal} to prepare the band labels:
 \Statex \(\displaystyle
 \sum_n\alpha_n|n\rangle_D
 \sum_a\sqrt{q_n(a)}\,|a\rangle_T|0\rangle_{Q,H_{\mathrm{prop}},\mathcal R}.
 \)
 \State Use \Cref{qht-lemma-prep-column} to prepare \(j\), controlled on \(a\):
 \Statex \(\displaystyle
 \sum_{n,a,j}\alpha_n\sqrt{\frac{q_n(a)A_{a,j}}{A_a}}\,
 |n\rangle_D|a\rangle_T|j\rangle_{Q_j}|0\rangle_{Q_k,H_{\mathrm{prop}},\mathcal R}.
 \)
 \State Use \Cref{qht-lemma-prep-row} to prepare \(k\), controlled on \((a,j)\):
 \Statex \(\displaystyle
 \sum_{n,a,j}\alpha_n\sqrt{\frac{q_n(a)A_{a,j}}{A_a}}\,
 |n\rangle_D|a\rangle_T|j\rangle_{Q_j}
 \otimes
 \begin{cases}
 \displaystyle\frac1{\sqrt{\kappa_{a,j}}}
 \sum_{k\in\mathcal J_{a,j}}|k\rangle_{Q_k},
 &\kappa_{a,j}>0,\\[2mm]
 |0\rangle_{Q_k},&\kappa_{a,j}=0
 \end{cases}
 \otimes|0\rangle_{H_{\mathrm{prop}},\mathcal R}.
 \)
 \State Apply the acceptance rotation of \Cref{qht-lemma-prep-candidate},
 giving the accepted component
 \Statex \(\displaystyle
 \sum_n\sum_{j,k\in\mathcal I_M}\alpha_n\sqrt{P_n(j,k)}\,
 |n\rangle_D|a(j,k)\rangle_T|j,k\rangle_Q|1\rangle_{H_{\mathrm{prop}}}|0\rangle_{\mathcal R}.
 \)
 \State On \(H_{\mathrm{prop}}=1\) and \(j,k\in\mathcal I_M\), erase the band index
 exactly (\Cref{qht-lemma-prep-shell-erasure}), giving
 \Statex \(\displaystyle
 \sum_n\alpha_n\sqrt{p_{n,M}^{\mathrm{ann}}}\,
 |n\rangle_D|0\rangle_T|\mathrm{Ann}_{n,M}\rangle_Q
 |1\rangle_{H_{\mathrm{prop}}}|0\rangle_{\mathcal R}.
 \)
\EndProcedure
\end{algorithmic}
\end{algorithm}

\begin{lemma}[Preparation of annular quantum states]
\label{qht-lemma-radial-proposal}
Let \(N\ge2\), \(M=2^m\), \(N\le\pi M/32\), and
\(0<e_{\rm prop}\le1/100\). Write \(U_{\mathrm{ann}}\) for the unitary
circuit implemented by Algorithm~\ref{alg:prepare-annular}, acting on
registers \(D,T,Q,H_{\mathrm{prop}},\mathcal R\). For every input
\(|\alpha\rangle_D=\sum_{n=0}^{N-1}\alpha_n|n\rangle_D\), it satisfies
\[
\begin{aligned}
\Biggl\|&
 U_{\mathrm{ann}}
 \bigl(|\alpha\rangle_D|0\rangle_{T,Q,H_{\mathrm{prop}},\mathcal R}\bigr)
 -\sum_{n=0}^{N-1}\alpha_n|n\rangle_D
 \Bigl[
   \sqrt{p_{n,M}^{\mathrm{ann}}}\,
   |0\rangle_T|\mathrm{Ann}_{n,M}\rangle_Q
   |1\rangle_{H_{\mathrm{prop}}}\\
&\hspace{8em}
   +|\mathrm{fail}_n\rangle_{T,Q}
    |0\rangle_{H_{\mathrm{prop}}}
 \Bigr]|0\rangle_{\mathcal R}
\Biggr\|\le e_{\rm prop}.
\end{aligned}
\]
Here \(p_{n,M}^{\mathrm{ann}}\) and \(|\mathrm{fail}_n\rangle_{T,Q}\)
are as in \Cref{eq:annular-preparation-action}, with
\(\|\mathrm{fail}_n\|^2=1-p_{n,M}^{\mathrm{ann}}\).
Registers \(A,B,F_{\mathrm{corr}}\) are unchanged.
The circuit approximately prepares \(|\mathrm{Ann}_{n,M}\rangle_Q\)
for every \(n<N\) with constant success probability, using
\(\widetilde O(B^3)\) gates and \(O(B^2)\) ancilla qubits,
where \(B=\Theta(\log M+\log N+\log(1/e_{\rm prop}))\).
It retains the degree register \(D\) coherently and implements
the ideal flagged preparation with operator-norm error at most
\(e_{\rm prop}\) on input quantum states with the arithmetic ancilla
qubits set to zero.
\end{lemma}

\begin{proof}
Apply \Cref{qht-lemma-prep-proposal,qht-lemma-prep-column,qht-lemma-prep-row,qht-lemma-prep-candidate} in the order of
Algorithm~\ref{alg:prepare-annular}. Their ideal composition gives
\Cref{eq:radial-proposal-action}, with the arithmetic ancilla qubits
set to zero and the rejected component supported on \(H_{\mathrm{prop}}=0\).
By \Cref{qht-lemma-prep-candidate}, its acceptance probability satisfies
\begin{equation*}
 p_{n,M}^{\mathrm{ann}}
 :=\sum_{j,k\in\mathcal I_M}P_n(j,k),
 \qquad
 \frac4{75}\le p_{n,M}^{\mathrm{ann}}\le1.
\end{equation*}
The exact operation in \Cref{qht-lemma-prep-shell-erasure} then
clears \(T\) on acceptance and gives
\Cref{eq:annular-preparation-action}, preserving the failure vector.
Each step preserves \(D\), so this action extends linearly to arbitrary
degree superpositions. Both flag outcomes remain coherent, and no
normalization sum or intermediate postselection is required.

For the implementation, choose the four approximate-step errors as
\(e_{\rm band}=e_j=e_k=e_{\rm accept}=e_{\rm prop}/4\).
The step lemmas give a common invariant subspace with the arithmetic
ancilla qubits set to zero, so unitary telescoping bounds the total error by
\[
 e_{\rm band}+e_j+e_k+e_{\rm accept}=e_{\rm prop}.
\]
Band erasure is exact. The three preparation calls each cost
\(\widetilde O(B^3)\) gates; acceptance and band erasure each cost
\(\widetilde O(B^2)\). Their ancilla qubits are cleared after every
call and reused, giving total cost \(\widetilde O(B^3)\) and
\(O(B^2)\) ancilla qubits.
Finally, the implemented acceptance probability differs from the
ideal one by at most \(2e_{\rm prop}\), and hence is at least
\(4/75-2e_{\rm prop}\ge1/30\).
\end{proof}

\subsection{Preparing the discrete circular mode quantum state}
\label{radial-correction}

The annular preparation circuit of \Cref{radial-proposal} supplies the initial amplitudes. We now combine amplitude and phase correction, uncomputation, and amplitude amplification to obtain the target circular mode quantum state.

Our goal is to construct a unitary circuit \(U_{\mathrm{circ}}\) that prepares the normalized finite grid representation of each circular mode Fock state \(|\chi_n\rangle_{AB}\), coherently for all degrees
\(0\le n<N\), that is, 
\[
|n\rangle_D|0\rangle_{A,B,\mathcal W} \longmapsto
|n\rangle_D|\chi_{n}^{(M)}\rangle_{AB}|0\rangle_{\mathcal W},
\qquad 0\le n<N.
\]
Here \(|\chi_{n}^{(M)}\rangle_{AB}\) is the discrete circular mode quantum state defined in \Cref{eq:source-4-1b}. For an input quantum state
\(|\alpha\rangle_D=\sum_{n=0}^{N-1}\alpha_n|n\rangle_D\) and an error parameter \(0<\eta\le1/10\), the circuit must satisfy
\begin{equation}
\begin{aligned}
 \Bigl\|&U_{\mathrm{circ}}
 \bigl(|\alpha\rangle_D|0\rangle_{A,B,\mathcal W}\bigr)
 -\sum_{n=0}^{N-1}\alpha_n|n\rangle_D
 |\chi_{n}^{(M)}\rangle_{AB}|0\rangle_{\mathcal W}
 \Bigr\|\le\eta
 \end{aligned}
 \label{eq:prep-guarantee}
\end{equation}
for every such input quantum state. This provides the state-preparation stage of the QHT; Section~\ref{sec:qht} then erases the degree label and converts the circular mode quantum states to Hermite states.

\paragraph{Construction overview.}
Using this radial structure, Algorithm~\ref{alg:prepare-circular} prepares the target circular mode quantum state \Cref{eq:source-4-1b} in four stages:
\begin{enumerate}
\item Prepare a flagged annular quantum state.
\item Apply rejection sampling and phase correction to produce a successful
component proportional to the target circular mode quantum state.
\item Uncompute the preparation ancilla qubits on the successful component.
\item Amplify the success probability.
\end{enumerate}

Stage~1 calls \(\mathsf{PrepareAnnular}\) (Algorithm~\ref{alg:prepare-annular}) to prepare a flagged annular quantum state in the temporary coordinate registers \(Q=(Q_j,Q_k)\). Its ideal accepted component has unnormalized amplitudes \(\sqrt{P_n(j,k)}\) and acceptance flag \(|1\rangle_{H_{\mathrm{prop}}}\) (\Cref{qht-lemma-radial-proposal,eq:annular-preparation-action}). The labels \(j,k\) represent positions \((x_j,y_k)=(jh,kh)\) of the two oscillator modes. Both flag outcomes remain coherent. Stage~2 copies the accepted coordinate labels into the output mode registers \(A,B\).

\paragraph{Why the annular proposal works.}
\label{circular-state-overlap}
The annular accepted amplitudes are positive and have the correct
geometric radial envelope. Multiplying them by the target phase
\(e^{-in\theta_{jk}}\) and the rejection-sampling factor
\(\sqrt{w_{n,j,k}/(C_*P_n(j,k))}\) produces exactly
\(f_{n,j,k}/\sqrt{C_*}\). The pointwise estimate
\Cref{qht-lemma4a} makes this correction valid on every grid node;
the success probability is \(Z_{n,M}/C_*=\Theta(1)\) by
\Cref{qht-cor-circular-normalization}. No normalization sum is
computed by the circuit.

\begin{algorithm}[H]
\caption{\(\mathsf{PrepareCircular}\): radial preparation on the Cartesian grid}
\label{alg:prepare-circular}
\small
\begin{algorithmic}[1]
\Require Input quantum state \(\sum_{n<N}\alpha_n|n\rangle_D|0\rangle_{A,B,\mathcal W}\),
with \(\sum_n|\alpha_n|^2=1\), and the conditions of \Cref{qht-preparation}.
\Ensure Output quantum state within norm distance \(\eta\) of
\(\sum_{n<N}\alpha_n|n\rangle_D
|\chi_{n}^{(M)}\rangle_{AB}|0\rangle_{\mathcal W}\).
\Statex Intermediate displays give the ideal accepted components.
Rejected components remain coherent.
\Procedure{PrepareCircular}{$D,A,B;M,N,\eta$}
 \State Set \(e_{\rm prop}=e_{\rm amp}=e_{\rm phase}=e_{\rm gates}
 =\eta/328\) as in \Cref{eq:prep-error-budget}.
 \State Apply \(\mathsf{PrepareAnnular}\) to prepare the flagged annular
 quantum state (Algorithm~\ref{alg:prepare-annular},
 \Cref{qht-lemma-radial-proposal}), with accepted component
 \Statex \(\displaystyle
 \sum_{n<N}\alpha_n\sqrt{p_{n,M}^{\mathrm{ann}}}\,
 |n\rangle_D|\mathrm{Ann}_{n,M}\rangle_Q
 |1\rangle_{H_{\mathrm{prop}}}|0\rangle_{A,B,T,\mathcal R,F_{\mathrm{corr}}}.
 \)
 \State On \(H_{\mathrm{prop}}=1\), reversibly copy the coordinates into registers \(A,B\) and
 correct their amplitudes and phases, with success flag \(F_{\mathrm{corr}}\)
 (\Cref{qht-lemma-prep-correction}), to obtain
 \Statex \(\displaystyle
 \frac1{\sqrt{C_*}}\sum_{n<N}\sum_{j,k\in\mathcal I_M}
 \alpha_n f_{n,j,k}|n\rangle_D|j,k\rangle_Q|j,k\rangle_{AB}
 |1\rangle_{H_{\mathrm{prop}}}|1\rangle_{F_{\mathrm{corr}}}|0\rangle_{T,\mathcal R}.
 \)
 \State On \(F_{\mathrm{corr}}=1\), uncompute the preparation ancilla qubits
 \(\mathcal W_{\mathrm{prep}}\) (\Cref{qht-lemma3}), giving
 \Statex \(\displaystyle
 \sum_{n<N}\alpha_n\sqrt{\frac{Z_{n,M}}{C_*}}\,
 |n\rangle_D|\chi_n^{(M)}\rangle_{AB}
 |0\rangle_{\mathcal W_{\mathrm{prep}}}|1\rangle_{F_{\mathrm{corr}}}.
 \)
 \Statex Denote the implemented composition of these three stages by
 \(\widetilde U_{\rm flag}\).
 \State Apply 20 amplitude-amplification iterations using
 \(\widetilde U_{\rm flag}\) and its exact circuit inverse, then reset
 \(F_{\mathrm{corr}}\), as in \Cref{eq:prep-amplification-circuit}
 (\Cref{qht-lemma-prep-normalization}), to prepare, up to norm error
 \(\eta\),
 \Statex \(\displaystyle
 \sum_{n<N}\alpha_n|n\rangle_D|\chi_n^{(M)}\rangle_{AB}
 |0\rangle_{\mathcal W}.
 \)
\EndProcedure
\end{algorithmic}
\end{algorithm}

\begin{samepage}
\begin{theorem}[Coherent preparation of discrete circular mode quantum states]
\label{qht-preparation}
Let \(N\ge2\), \(0<\eta\le1/10\), and \(M=2^m\) satisfy
\[
 N\le\frac{\pi M}{32},
 \qquad
 \delta_{M,N}\le\frac{\eta}{4}.
\]
Then Algorithm~\ref{alg:prepare-circular} has a unitary implementation
\(U_{\mathrm{circ}}\) satisfying \Cref{eq:prep-guarantee}.
For a sufficiently large bit precision
\(B=\Theta(\log M+\log N+\log(1/\eta))\), including guard bits, it uses
\begin{equation}
 \widetilde O(B^3)\ \text{two-qubit gates},\qquad
 O(B^2)\ \text{ancilla qubits}.
 \label{eq:prep-cost}
\end{equation}
\end{theorem}
\end{samepage}

\paragraph{Quantum rejection sampling and amplitude amplification}
The following results implement the remaining stages of Algorithm~\ref{alg:prepare-circular}. We use the standard flagged rejection-sampling circuit of \Cref{thm:standard-quantum-rejection-sampling}. Its controlled rotation is specified in \Cref{eq:quantum-rejection-rotation} and implemented in Appendix~\ref{appendix:flagged-rejection-sampling}. The following proposition adds the initial proposal flag and the target phase; both flags are retained coherently.

\begin{proposition}[Rejection sampling with an initial acceptance flag and target phases]
\label{prop:flagged-quantum-rejection-sampling} 

Suppose a unitary \(U\) prepares
\[
 U|0\rangle_{Q,\mathcal A,H_{\mathrm{prop}}}
 =\sum_u\sqrt{P_u}\,|u\rangle_Q|g_u\rangle_{\mathcal A}|1\rangle_{H_{\mathrm{prop}}}
   +|r\rangle_{Q,\mathcal A,H_{\mathrm{prop}}},
\]
where \(u\) ranges over a finite label set, \(|u\rangle_Q\) are computational-basis states, \(|g_u\rangle_{\mathcal A}\) are normalized auxiliary states, \(P_u\ge0\), and \(|r\rangle\) is supported on \(H_{\mathrm{prop}}=0\). Let \(w_u\ge0\) and \(\phi_u\in\mathbb R\), assume \(Z:=\sum_u w_u>0\), and require \(w_u=0\) whenever \(P_u=0\).
Define
\[
 C:=\max_{u:P_u>0}\frac{w_u}{P_u}.
\]
Then \(C>0\) and \(w_u\le CP_u\) for every label \(u\). On \(H_{\mathrm{prop}}=1\), apply \(\operatorname{diag}(1,e^{i\phi_u})R_y(2\arcsin\rho_u)\) to a fresh flag \(F_{\mathrm{corr}}\), where \(R_y\) is the rotation in \Cref{eq:radial-ry}.
\[
 \rho_u:=\sqrt{\frac{w_u}{CP_u}},
\]
with \(\rho_u=0\) when \(P_u=0\); act as the identity on \(H_{\mathrm{prop}}=0\). The resulting \(F_{\mathrm{corr}}=1\) component is
\[
 \frac1{\sqrt C}\sum_u\sqrt{w_u}\,e^{i\phi_u}
 |u\rangle_Q|g_u\rangle_{\mathcal A}|1\rangle_{H_{\mathrm{prop}}}|1\rangle_{F_{\mathrm{corr}}},
\]
with success probability \(Z/C\). The circuit uses one call to \(U\) and one controlled correction, including its numerical computation and uncomputation. Both flag outcomes are retained. The auxiliary quantum states \(|g_u\rangle_{\mathcal A}\) are unchanged. The same conclusions hold with any known upper bound \(\bar C\ge C\) in place of \(C\) throughout the construction.
\end{proposition}

The proof applies the correction in \Cref{thm:standard-quantum-rejection-sampling} to the component with initial flag \(H_{\mathrm{prop}}=1\), then adds the target phases on the component with final flag \(F_{\mathrm{corr}}=1\). The detailed derivation is given in Appendix~\ref{appendix:circular-implementation}.

For our annular construction, we use the upper-bound version of \Cref{prop:flagged-quantum-rejection-sampling} with \(u=(j,k)\), weights \(P_n(j,k)\) and \(w_{n,j,k}\), and phase \(-n\theta_{jk}\). The following pointwise bound supplies a common upper bound \(C_*\) for all degrees, without computing the exact maximum. The subsequent correction lemma supplies an efficient circuit for the required rotation and phase.

\begin{lemma}[pointwise bound for the annular weights]
\label{qht-lemma4a}
For every \(n<N\) and \((j,k)\in\mathcal I_M^2\),
\begin{equation*}
 w_{n,j,k}\le C_*P_n(j,k),\qquad
 C_*:=\csc^2(\pi/82)>680.
\end{equation*}
More precisely,
\begin{equation}
 \frac{w_{n,j,k}}{P_n(j,k)}
 \le384\sqrt2<544<\frac{81}{100}C_*.
 \label{eq:target-proposal-ratio}
\end{equation}
\end{lemma}

The Gaussian target decay dominates the geometric decay of the annular weights even far from the annulus, giving a pointwise bound throughout the grid. Appendix~\ref{appendix:circular-implementation} gives the detailed proof, including the center-rounding estimate and numerical constants.

The constant \(C_*\) fixes the amplification schedule below. For accepted coordinates, define
\begin{equation*}
 \rho_n(j,k):=\sqrt{\frac{w_{n,j,k}}{C_*P_n(j,k)}}.
\end{equation*}

The accepted-amplitude rule in \Cref{prop:flagged-quantum-rejection-sampling} specializes to
\[
 \sqrt{P_n(j,k)}\,\rho_n(j,k)e^{-in\theta_{jk}}
 =\frac{f_{n,j,k}}{\sqrt{C_*}}.
\]

\begin{lemma}[amplitude and phase correction]
\label{qht-lemma-prep-correction}
On the accepted component returned by Algorithm~\ref{alg:prepare-annular} in \Cref{eq:annular-preparation-action}, the subroutine \(\mathsf{CorrectAmplitudes}\) has the following ideal action for \(n<N\) and \(j,k\in\mathcal I_M\):
\[
 \begin{aligned}
 &|n\rangle_D|0\rangle_T|j,k\rangle_Q|1\rangle_{H_{\mathrm{prop}}}
 |0\rangle_{A,B,\mathcal R,F_{\mathrm{corr}}}\\
 &\quad\longmapsto
 |n\rangle_D|0\rangle_T|j,k\rangle_Q|1\rangle_{H_{\mathrm{prop}}}
 |j,k\rangle_{AB}|0\rangle_{\mathcal R}
 \otimes
 \left(
 \sqrt{1-\rho_n(j,k)^2}|0\rangle_{F_{\mathrm{corr}}}
 +\rho_n(j,k)e^{-in\theta_{jk}}|1\rangle_{F_{\mathrm{corr}}}
 \right).
 \end{aligned}
\]
The coordinates are reversibly XOR-copied into \(A,B\) on both flag outcomes, while \(Q,H_{\mathrm{prop}}\) remain unchanged. 
On the initialized input, branches with \(H_{\mathrm{prop}}=0\) are untouched and keep \(A,B,F_{\mathrm{corr}}\) zero. On arbitrary retained-data inputs, copying and correction are guarded by the exact tests \(H_{\mathrm{prop}}=1\), \(n<N\), and \(j,k\in\mathcal I_M\); all other inputs are unchanged. The successful amplitude of each node is \(f_{n,j,k}/\sqrt{C_*}\). All temporary numerical words are cleared. The numerical operator-norm error is at most \(e_{\rm amp}+e_{\rm phase}\), using \(\widetilde O(B^3)\) gates and \(O(B^2)\) ancilla qubits, uniformly over degrees and candidates.
\end{lemma}

These resource bounds include reversible parameter evaluation, gate synthesis, and uncomputation. With \(B=\Theta(\log M+\log N+\log(1/e))\) for correction error \(e\), the correction cost is polylogarithmic in \(M,N,1/e\). Appendix~\ref{appendix:circular-implementation} gives the complete proof, including the implementation and precision analysis.

We now combine the application of \Cref{prop:flagged-quantum-rejection-sampling} with uncomputation of the preparation ancilla qubits. The successful amplitudes have the desired values, but \(Q\) still contains a copy of the output coordinates and \(H_{\mathrm{prop}}=1\). The annular-preparation subroutine has already reset \(T\) and \(\mathcal R\) on these branches. We clear the remaining copy and flag using the output registers. Let \(U_{\rm flag}\) be the composition of \(\mathsf{PrepareAnnular}\), amplitude correction, and uncomputation.

\begin{lemma}[application of quantum rejection sampling with uncomputation]
\label{qht-lemma3}
After amplitude correction, uncomputation resets \(\mathcal W_{\mathrm{prep}}\) on \(F_{\mathrm{corr}}=1\), leaving the failure component unchanged. Consequently,

\begin{equation}
\begin{aligned}
 U_{\rm flag}(|n\rangle_D|0\rangle_{A,B,\mathcal W})
 =\sqrt{\frac{Z_{n,M}}{C_*}}\,
 |n\rangle_D|\chi_{n}^{(M)}\rangle_{AB}
 |0\rangle_{\mathcal W_{\mathrm{prep}}}|1\rangle_{F_{\mathrm{corr}}}
 +\sqrt{1-\frac{Z_{n,M}}{C_*}}\,|\mathrm{bad}_n\rangle,
\end{aligned}
\label{eq:rejection-output}
\end{equation}

where \(|\mathrm{bad}_n\rangle\) is normalized, retains degree \(|n\rangle_D\), and has \(F_{\mathrm{corr}}=0\). The successful component has the ancilla qubits \(\mathcal W_{\mathrm{prep}}\) reset to zero and occurs with probability \(Z_{n,M}/C_*\). With the common precision \(B\) of the preparation and correction lemmas, the full flagged unitary has an implementation using \(\widetilde O(B^3)\) gates and \(O(B^2)\) ancilla qubits. The uncomputation itself is exact and costs \(O(B)\) gates.
\end{lemma}

The proof, including the explicit uncomputation operations and resource bounds, is given in Appendix~\ref{appendix:circular-implementation}.

\subparagraph{Application of amplitude amplification.}
We use amplitude amplification \cite{brassard2000amplification} to increase the probability of the target circular mode quantum state
while preserving coherence between degrees. The standard result is stated in \Cref{thm:standard-amplitude-amplification} in Appendix~\ref{appendix:circular-implementation}. Each iteration combines a reflection defined by the successful subspace with a reflection defined by the prepared quantum state. These reflections use the preparation circuit, its inverse, and phase flips conditioned on the input and success conditions.

For \(U_{\rm flag}\) from \Cref{eq:rejection-output}, the initial success amplitude for degree \(n<N\) is \(\sin\vartheta_n\), with \(0<\vartheta_n<\pi/2\). The choice \(C_*=\csc^2(\pi/82)\) and \Cref{qht-cor-circular-normalization} give
\begin{equation}
 \sin\vartheta_n=\sqrt{\frac{Z_{n,M}}{C_*}}
 =\sqrt{Z_{n,M}}\sin(\pi/82),
 \qquad
 \bigl|\sqrt{Z_{n,M}}-1\bigr|\le\delta_{M,N}.
 \label{eq:prep-success-amplitude}
\end{equation}

If \(Z_{n,M}=1\), then \(\vartheta_n=\pi/82\), and 20 iterations give amplification angle \(41\pi/82=\pi/2\), eliminating the failed component. The normalization bound ensures that the same 20 iterations approximate this behavior for every degree without evaluating \(Z_{n,M}\). The following lemma gives the resulting error and resource bounds. The amplification circuit \Cref{eq:prep-amplification-circuit} and the complete proof are given in Appendix~\ref{appendix:circular-implementation}, including the angle estimate, the extension to degree superpositions, and the reflection implementation.

\begin{lemma}[output state and cost of the amplified preparation]
\label{qht-lemma-prep-normalization}
Assume \(\delta_{M,N}\le1/2\) and \(\|\widetilde U_{\rm flag}-U_{\rm flag}\|\le e_{\rm flag}\) on the common invariant subspace with the arithmetic ancilla qubits set to zero. Let \(U_{\mathrm{circ}}\) denote the circuit \Cref{eq:prep-amplification-circuit} implemented using \(\widetilde U_{\rm flag}\) and its exact circuit inverse. For every input quantum state \(|\alpha\rangle_D=\sum_{n=0}^{N-1}\alpha_n|n\rangle_D\), its output satisfies
\begin{equation}
\begin{aligned}
 \Biggl\|U_{\mathrm{circ}}
   \bigl(|\alpha\rangle_D|0\rangle_{A,B,\mathcal W}\bigr)
   -\sum_{n=0}^{N-1}\alpha_n|n\rangle_D
    |\chi_{n}^{(M)}\rangle_{AB}
    |0\rangle_{\mathcal W}\Biggr\|
 \qquad\le 2\delta_{M,N}+41e_{\rm flag}.
\end{aligned}
\label{eq:prep-amplification-error}
\end{equation}
The circuit uses 21 applications of \(\widetilde U_{\rm flag}\) and 20 of \(\widetilde U_{\rm flag}^{\dagger}\), together with \(O(B^2)\) gates for the reflections and flag reset.
\end{lemma}

Measuring the flag qubit \(F_{\mathrm{corr}}\) at the end of the circuit gives the success outcome \(|0\rangle_{F_{\mathrm{corr}}}\) with probability
\begin{equation}
 \Pr[F_{\mathrm{corr}}=0]
 \ge 1-\bigl(2\delta_{M,N}+41e_{\rm flag}\bigr)^2.
 \label{eq:prep-amplification-success}
\end{equation}

When \(2\delta_{M,N}+41e_{\rm flag}<1\), conditioning on this outcome gives a quantum state in \(D,A,B,\mathcal W_{\mathrm{prep}}\) within norm distance \(2\delta_{M,N}+41e_{\rm flag}\) of
\[
 \sum_{n=0}^{N-1}\alpha_n|n\rangle_D
 |\chi_{n}^{(M)}\rangle_{AB}
 |0\rangle_{\mathcal W_{\mathrm{prep}}}.
\]
The full-state guarantee \Cref{eq:prep-amplification-error} holds without measuring the flag. Exact calls give these bounds with \(e_{\rm flag}=0\).

\paragraph{Correctness and Complexity of
\texorpdfstring{\Cref{alg:prepare-circular}}{Algorithm \getrefnumber{alg:prepare-circular}}}
\label{overall-analysis-of-algorithm-1}

We combine the preceding stage guarantees to establish the correctness and complexity of Algorithm~\ref{alg:prepare-circular}.

\begin{proof}[Proof of \Cref{qht-preparation}.]
\phantomsection\label{proof:circ-stepwise-summary} 
      By \Cref{qht-lemma3}, the first three stages of Algorithm~\ref{alg:prepare-circular} implement \(U_{\rm flag}\) with ideal action \Cref{eq:rejection-output}. The implementation bounds come from \Cref{qht-lemma-radial-proposal,qht-lemma-prep-correction} and the exact uncomputation in \Cref{qht-lemma3}. Integer band computations and uncomputation introduce no approximation error. The \(\mathsf{PrepareAnnular}\) budget \(e_{\rm prop}\) includes its gate-synthesis errors. Let \(e_{\rm gates}\) collect the remaining elementary-gate synthesis errors outside that subroutine in one application of \(U_{\rm flag}\). The implementation bounds give
\[
 \|\widetilde U_{\rm flag}-U_{\rm flag}\|
 \le e_{\rm prop}+e_{\rm amp}+e_{\rm phase}+e_{\rm gates}
 =:e_{\rm flag}.
\]
Choose each of these four contributions at most \(\eta/328\), so that \(e_{\rm flag}\le\eta/82\). Since \(\delta_{M,N}\le\eta/4\), \Cref{qht-lemma-prep-normalization} gives
\begin{equation}
 \text{total state error}
 \le2\delta_{M,N}+41e_{\rm flag}
 \le\frac\eta2+\frac\eta2=\eta.
 \label{eq:prep-error-budget}
\end{equation}
Every stage retains \(n\), and each bound is uniform over the degree labels. The same guarantee therefore holds for arbitrary input quantum states in the degree register, with no factor \(\sqrt N\). This proves
\Cref{eq:prep-guarantee}.

\begin{center}
\small
\renewcommand{\arraystretch}{1.15}
\begin{tabularx}{\textwidth}{@{}lXl@{}}
\toprule
Stage & Error contribution & Gate bound \\
\midrule
\(\mathsf{PrepareAnnular}\) & \(e_{\rm prop}\); band erasure and grid tests are exact
 & \(\widetilde O(B^3)\) \\
Amplitude and phase correction & \(e_{\rm amp}+e_{\rm phase}\)
 & \(\widetilde O(B^3)\) \\
Ancilla uncomputation & Exact & \(O(B)\) \\
Amplified preparation & \(2\delta_{M,N}+41e_{\rm flag}\)
 & \(\widetilde O(B^3)\) \\
\bottomrule
\end{tabularx}
\end{center}

The first three stages cost \(\widetilde O(B^3)\) gates per call to \(U_{\rm flag}\). The 41 calls and inverse calls in amplification preserve this asymptotic bound. Every precision requirement is \(O(B)\), and the \(O(B^2)\) ancilla qubits used for arithmetic are reused across stages and calls. This proves \Cref{eq:prep-cost}.

Finally, the sampling estimate \Cref{eq:source-2-2} ensures \(\delta_{M,N}\le\eta/4\) when \(M\ge\gamma^{-1}\log(4N/\eta)\). Together with the low-degree and grid-size conditions, a power-of-two grid

\[
 M=\Theta\!\left(N+\log\frac{N}{\eta}\right)
\]

with sufficiently large constants therefore suffices. Increasing arithmetic precision controls \(e_{\rm flag}\), while the amplification count remains 20. This gives arbitrary requested accuracy with the resource bounds of \Cref{qht-preparation}.
\end{proof}

\noindent\textit{Remark.} If \(M\) is fixed, refining arithmetic alone leaves the term \(2\delta_{M,N}\) in the proved error bound; the full QHT chooses \(M\) according to its requested accuracy.

\section{Quantum Hermite Transform}\label{sec:qht}

\paragraph{Sampling and near orthogonality.}
\label{qht-sampling}
Define the sampling error by
\[
\delta_{M,N}:=\|\Phi_{M,N}^{\dagger}\Phi_{M,N}-I_N\|.
\]
\textbf{Sampling lemma.} There are constants \(c,\gamma>0\) such that,
for all sufficiently large \(M\) and all \(k,\ell\le cM\),

\begin{equation*}
\left|
{}_A\langle\Psi_k^{(M)}|\Psi_\ell^{(M)}\rangle_A-\delta_{k\ell}
\right|
\le e^{-\gamma M}.
\end{equation*}

This is Fact~4 of~\cite{jain2025hermite}. If \(N-1\le cM\) and \(M\) is sufficiently large, the Hermitian Gram error has absolute row sums at most \(Ne^{-\gamma M}\). Its spectral norm therefore satisfies

\begin{equation}
\delta_{M,N}\le Ne^{-\gamma M}.
\label{eq:source-2-2}
\end{equation}

We use this estimate in the proof of \Cref{thm:qht} to select
\(M\) for the requested QHT error \(\epsilon\).

\paragraph{An auxiliary isometry for simulation and inversion.}
\label{auxiliary-hermite-isometry}
When \(\delta_{M,N}<1\), the matrix
\(\Phi_{M,N}^{\dagger}\Phi_{M,N}\) is positive definite. Define
\begin{equation}
W_{M,N}:=\Phi_{M,N}
(\Phi_{M,N}^{\dagger}\Phi_{M,N})^{-1/2}.
\label{eq:source-1-3}
\end{equation}
Then \(W_{M,N}^{\dagger}W_{M,N}=I_N\), so the columns of
\(W_{M,N}\) are exactly orthonormal. This map, called the polar
factor of \(\Phi_{M,N}\), supplies an exact encoding for the
oscillator-simulation application and the inverse guarantee.
The QHT theorem is proved directly for \(\Phi_{M,N}\);
the circuit does not compute a matrix inverse square root.

The eigenvalues of \(\Phi_{M,N}^{\dagger}\Phi_{M,N}\) lie in
\([1-\delta_{M,N},1+\delta_{M,N}]\). Consequently,
\begin{equation}
\|W_{M,N}-\Phi_{M,N}\|
\le 1-\sqrt{1-\delta_{M,N}}
=\frac{\delta_{M,N}}{1+\sqrt{1-\delta_{M,N}}}
\le\delta_{M,N}.
\label{eq:source-1-4}
\end{equation}
Adding this discrepancy to the QHT error gives the auxiliary guarantee
relative to \(W_{M,N}\). The identity
\(W_{M,N}^{\dagger}W_{M,N}=I_N\) also makes
\(W_{M,N}^{\dagger}\) the inverse on the image of \(W_{M,N}\).

\paragraph{Construction overview.}
Our quantum Hermite transform (QHT) has three stages. First, it prepares
the circular mode quantum state associated with each degree, coherently
over the input degree register. Second, it uses quantum phase estimation
(QPE) to uncompute the degree register: the angular eigenphase identity
in \Cref{qht-lemma2} exposes the degree, and fast-forwarded angular
rotations make the QPE circuit efficient. Third, the inverse mode mixer
of \Cref{qht-lemma1}
converts the circular mode quantum state to a Hermite quantum state in
one mode and the ground state in the other. Unpreparing the ground state
clears the second mode register and completes the ancilla qubit uncomputation.

The degree register \(D\) has \(q_D=\lceil\log_2N\rceil\) qubits,
and the two mode registers \(A,B\) each have \(m=\log_2M\) qubits.
Throughout this section, \(|\alpha\rangle_D=\sum_{n<N}\alpha_n|n\rangle_D\)
denotes an input quantum state supported on the retained degrees.
Write \(\mathcal W\) for all ancilla qubits used by the complete
circuit, including the phase-estimation register \(E\).
The mode registers and ancilla qubits start in zero. Each stage acts
as the identity on registers that it does not use.

\paragraph{Finite grid implementation of the rotations.}
\label{qht-quadratic}
Stages~2 and~3 use the oscillator identities from
\Cref{qht-lemma2,qht-lemma1} as quantum circuits on the sampled grid.
Stage~2 applies controlled rotations generated by \(J\) to recover the
degree, while Stage~3 applies the fixed mixer
\(G^\dagger=e^{i\pi S/2}\). We implement both through quadratic
phases and Fourier transforms.

On the finite position registers, define
\[
\begin{aligned}
 \overline{x}_A|j\rangle_A&=x_j|j\rangle_A,
 &\overline{x}_B|k\rangle_B&=y_k|k\rangle_B,\\
 \overline{p}_A&=F_A^{-1}\overline{x}_AF_A,
 &\overline{p}_B&=F_B^{-1}\overline{x}_BF_B,
\end{aligned}
\]
where \(F_A,F_B\) are the centered Fourier transform \(F\) acting
on registers \(A,B\). The finite grid circuits replace the operators
in each shear factor according to
\begin{equation}
 (\hat x_A,\hat p_A,\hat x_B,\hat p_B)
 \quad\text{replaced by}\quad
 (\overline{x}_A,\overline{p}_A,\overline{x}_B,\overline{p}_B).
 \label{eq:source-2-3c}
\end{equation}
The exact continuum identities underlying this replacement are the
following two-mode cases of the source result.
\begin{lemma}[Adapted from Lemma~2.2 in
{\cite{iyer2026sun}}]
\label{qht-lemma-shear-factorizations}
Let \(\hat x_A,\hat p_A,\hat x_B,\hat p_B\) be the canonical position
and momentum operators for two continuum oscillator modes on
\(L^2(\mathbb R^2)\), and let
\[
 S=\frac12(\hat x_A\hat x_B+\hat p_A\hat p_B),
 \qquad
 J=\frac12(\hat p_A\hat x_B-\hat x_A\hat p_B).
\]
For real angles \(\vartheta,\phi\in[-\pi/2,\pi/2]\), the following
identities hold exactly as continuum unitaries:
\begin{equation}
 e^{i\vartheta S}
 =e^{i\tan(\vartheta/4)\hat p_A\hat p_B}
  e^{i\sin(\vartheta/2)\hat x_A\hat x_B}
  e^{i\tan(\vartheta/4)\hat p_A\hat p_B},
 \label{eq:source-2-4}
\end{equation}
and
\begin{equation}
 e^{i\phi J}
 =e^{-i\tan(\phi/4)\hat x_A\hat p_B}
  e^{ i\sin(\phi/2)\hat p_A\hat x_B}
  e^{-i\tan(\phi/4)\hat x_A\hat p_B}.
 \label{eq:source-2-5}
\end{equation}
\end{lemma}

For the pointwise sampling map \(\mathcal T_M\) in Appendix~\ref{appendix:qht-implementation}, write
\[
 |\Psi_{r,s}^{(M)}\rangle_{AB}
 :=|\Psi_r^{(M)}\rangle_A|\Psi_s^{(M)}\rangle_B.
\]

\begin{lemma}[Sampling a single quadratic shear]
\label{qht-lemma-shear-discretization}
Let \(v=|\psi_r\rangle_A|\psi_s\rangle_B\) and write
\(W=e^{i\tau Q}\), \(W_M=e^{i\tau\overline Q}\), where bars denote
the substitution in \Cref{eq:source-2-3c}.
For \(Q=\hat x_A\hat x_B\) and every real \(\tau\),
\(W_M\mathcal T_M v=\mathcal T_M Wv\).
For \(Q\in\{\hat p_A\hat p_B,\hat x_A\hat p_B,\hat p_A\hat x_B\}\)
and \(|\tau|\le 1/(2e)\), there are absolute \(c,C,\gamma>0\)
such that, whenever \(r+s+1\le cM\),
\[
 \|W_M\mathcal T_M v-\mathcal T_M Wv\|\le C e^{-\gamma M}.
\]
\end{lemma}
\begin{proof}
A position phase commutes with pointwise sampling. For the other
three shears, use the Fourier sampling argument in the proof of
\Cref{qht-lemma-rotations}, applied to the elementary factors
of a single shear. That argument treats the single-shear family
and the rotation circuits together.
\end{proof}


A position phase acts diagonally:
\[
 e^{i\tau\overline{x}_A\overline{x}_B}|j,k\rangle_{AB}
 =e^{i\tau h^2jk}|j,k\rangle_{AB}.
\]
The circuit computes the phase from the binary coordinate labels,
applies it, and uncomputes the arithmetic ancilla qubits. Fourier
conjugation gives the momentum and mixed shears. For example,
\[
 e^{i\tau\overline{x}_A\overline{p}_B}
 =(I_A\otimes F_B^{-1})
   e^{i\tau\overline{x}_A\overline{x}_B}
   (I_A\otimes F_B).
\]
Thus the same phase-arithmetic circuit implements all factors after
Fourier transforms on the appropriate registers.

For QPE, put \(q=\lceil\log_2(2N)\rceil\). The required controlled
powers have angles
\[
 \phi_s=\frac{4\pi\,2^s}{2^q},\qquad 0\le s<q.
\]
We compile each angle directly through \Cref{eq:source-2-5}.
Since \(|\phi_s|\le2\pi\), at most four angular pieces suffice to
stay within the angle range of \Cref{qht-lemma-shear-factorizations}.
Further dividing a shear into equal factors ensures
\(|\tau|\le1/(2e)\), as required by
\Cref{qht-lemma-shear-discretization}. The number of factors is independent of
\(s,N,M\), which gives the fast-forwarding used in Stage~2.
Stage~3 uses the single fixed angle \(\vartheta=\pi/2\).

The mixer and each small angular piece use at most ten shears.
The proof of \Cref{qht-lemma-rotations} bounds the Fourier sampling
error at each intermediate continuum wavefunction and sums these
errors over the circuit. For \(M\ge C_{\mathrm{rot}}N\), this gives
an exponentially small error uniformly over the retained subspace.
The same bound holds when the rotation is coherently controlled.

Finite precision contributes a separate circuit error.
By \Cref{qht-lemma-fast-shear-circuits}, a Fourier transform or
bounded-coefficient shear, including its controlled version, can be
implemented to operator-norm error \(0<\eta<1/2\) using \(O(b^2)\)
gates and \(O(b^2)\) ancilla qubits, with each classical phase
coefficient specified to the required precision and
\(b=m+\lceil\log_2(1/\eta)\rceil+1\).
A constant number of these operations therefore implements each
required rotation with the same asymptotic cost, allocating the
rotation's error budget among its factors. Grid refinement controls
discretization error, while arithmetic precision and gate synthesis
control implementation error. The following stage lemmas combine
these two contributions for degree erasure and Hermite conversion.

\paragraph{Stage 1: preparation of circular mode quantum states.}
This stage targets the basis-state action
\[
 |n\rangle_D|0\rangle_{A,B}
 \longmapsto
 |n\rangle_D|\chi_{n}^{(M)}\rangle_{AB},
 \qquad 0\le n<N,
\]
with all ancilla qubits returned to zero.

Apply \Cref{qht-preparation} with \(\eta=\eta_C\) and set
\(U_C:=U_{\mathrm{circ}}\), denoting its ancilla qubits by \(\mathcal W_C\).
The guarantee \Cref{eq:prep-guarantee} gives error at most \(\eta_C\)
uniformly over all degree superpositions, with the degree register
retained and the ancilla qubits returned approximately to zero.
For sufficiently large precision
\(B_C=\Theta(\log M+\log N+\log(1/\eta_C))\), the circuit uses
\(\widetilde O(B_C^3)\) two-qubit gates and \(O(B_C^2)\) ancilla qubits.
Thus, on input \(|\alpha\rangle_D|0\rangle_{A,B,\mathcal W}\),
the quantum state after Stage~1 is within norm distance \(\eta_C\) of
\[
 \sum_{n=0}^{N-1}\alpha_n|n\rangle_D
 |\chi_{n}^{(M)}\rangle_{AB}|0\rangle_{\mathcal W}.
\]

\paragraph{Stage 2: degree erasure.}
Stage~1 retains the degree label \(n\) in \(D\), correlated with its
circular mode quantum state in \(A,B\). This stage uses the angular
eigenphase of that quantum state to uncompute \(D\), preserving the
coefficients \(\alpha_n\) in the circular mode superposition on \(A,B\).
The following lemma quantifies the error in this coherent erasure.
\begin{lemma}[Coherent degree erasure stage]
\label{qht-stage-erasure}
Let \(N\ge2\), \(M=2^m\ge8\), and \(\delta_{M,N}\le1/4\).
For sufficiently large absolute \(C_{\mathrm{rot}}\), assume
\(M\ge C_{\mathrm{rot}}N\), and set
\[
 q=\lceil\log_2(2N)\rceil,\qquad Q=2^q,\qquad
 \varepsilon_M=C_0e^{-\gamma_0M},
\]
where \(C_0,\gamma_0>0\) are the constants in
\Cref{qht-lemma-rotations}. For synthesis tolerances
\(0<\eta_{\mathrm{rot}},\eta_{\mathrm{QFT}}<1/2\), there is a
unitary circuit \(U_E\) such that
\[
 \begin{aligned}
 \Bigl\|&U_E\left(\sum_{n=0}^{N-1}\alpha_n|n\rangle_D
 |\chi_{n}^{(M)}\rangle_{AB}|0\rangle_{\mathcal W_E}\right)\\
 &- |0\rangle_{D,\mathcal W_E}\otimes
 \sum_{n=0}^{N-1}\alpha_n
 |\chi_{n}^{(M)}\rangle_{AB}\Bigr\|
 \le\eta_E.
 \end{aligned}
\]
for every input quantum state \(|\alpha\rangle_D\), where
\[
 \eta_E:=2\sqrt N\left[q(4\varepsilon_M+
 \eta_{\mathrm{rot}})+\eta_{\mathrm{QFT}}\right].
\]
The ancilla qubits \(\mathcal W_E\) include the \(q\) qubits of the
phase register \(E\). With
\[
 B_E=\Theta\!\left(\log M+\log N+
 \log\frac1{\min\{\eta_{\mathrm{rot}},\eta_{\mathrm{QFT}}\}}\right),
\]
the circuit uses \(\widetilde O(B_E^2\log N)\) two-qubit gates and
\(O(B_E^2)\) ancilla qubits.
\end{lemma}

By \Cref{qht-lemma2}, the circular mode quantum state has angular
eigenvalue \(J|\chi_n\rangle=(n/2)|\chi_n\rangle\). Consequently,
\(R_Q=e^{i(4\pi/Q)J}\) has eigenphase \(n/Q\), represented exactly
by \(q\) binary digits. In the continuum comparison, QPE therefore
writes \(n\) into \(E\). XOR of its lowest \(q_D\) bits into \(D\)
clears the original degree label, and inverse QPE clears \(E\).
The finite grid circuit uses the same sequence,
\[
 U_E=\widetilde{\mathsf{PE}}^\dagger
 \mathsf{XOR}_{E\to D}\widetilde{\mathsf{PE}},
\]
with the exact circuit inverse of the implemented QPE.

Each controlled power \(e^{i(4\pi2^s/Q)J}\) uses the direct
compilation described above and has the discretization bound of
\Cref{qht-lemma-rotations}.
The circular mode quantum states on the grid are approximate eigenstates
of the resulting finite grid rotations. Bounding each rotation error and
combining the forward and inverse QPE errors gives \(\eta_E\),
uniformly over degree superpositions. The implementation and proof are in Appendix~\ref{appendix:qht-implementation}.

Applying \(U_E\) to the actual output of Stage~1 preserves its
preparation error by unitarity. Consequently, the quantum state after
Stage~2 is within norm distance \(\eta_C+\eta_E\) of
\[
 |0\rangle_{D,\mathcal W}\otimes
 \sum_{n=0}^{N-1}\alpha_n|\chi_{n}^{(M)}\rangle_{AB}.
\]
Each quantum state in this sum has unit norm, but states
of different degrees need not be exactly orthogonal. Thus this
comparison vector need not have unit norm, although the actual
circuit output is normalized. The stage bounds include the resulting
sampling error.

\paragraph{Stage 3: Hermite conversion and uncomputation.}
After Stage~2, the circular mode amplitudes are on \(A,B\), with \(D\)
and the ancilla qubits approximately zero. This stage approximately
converts those amplitudes to sampled Hermite amplitudes on \(A\)
and a finite grid ground state on \(B\). It then unprepares the ground
state to return \(B\) to zero. The following lemma includes the
error already present in the input to this final stage.
\begin{lemma}[Hermite-conversion and uncomputation stage]
\label{qht-stage-conversion}
Assume the grid conditions of \Cref{qht-stage-erasure}, and let
\(0<\eta_{\mathrm{mix}},e_{\mathrm g}<1/2\). There is a unitary
circuit \(U_H\), acting on \(A,B\) and ancilla qubits, such
that for every input quantum state \(|\alpha\rangle_D\) and every
quantum state \(|\xi\rangle\) on the full circuit registers,
\[
 \begin{aligned}
 \left\|U_H|\xi\rangle
 -|0\rangle_{D,B,\mathcal W}\otimes
 \sum_{n=0}^{N-1}\alpha_n|\Psi_n^{(M)}\rangle_A\right\|
 &\quad\le
 \left\||\xi\rangle-|0\rangle_{D,\mathcal W}\otimes
 \sum_{n=0}^{N-1}\alpha_n
 |\chi_{n}^{(M)}\rangle_{AB}\right\|\\
 &\qquad+\eta_H+\eta_{\mathrm{mix}}
 +\sqrt{1+\delta_{M,N}}\,\eta_0,
 \end{aligned}
\]
where $\eta_H:=\sqrt N(2\varepsilon_M+5\delta_{M,N})$ and $\eta_0:=2\delta_{M,N}+3e_{\mathrm g}.$
With
\[
 B_H=\Theta\!\left(\log M+\log N+
 \log\frac1{\min\{\eta_{\mathrm{mix}},e_{\mathrm g}\}}\right),
\]
the circuit uses \(\widetilde O(B_H^3)\) two-qubit gates and
\(O(B_H^2)\) ancilla qubits. It acts as the identity on the degree register \(D\) and the phase
register \(E\).
\end{lemma}

The inverse mixer \(G^\dagger=e^{i\pi S/2}\) of
\Cref{qht-lemma1} sends \(|\chi_n\rangle_{AB}\) to
\(|\psi_n\rangle_A|\psi_0\rangle_B\). Its efficient implementation
uses the finite grid rotation construction above. In particular,
\Cref{eq:source-2-4}, evaluated at \(\vartheta=\pi/2\), expresses
\(G^\dagger\) as a constant-size product of quadratic exponentials.
Applying the finite grid replacement \Cref{eq:source-2-3c} and
synthesizing the resulting shears gives \(\widetilde G_M^\dagger\)
as a fixed sequence of Fourier transforms and quadratic phases.
The conversion bound compares its output with
\[
 \left(\sum_{n=0}^{N-1}\alpha_n|\Psi_n^{(M)}\rangle_A\right)
 \otimes|\widehat\Psi_0^{(M)}\rangle_B,
\]
where
\[
 |\widehat\Psi_0^{(M)}\rangle
 :=\frac{|\Psi_0^{(M)}\rangle}{\|\Psi_0^{(M)}\|}
\]
is the normalized finite-grid ground-state sample. The circuit \(U_0\) prepares this state with its workspace at zero up to norm error \(\eta_0\). Its inverse clears \(B\) and that workspace to the same accuracy on this normalized target, by \Cref{qht-lemma-ground-preparation}.

Thus the complete third stage is
\(U_H=U_0^\dagger\widetilde G_M^\dagger\).

The first term in the lemma carries forward any error left by the
preceding stages. The remaining terms account for finite grid
conversion, mixer synthesis, and ground-state uncomputation, respectively.
The factor \(\sqrt{1+\delta_{M,N}}\) bounds the norm of the sampled
Hermite comparison vector during uncomputation. The mixer construction,
Gaussian preparation, and stage proof are given  in Appendix~\ref{appendix:qht-implementation}.

\paragraph{Complete QHT circuit.}
\label{complete-circuit}\label{overall-qht-algorithm}
Algorithm~\ref{alg:qht-circ} composes the three stages. The output
Hermite quantum state occupies \(A\), with \(D,B,\mathcal W\)
returned approximately to zero.

\begin{algorithm}[H]
\caption{Three-stage \(\mathsf{QHT\mbox{-}CIRC}(M,N,\epsilon)\)}
\label{alg:qht-circ}
\small
\begin{algorithmic}[1]
\Require \(N\ge2\), \(0<\epsilon\le1/10\), and \(M=2^m\)
satisfying \Cref{eq:source-1-5}; an input quantum state
\(|\alpha\rangle_D=\sum_{n<N}\alpha_n|n\rangle_D\).
\Ensure Output within full-state norm distance \(\epsilon\) of
\(|0\rangle_{D,B,\mathcal W}\otimes
\sum_{n=0}^{N-1}\alpha_n|\Psi_n^{(M)}\rangle_A\).
\State Set \(q_D=\lceil\log_2N\rceil\),
\(q=\lceil\log_2(2N)\rceil\), and \(Q=2^q\).
\State Choose the precisions in \Cref{eq:qht-stage-budgets}.
\State Initialize \(A,B,E\) and all remaining ancilla qubits to zero.
\State \textbf{Stage 1:} apply \(U_C\) to prepare the circular mode
quantum states coherently, retaining \(D\).
\State \textbf{Stage 2:} apply QPE, XOR the lowest \(q_D\) bits of
\(E\) into \(D\), and apply inverse QPE.
\State \textbf{Stage 3:} apply the inverse mixer
\(\widetilde G_M^\dagger\), then \(U_0^\dagger\) to clear \(B\)
and its ancilla qubits.
\State \Return register \(A\).
\end{algorithmic}
\end{algorithm}

\begin{theorem}[Quantum Hermite synthesis]
\label{thm:qht}\label{theorem-1-recurrence-based-hermite-synthesis}
There are absolute constants \(c_0,C_0,\gamma_0>0\) such that the
following holds. Let \(N\ge2\), \(0<\epsilon\le1/10\), and let \(M=2^m\)
satisfy

\begin{equation}
N\le c_0M,
\qquad
M\ge C_0\left(N+\log\frac{N}{\epsilon}\right).
\label{eq:source-1-5}
\end{equation}

There is a uniform quantum circuit \(U_{M,N,\epsilon}\) with a degree
register \(D\), two \(m\)-qubit position registers
\(A,B\), and ancilla qubits \(\mathcal W\), such that
for every input quantum state

\[
|\alpha\rangle_D=\sum_{n=0}^{N-1}\alpha_n|n\rangle_D,
\]

\begin{equation}
\begin{aligned}
 \Bigl\|&U_{M,N,\epsilon}
 \bigl(|\alpha\rangle_D|0\rangle_{A,B,\mathcal W}\bigr)
 -|0\rangle_{D,B,\mathcal W}\otimes
 \sum_{n=0}^{N-1}\alpha_n|\Psi_n^{(M)}\rangle_A
 \Bigr\|\le\epsilon.
\end{aligned}
\label{eq:source-1-7}
\end{equation}
The bound includes the ancilla qubits and holds uniformly over
all input quantum states.

Let

\begin{equation}
B=\Theta\!\left(\log M+\log N+\log\frac1\epsilon\right).
\label{eq:source-1-8}
\end{equation}

Using schoolbook reversible arithmetic, the state-preparation circuits
of Section~\ref{sampled-circular-states}, and the Fourier and shear
compilation of \Cref{qht-lemma-fast-shear-circuits}, the gate bound is

\begin{equation*}
\widetilde O(B^3)
\end{equation*}

two-qubit gates and \(O(B^2)\) ancilla qubits. In particular, when \(M\) is
the smallest power of two satisfying \Cref{eq:source-1-5}, the complexity is

\[
\operatorname{poly}\!\left(\log N,\log\frac1\epsilon\right).
\]

\(n\) or \(N\).

\end{theorem}

\begin{proof}
Write \(\delta=\delta_{M,N}\). Choose the constants in
\Cref{eq:source-1-5} so that the grid satisfies the hypotheses of
\Cref{qht-preparation,qht-stage-erasure,qht-stage-conversion},
\(\delta\le\epsilon/(100\sqrt N)\), and
\begin{equation}
 \eta_{\rm grid}:=(8q+2)\sqrt N\,\varepsilon_M+5\sqrt N\,\delta
 \le\epsilon/5.
 \label{eq:source-9-3}
\end{equation}
The two terms in \(\eta_{\rm grid}\) collect the finite grid errors
from degree erasure and Hermite conversion. These conditions can be met
because the sampling and rotation errors decrease exponentially in
\(M\), up to polynomial factors in \(N\), by
\Cref{eq:source-2-2,qht-lemma-rotations}.
Set
\begin{equation}
 \begin{gathered}
 \eta_C=\epsilon/10,\qquad e_{\mathrm g}=\epsilon/100,\qquad
 \eta_{\mathrm{mix}}=\epsilon/30,\\
 \eta_{\mathrm{rot}}=\frac{\epsilon}{60q\sqrt N},\qquad
 \eta_{\mathrm{QFT}}=\frac{\epsilon}{60\sqrt N}.
 \end{gathered}
 \label{eq:qht-stage-budgets}
\end{equation}
In particular, \(\delta\le\eta_C/4\), as required by
\Cref{qht-preparation}.

Let \(U_{M,N,\epsilon}=U_HU_EU_C\), with identities on untouched
registers understood. By \Cref{qht-preparation,qht-stage-erasure}
and unitarity of \(U_E\), the quantum state after Stage~2 is within
\(\eta_C+\eta_E\) of
\[
 |0\rangle_{D,\mathcal W}\otimes
 \sum_{n=0}^{N-1}\alpha_n|\chi_{n}^{(M)}\rangle_{AB}.
\]
Applying \Cref{qht-stage-conversion} to that actual quantum state gives
\begin{equation}
 \begin{aligned}
 \Bigl\|&U_{M,N,\epsilon}
 \bigl(|\alpha\rangle_D|0\rangle_{A,B,\mathcal W}\bigr)\\
 &-|0\rangle_{D,B,\mathcal W}\otimes
 \sum_{n=0}^{N-1}\alpha_n|\Psi_n^{(M)}\rangle_A
 \Bigr\|\\
 &\quad\le\eta_C+\eta_E+\eta_H+\eta_{\mathrm{mix}}
 +\sqrt{1+\delta}\,\eta_0
 \le\epsilon/2.
 \end{aligned}
 \label{eq:source-8-2}
\end{equation}
Indeed, preparation of the circular mode quantum state contributes \(\epsilon/10\), the
finite grid terms contribute at most \(\epsilon/5\), and the
remaining synthesis terms satisfy
\[
 2\sqrt N(q\eta_{\mathrm{rot}}+\eta_{\mathrm{QFT}})
 +\eta_{\mathrm{mix}}\le\epsilon/10.
\]
Finally, \(\eta_0\le2\delta+3e_{\mathrm g}\le\epsilon/20\), so
ground-state uncomputation contributes at most \(\epsilon/10\).
This proves \Cref{eq:source-1-7}, including all ancilla qubits.

The chosen tolerances give \(B_C,B_E,B_H=O(B)\), with \(B\) as
in \Cref{eq:source-1-8}. The bounds for the three stages therefore give
\[
 \widetilde O(B^3)+\widetilde O(B^2\log N)
 +\widetilde O(B^3)=\widetilde O(B^3)
\]
two-qubit gates, since \(\log N=O(B)\). Reusing the ancilla qubits
requires \(O(B^2)\) ancilla qubits. Choosing the smallest admissible
power-of-two grid gives \(M=\Theta(N+\log(N/\epsilon))\), and hence
the stated polylogarithmic complexity. Explicit register counts and
arithmetic costs are in Appendix~\ref{appendix:qht-implementation}.
\end{proof}

\section{Conclusion and Discussions}

We have constructed a coherent Hermite synthesis circuit by preparing an auxiliary two mode state whose wavefunction is a gaussian times \((x-iy)^n\). The additional mode simplifies preparations: instead of follwoing a recurrence through all lower degrees, the circuit evaluates the magnitude and phase directly from the binary degree label. The essential algorithmic step is not this formula alone, but an efficiently prepared annular proposal that bounds the target weights pointwise by a constant factor (\Cref{qht-lemma4a,qht-preparation}). This permits coherent rejection sampling and a fixed number of amplificaiton iterations. Angular phase estimation then erases the degree label, and a fixed mode mixer convers the circular state into a Hermite state and an auxiliary vacuum, which is unprepared. All states retain coherence and no postselection is required. 

\paragraph{Possible extensions.}
This change of representation suggests a potentially reusable design. Here the beam-splitter generator $S$ provides the conversion between Cartesian and circular modes, and the angular-momentum generator $L_z$, through $J=-L_z/2$, supplies a spectral label for coherent erasure. For another polynomial family, the corresponding questions are whether an auxiliary representation makes the amplitudes easy to prepare and whether suitable symmetry operations implement the change of basis and recover the labels. These algebraic ingredients may persist across related families, motivating the prospect of broader applicability rather than a construction tied to Hermite-specific asymptotic formulas.

An extension must still provide stable sampling and discretization, efficient amplitude evaluation and efficient label erasure. Its error bounds must hold uniformly over input superpositions. The present theorem establishes these guarantees only for Hermite synthesis.

\paragraph{Resource bounds.}
For \(N\ge2\), \(0<\epsilon\le1/10\), and the smallest admissible
power-of-two grid, \Cref{thm:qht} gives
\begin{equation}
\begin{gathered}
 M=\Theta\!\left(N+\log\frac{N}{\epsilon}\right),
 \qquad B=\Theta\!\left(\log N+\log\frac1\epsilon\right),\\
 \widetilde O(B^3)\ \text{two-qubit gates},
 \qquad O(B^2)\ \text{ancilla qubits}.
\end{gathered}
\label{eq:conclusion:resources}
\end{equation}
The error in \Cref{eq:source-1-7} is uniform over degree superpositions and includes all auxiliary registers. For a larger admissible grid, the resource parameter remains the one in \Cref{eq:source-1-8}, including its \(\log M\) dependence.

The oscillator identities and quadratic-operation framework are established ingredients~\cite{hu2010laguerre,iyer2026sun}; the contribution here is their combination with direct coherent preparation and its error analysis.

\paragraph{Scope and further directions.}
The result concerns a quantum state transform, not the cost of loading an arbitrary classical input array or reading out all output amplitudes. The oscillator modes are encoded in qubit registers. Likewise, the sampling map does not identify its columns with exact eigenvectors of \(\overline{\mathrm H}\) in \Cref{eq:finite-oscillator}. A simulation application must separately control the discrepancy between its encoded dynamics and the intended continuum or finite grid Hamiltonian.

A useful next step is to determine explicit resource constants and compare implementations at a common gate set and error tolerance. The arithmetic and temporary workspace dominate the present bounds; reducing their cost and quantifying the grid oversampling constants would clarify the practical value of the construction.

Extensions should also be assessed against existing results. Prakash et al.~\cite{prakash2026orthogonal} give efficient quantum Charlier, Meixner, Krawtchouk, and integer-order Laguerre transforms using oscillator-based constructions. A concrete question is how much of the smaller Hermite-grid requirement can be transferred to those algorithms after their additional energy cutoffs and discretization errors are included. A different direction is to extend the direct annular preparer to circular states with nonzero radial index. Their radial amplitudes contain oscillatory associated Laguerre polynomials, and angular momentum alone does not distinguish the radial degree~\cite{hu2010laguerre}. Such an extension needs both a uniformly controlled preparation procedure and efficient coherent recovery of the additional label; the monomial argument here does not supply these automatically.

The construction thus separates three requirements for an efficient basis transform: tractable amplitudes, a preparation method with controlled success and an efficiently recoverable spectral label. For Hermite synthesis, the circular representation meets all three while retaining a near-linear sampling grid.

\section*{Statement of AI use}
\addcontentsline{toc}{section}{Statement of AI use}

This direction of methods was inspired by the possibility of fast-forwarding operators from physical symmetry from \cite{iyer2026sun}. However, the closed forms of degree-$n$ Hermit functions on a single mode don't provide efficient implementation, at least we failed to find one. Hence, we were looking into whether associated multiple-mode setting would give us better algebraic properties to utilize. Then the core idea of this paper, synthesizing Hermite states through circular-mode Fock states of two oscillator modes, was developed through iterative discussion with the large language model GPT-5.6 Sol. In particular, the connection between the Hermite states and the circular-mode Fock states in Section~\ref{algebraic-core-circularizing-the-hermite-recurrence} was first proposed by the model and then we customized them for our purpose. We then established the concentration property of the discretized circular-mode quantum states in Section~\ref{sampled-circular-states}, and the quantum algorithm to efficiently prepare them was refined iteratively through interaction with GPT-6 Astra, including those figures in this section. Finally, the authors combined them and analyzed the resulting quantum Hermite transform in Section~\ref{sec:qht}, using the results developed in Sections~\ref{algebraic-core-circularizing-the-hermite-recurrence} and~\ref{sampled-circular-states}.
We also used Claude Opus~5.5 (Anthropic) for editing the manuscript and for revising parts of the proofs. The authors checked all proofs and take full responsibility for the content of this paper.

\phantomsection\label{references}
\addcontentsline{toc}{section}{References}
\nocite{cleve1998revisited}
\bibliographystyle{alpha}
\bibliography{refs}
\clearpage
\appendix

\section{Implementation details for preparing circular mode quantum states}
\label{appendix:circular-implementation}

This appendix contains the proofs deferred from
\Cref{sampled-circular-states}; all notation, registers, and error
budgets are those of that section. It follows the order of
Algorithm~\ref{alg:prepare-circular}: (i) normalization and
concentration estimates, which explain why an annular proposal is a
good envelope for the target; (ii) the five reversible subroutines of
\(\mathsf{PrepareAnnular}\); (iii) the rejection-sampling correction
that turns the proposal into the target; and (iv) the amplitude
amplification that makes success deterministic up to the sampling error.

\paragraph{Normalization of discrete circular mode quantum states.}
\label{appendix:circular-normalization}
The circular state is a fixed unit vector in the span of products of
Hermite functions, so its sampled norm can deviate from one only as much
as the sampled Hermite functions deviate from orthonormality.

\begin{proof}[Proof of \Cref{qht-cor-circular-normalization}]
Fix \(n<N\) and let
\[
 |\beta_n\rangle
 :=2^{-n/2}\sum_{r=0}^n
 (-i)^{n-r}\sqrt{\binom nr}\,
 |r\rangle\otimes|n-r\rangle
 \in(\mathbb C^N)^{\otimes2}
\]
be the coefficient vector of \Cref{eq:source-3-12}; it has unit norm by
the binomial theorem. Sampling \Cref{eq:source-3-12} with
\(f_{n,j,k}=h\chi_n(x_j,y_k)\) and
\((\Phi_{M,N})_{jr}=\sqrt h\,\psi_r(x_j)\) gives
\[
 \sum_{j,k\in\mathcal I_M}f_{n,j,k}|j,k\rangle_{AB}
 =(\Phi_{M,N}\otimes\Phi_{M,N})|\beta_n\rangle,
 \qquad\text{so}\qquad
 Z_{n,M}=\langle\beta_n|(\Phi_{M,N}^{\dagger}\Phi_{M,N})^{\otimes2}|\beta_n\rangle.
\]
The eigenvalues of \(\Phi_{M,N}^{\dagger}\Phi_{M,N}\) lie in
\([1-\delta_{M,N},1+\delta_{M,N}]\), so those of its tensor square lie in
\([(1-\delta_{M,N})^2,(1+\delta_{M,N})^2]\). This proves the two-sided
bound on \(Z_{n,M}\); taking square roots gives
\(|\sqrt{Z_{n,M}}-1|\le\delta_{M,N}\), and \(\delta_{M,N}\le1/2\) gives
\(1/4\le Z_{n,M}\le9/4\).
\end{proof}

\paragraph{Concentration bounds.}
\label{appendix:concentration-proofs}
The radial profile \(r^{2n}e^{-r^2}\) peaks at \(r=\sqrt n\) with width
\(O(1)\); Stirling's formula turns it into a Gaussian envelope in
\(r-\sqrt n\). The grid bound replaces the integral by a Riemann sum
over cells of area \(h^2\).

\begin{proof}[Proof of \Cref{qht-lemma-annular-concentration}]
We first show the radial decay estimate
\begin{equation}
 |\chi_n(x,y)|^2
 \le \frac{e^{-(r-R)^2}}{\pi\sqrt{n+1}},
 \qquad
 w_{n,j,k}
 \le \frac{h^2}{\pi\sqrt{n+1}}e^{-(r_{jk}-R)^2}.
 \label{eq:radial-decay-bound}
\end{equation}
For \(n=0\) both are equalities. For \(n\ge1\) and \(r>0\), Stirling's
lower bound and \(\log z\le z-1\) with \(z=r/\sqrt n\) give
\[
 \frac{e^{-r^2}r^{2n}}{n!}
 \le \frac{e^{n(2\log z-z^2+1)}}{\sqrt{2\pi n}}
 \le \frac{e^{-n(z-1)^2}}{\sqrt{n+1}},
\]
and the origin has zero coefficient. Polar integration of
\Cref{eq:radial-decay-bound} yields
\[
 \int_{\{|r-R|\ge\lambda\}}|\chi_n|^2\,dx\,dy
 \le \frac{2}{\sqrt{n+1}}\int_{|u|\ge\lambda}(R+|u|)e^{-u^2}\,du
 =\frac{4R}{\sqrt{n+1}}\int_\lambda^\infty e^{-u^2}\,du
 +\frac{2}{\sqrt{n+1}}e^{-\lambda^2}.
\]
For \(\lambda\ge1\), \(\int_\lambda^\infty e^{-u^2}du\le e^{-\lambda^2}/(2\lambda)\)
bounds this by
\(2(R/\lambda+1)e^{-\lambda^2}/\sqrt{R^2+1}\le2\sqrt2\,e^{-\lambda^2}<3e^{-\lambda^2}\).
For \(0\le\lambda\le1\), normalization suffices because \(3e^{-\lambda^2}>1\).
This proves \Cref{eq:circular-annulus-tail}.

For the grid bound, write \(z=(x_j,y_k)\) and \(s_z=|\|z\|-R|\). By
\Cref{eq:radial-decay-bound},
\[
 \sum_{s_z\ge\lambda}w_{n,j,k}
 \le \frac{e^{-\lambda^2/2}}{\pi\sqrt{n+1}}
       \sum_{j,k\in\mathcal I_M}h^2e^{-s_z^2/2}.
\]
Attach to each node the cell \(Q_z=z+[-h/2,h/2)^2\). For \(x\in Q_z\),
\((\|x\|-R)^2\le2s_z^2+h^2\), so
\(h^2e^{-s_z^2/2}\le e^{h^2/4}\int_{Q_z}e^{-(\|x\|-R)^2/4}\,dx\).
Summing over the disjoint cells and using \(h\le1\),
\[
 \sum_{j,k}h^2e^{-s_z^2/2}
 \le 2\pi e^{1/4}\int_0^\infty r e^{-(r-R)^2/4}\,dr
 \le4\pi e^{1/4}(\sqrt\pi R+1).
\]
Since \(4e^{1/4}(\sqrt\pi R+1)/\sqrt{R^2+1}\le4e^{1/4}\sqrt{\pi+1}<16\),
dividing by \(Z_{n,M}\) proves \Cref{eq:grid-annulus-tail}. Finally,
\(Z_{n,M}\ge1/4\) when \(\delta_{M,N}\le1/2\)
(\Cref{qht-cor-circular-normalization}), and substituting the half-width
\Cref{eq:circular-annulus-width} makes the tail at most \(\eta\).
\end{proof}

The annular proposal puts weight \(2^{-|a-b|}\) on every node of band
\(a\), and band \(a\) contains \(\Theta(d_M^2(2a+1))\) nodes. Its band
probabilities therefore decay geometrically, up to a linear area factor.

\begin{proof}[Proof of \Cref{qht-lemma-annular-state-concentration}]
Write \(d=d_M\), \(b=b_n\), and \(\kappa_a=|\mathcal S_a|\). Band \(a\)
has probability \(\kappa_a2^{-|a-b|}/\sum_u\kappa_u2^{-|u-b|}\).
In index coordinates, the unit squares centered at nodes of
\(\mathcal S_a\) lie in the annulus with radii \(\max\{ad-1,0\}\) and
\((a+1)d+1\), so \(\kappa_a\le\pi(d+1)^2(2a+1)\). The grid conditions
give \(M\ge32\), \(4\le d\le M/4\), and \(bd\le\sqrt n/h<M/8\).
Conversely, every point with \(bd+1\le\sqrt{x^2+y^2}<(b+1)d-1\) lies in a
unit square centered in \(\mathcal S_b\), and these centers are inside the
grid since \((b+1)d\le3M/8\le M/2-1\). Comparing areas,
\[
 \sum_{u}\kappa_u2^{-|u-b|}
 \ge\kappa_b
 \ge\pi\bigl[((b+1)d-1)^2-(bd+1)^2\bigr]
 =\pi d(d-2)(2b+1)>0.
\]
For every integer \(t\ge1\),
\(\sum_{|a-b|=t}(2a+1)/(2b+1)\le2(t+1)\), and
\((d+1)^2/(d(d-2))\le25/8<4\). Hence
\[
 \sum_{\substack{j,k\in\mathcal I_M\\|a(j,k)-b|\ge L}}
 \left|{}_Q\langle j,k|\mathrm{Ann}_{n,M}\rangle_Q\right|^2
 \le8\sum_{t=L}^{\infty}(t+1)2^{-t}
 =16(L+2)2^{-L},
\]
which is \Cref{eq:proposal-shell-tail}. By
\Cref{eq:radial-shells,eq:radial-center},
\(a(j,k)\le r_{jk}/(hd)<a(j,k)+1\) and \(b\le\sqrt n/(hd)<b+2\), so
\(|a(j,k)-b|<L\) implies \(|r_{jk}-\sqrt n|<hd(L+1)\), giving
\Cref{eq:proposal-annulus-tail}. Finally, \(hd_M\le\sqrt{2\pi}\) and
\(L+2\le2^{L/2+1}\) for \(L\ge2\) give
\(16(L_\eta+2)2^{-L_\eta}\le32\cdot2^{-L_\eta/2}\le\eta\), which proves
\Cref{eq:proposal-annulus-width}.
\end{proof}

\paragraph{Preparing the annular quantum state}
\label{appendix:circular-proposal}
We prove the five subroutine lemmas of
Algorithm~\ref{alg:prepare-annular}, assuming \(N\ge2\), \(M=2^m\),
\(N\le\pi M/32\), and the registers of Section~\ref{radial-proposal}.
Every subroutine is controlled on \(n<N\), acts as the identity on
invalid inputs (degrees \(n\ge N\), zero-mass prefixes, out-of-range
coordinates), and returns the arithmetic register \(\mathcal R\) to zero.
Errors are in operator norm on the subspace with the arithmetic ancillas
at zero, hold also for the inverse circuits, and include arithmetic,
angle, and gate-synthesis errors. A step with budget \(0<e\le1/100\)
uses \(B=\Theta(\log M+\log N+\log(1/e))\) bits;
\Cref{qht-lemma-prefix-implementation} collects the common precision and
cost estimates.

\paragraph{Circuit primitives.}
A distribution over bit strings can be loaded one bit at a time
(Grover and Rudolph~\cite[Eqs.~(5)--(6)]{grover2002superpositions}):
rotate the first qubit to the probability that the string starts with
\(1\), then rotate the second qubit conditioned on the first, and so on.
This is efficient whenever the mass of every prefix interval has a
closed form. The three loaders below use such closed forms: geometric
sums for the band, circle-segment areas for the column, and integer
interval counts for the row.

Concretely, process the output qubits from most to least significant.
For the current prefix interval \(I\) with children \(I_0,I_1\) and
\(W(I)=W(I_0)+W(I_1)\), compute \(p=W(I_1)/W(I)\) and apply
\begin{equation}
 R_y(\vartheta)=
 \begin{pmatrix}
 \cos(\vartheta/2)&-\sin(\vartheta/2)\\
 \sin(\vartheta/2)&\cos(\vartheta/2)
 \end{pmatrix},
 \qquad
 \vartheta=2\operatorname{atan2}(\sqrt p,\sqrt{1-p}),
 \label{eq:radial-ry}
\end{equation}
which maps \(|0\rangle\) to \(\sqrt{1-p}\,|0\rangle+\sqrt p\,|1\rangle\).
Since \(p\) depends only on the prefix and the control registers, its
computation is reversed after the rotation, before the new bit joins the
prefix. Zero-mass prefixes use the identity, and \(p\in\{0,1\}\) uses the
exact gates \(R_y(0),R_y(\pi)\). Setup values computed before a loop are
kept as controls throughout it and uncomputed at the end. The signed
registers \(Q_j\) (\(L=m+2\) bits) and \(Q_k\) (\(L=m\) bits) use two's
complement: the sign bit splits \([0,2^{L-1}-1]\) from \([-2^{L-1},-1]\),
and later bits split each prefix into lower and upper halves.
Additions, subtractions, and comparisons use the networks
of~\cite{vedral1996arithmetic}, products use controlled additions, and
division, square roots, and angles are treated in
\Cref{qht-lemma-prefix-implementation}.

\paragraph{Step 1: prepare the band label.}
\begin{proof}[Proof of \Cref{qht-lemma-prep-proposal}]
Write \(b=b_n\) and
\[
 W_b(L,U):=\sum_{a=L}^{U}(2a+1)2^{-|a-b|},
\]
which is \(\Sigma_b\) times the \(q_n\)-mass of the band interval
\([L,U]\). Compute \(b_n\) reversibly from \Cref{eq:radial-center}, run
the prefix loader on \(T\) with masses \(W_b\), and uncompute \(b_n\)
from the unchanged degree register. Since \(K_M\) is a power of two,
every binary prefix is an integer interval, and summing the
arithmetico-geometric series gives
\begin{equation}
 W_b(L,U)=
 \begin{cases}
 2^{U-b}\bigl[4U-2-(2L-3)2^{-(U-L)}\bigr],&U\le b,\\[1mm]
 2^{b-L}\bigl[4L+6-(2U+5)2^{-(U-L)}\bigr],&L\ge b .
 \end{cases}
 \label{eq:radial-shell-interval-mass}
\end{equation}
For \(L<b<U\), split at \(b\). Adding \(W_b(0,b)\) and
\(W_b(b+1,K_M-1)\) gives
\begin{equation}
 \Sigma_b=W_b(0,K_M-1)
 =6b+3+3\,2^{-b}-(2K_M+3)2^{b-K_M+1}.
 \label{eq:radial-shell-normalizer}
\end{equation}
The prefix ratios telescope, so leaf \(a\) receives probability
\(W_b(a,a)/W_b(0,K_M-1)=q_n(a)\), as claimed. Bounding \(3\cdot2^{-b}\le3\)
and extending the right tail to infinity gives \(\Sigma_b\le6(b+1)\).

\emph{Precision and cost.} Each bracket in
\Cref{eq:radial-shell-interval-mass} is at least its endpoint term
(\(2U+1\), respectively \(2L+1\)), hence at least one. After the explicit
powers of two are factored out, every prefix ratio is therefore a ratio
of well-conditioned \(O(B)\)-bit numbers, and no sum of length \(K_M\) is
needed. Probability error \(O((e_{\rm band}/B)^2)\) gives angle error
\(O(e_{\rm band}/B)\), since \(p\mapsto2\operatorname{atan2}(\sqrt p,\sqrt{1-p})\)
is \(\tfrac12\)-H\"older, including at the endpoints. The
\(\log_2K_M\le m=O(B)\) prefixes then contribute total error at most
\(e_{\rm band}\). Each prefix costs \(\widetilde O(B^2)\) gates by
\Cref{qht-lemma-prefix-implementation}, for a total of
\(\widetilde O(B^3)\) gates and \(O(B^2)\) reusable ancillas.
\end{proof}

\paragraph{Step 2: prepare the first coordinate.}
Columns are sampled in proportion to the area of the padded annulus they
cut. This area has a closed-form antiderivative, so every prefix mass
costs four function evaluations.

\begin{proof}[Proof of \Cref{qht-lemma-prep-column}]
With \(L_a,U_a,A_a\) as in \Cref{eq:radial-padded-annulus}, the area of
the padded annulus in column \([j-\tfrac12,j+\tfrac12]\times\mathbb R\) is
\begin{equation}
 A_{a,j}:=
 \int_{j-1/2}^{j+1/2}
 2\left(\sqrt{(U_a^2-x^2)_+}
       -\sqrt{(L_a^2-x^2)_+}\right)\,dx ,
 \label{eq:radial-strip-area}
\end{equation}
and these areas sum to \(A_a\) over the signed range of \(Q_j\). For
\(R>0\), let \(\bar x=\max\{-R,\min\{R,x\}\}\) and
\[
 \mathcal H_R(x):=
 \bar x\sqrt{R^2-\bar x^2}
 +R^2\operatorname{atan2}
       \left(\bar x,\sqrt{R^2-\bar x^2}\right),
 \qquad \mathcal H_0(x):=0.
\]
Its derivative on \((-R,R)\) is \(2\sqrt{R^2-x^2}\), and it is constant
outside \([-R,R]\). Hence a block of columns \(\alpha,\ldots,\beta\) has
area
\begin{equation}
 \sum_{j=\alpha}^{\beta}A_{a,j}
 =\mathcal H_{U_a}(\beta+\tfrac12)
    -\mathcal H_{U_a}(\alpha-\tfrac12)
   -\mathcal H_{L_a}(\beta+\tfrac12)
    +\mathcal H_{L_a}(\alpha-\tfrac12).
\label{eq:radial-strip-prefix}
\end{equation}
The prefix loader with these masses prepares \(Q_j\) with squared
amplitudes \(A_{a,j}/A_a\).

For conditioning, every nonzero strip area is at least \(1/4\). Indeed,
\(d_M\ge4\) gives \(U_a\ge5\). For \(|j|\le U_a-1\), the strip lies in
\(|x|\le U_a-\tfrac12\), where the vertical cross-section of the annulus
is at least \(2(U_a-L_a)\ge2\) inside the inner disk and at least
\(2\sqrt{U_a-\tfrac14}>1\) outside it. For \(j=\pm U_a\), the subinterval
\([U_a-\tfrac12,U_a-\tfrac14]\) (or its mirror image) alone contributes
more than \(\tfrac14\), and all other strips have zero area. With
\(m+2=O(B)\) prefixes, \Cref{qht-lemma-prefix-implementation} gives error
at most \(e_j\), \(\widetilde O(B^3)\) gates, and \(O(B^2)\) reusable
ancillas.
\end{proof}

\paragraph{Step 3: prepare the second coordinate.}
\begin{proof}[Proof of \Cref{qht-lemma-prep-row}]
For integer \(k\), the band conditions read
\(a^2d_M^2-j^2\le k^2\le(a+1)^2d_M^2-1-j^2\). Let
\(u=(a+1)^2d_M^2-1-j^2\). If \(u<0\), \(\mathcal J_{a,j}\) is empty.
Otherwise set \(v=\lfloor\sqrt u\rfloor\), and set \(\ell=0\) if
\(a^2d_M^2\le j^2\) and \(\ell=1+\lfloor\sqrt{a^2d_M^2-j^2-1}\rfloor\)
otherwise. These include the inner boundary and exclude the outer one
exactly. If \(\ell>v\) the set is empty; if \(\ell=0\) it is
\([-v,v]\cap\mathcal I_M\) (the origin counted once); otherwise it is
\(([-v,-\ell]\cup[\ell,v])\cap\mathcal I_M\). The prefix loader uses
exact interval counts as masses, so the leaf probabilities telescope to
\(1/\kappa_{a,j}\) on \(\mathcal J_{a,j}\) and zero elsewhere; for
\(\kappa_{a,j}=0\), \(Q_k\) is unchanged. All endpoints and counts are
computed exactly with \(O(B)\)-bit words in \(\widetilde O(B^2)\) gates,
and each of the \(m\) prefixes needs one probability-to-angle conversion.
\Cref{qht-lemma-prefix-implementation} gives error at most \(e_k\),
\(\widetilde O(B^3)\) gates, and \(O(B^2)\) reusable ancillas.
\end{proof}

\paragraph{Step 4: set the acceptance flag.}
\begin{proof}[Proof of \Cref{qht-lemma-prep-candidate}]
Each unit square centered at a node of \(\mathcal S_a\) lies in the padded
annulus, so the accepted squares in column \(j\) give
\(\kappa_{a,j}\le A_{a,j}\). With \(A_a\le\widehat A_a\), this gives
\(0\le\gamma_{a,j}\le1\) in \Cref{eq:radial-flattening}, so the flag
rotation is well defined. For \((j,k)\in\mathcal S_a\), the accepted
squared amplitude is
\[
 q_n(a)\frac{A_{a,j}}{A_a}\frac1{\kappa_{a,j}}
 \frac{\kappa_{a,j}A_a}{A_{a,j}\widehat A_a}
 =\frac{q_n(a)}{\widehat A_a}
 =P_n(j,k),
\]
and the remainder is supported on \(H_{\mathrm{prop}}=0\). Normalization
gives \(p_{n,M}^{\mathrm{ann}}\le1\). For the lower bound, the lattice
count in the proof of \Cref{qht-lemma-annular-state-concentration},
\(\Sigma_{b_n}\le6(b_n+1)\), and \(d_M\ge4\) give
\[
 p_{n,M}^{\mathrm{ann}}
 \ge\frac{|\mathcal S_{b_n}|}{\pi(d_M+1)^2\Sigma_{b_n}}
 \ge\frac{d_M(d_M-2)}{(d_M+1)^2}\cdot\frac{2b_n+1}{6(b_n+1)}
 \ge\frac8{25}\cdot\frac16=\frac4{75}.
\]
The controls \(a,j,n\) are unchanged, so the scratch is uncomputed on both
flag outcomes. The step uses a constant number of integer and area
evaluations and one rotation, so \Cref{qht-lemma-prefix-implementation}
gives \(\widetilde O(B^2)\) gates, \(O(B^2)\) ancillas, and error at most
\(e_{\rm accept}\).
\end{proof}

\paragraph{Step 5: erase the band label.}
\begin{proof}[Proof of \Cref{qht-lemma-prep-shell-erasure}]
Under the exact guards \(n<N\), \(H_{\mathrm{prop}}=1\), and
\(j,k\in\mathcal I_M\), compute
\(a(j,k)=\lfloor\sqrt{j^2+k^2}/d_M\rfloor\) from \(Q\) (with sign
extension for \(Q_j\)), XOR it into \(T\), and uncompute. On the accepted
support \(T=a(j,k)\), so \(T\) is reset to zero. The computation does not
read \(T\), so compute--XOR--uncompute is a permutation of the full
register space; it leaves the rejected branch unchanged and, with
\Cref{eq:annular-proposal-weights}, gives
\Cref{eq:annular-preparation-action}. All operations are exact and use
\(\widetilde O(B^2)\) gates and \(O(B^2)\) ancillas.
\end{proof}

\paragraph{Precision and cost of the prefix rotations.}
\phantomsection\label{appendix:circular-prefix-precision}
\begin{lemma}[implementation of the controlled rotations]
\label{qht-lemma-prefix-implementation}
For \(0<e\le1/100\) and
\(B=\Theta(\log M+\log N+\log(1/e))\), each of the band, first-coordinate, and
second-coordinate preparation subroutines in
\Cref{qht-lemma-prep-proposal,qht-lemma-prep-column,qht-lemma-prep-row}
has a
controlled-rotation implementation with operator-norm error at most \(e\),
\(\widetilde O(B^3)\) gates, and \(O(B^2)\) reusable ancilla qubits.
The acceptance rotation in \Cref{qht-lemma-prep-candidate}
has the same error and
ancilla qubit bounds with \(\widetilde O(B^2)\) gates.
These errors include arithmetic, angle approximation, and gate
synthesis, and hold on the common subspace with the arithmetic ancilla qubits set to zero
for arbitrary quantum states of the data registers and for the inverse circuits.
\end{lemma}

\begin{proof}[Proof of \Cref{qht-lemma-prefix-implementation}]
Each loader is a sequence of \(O(B)\) compute--rotate--uncompute steps.
It suffices that (a) every conditional probability is a well-conditioned
ratio, so that \(O(B)\) bits give accuracy \((e/B)^2\); (b) each ratio and
angle is computed reversibly with \(\widetilde O(B^2)\) gates; and (c) the
step errors add.

\emph{(a) Conditioning.} Band ratios have numerator and denominator at
least one after common powers of two are cancelled (Step~1). Column
prefix masses are sums of strip areas, so every nonzero one is at least
\(1/4\) (Step~2); zero prefixes are detected exactly from the integer
support \(-U_a,\ldots,U_a\). The radii \(L_a,U_a\) are integers and the
arguments of \(\mathcal H_R\) are half-integers, so at every unclipped
endpoint \(R^2-x^2\ge R-\tfrac14\ge\tfrac34\): no square root has to be
resolved near a tangency. All primitive values are \(O(M^2)\). Row
denominators are positive integers. The acceptance probability
\(\gamma_{a,j}\) has numerator at most its denominator, which is bounded
below by the same strip-area estimate. Hence evaluating the masses to
absolute accuracy \(O((e/B)^2)\) with \(O(\log M+\log(B/e))=O(B)\) bits gives
probability error \(O((e/B)^2)\) and angle error \(O(e/B)\).

\emph{(b) Evaluator cost.} Digit-by-digit square root and long division
use \(O(B)\) iterations of \(O(B)\)-bit additions and comparisons. For
\(\operatorname{atan2}\), select the quadrant exactly, scale both inputs
by a common power of two so that their norm lies in \([1/2,1]\), and run
vectoring CORDIC: \(O(B)\) shift-and-add iterations with \(O(\log B)\)
guard bits and the classical constants \(\arctan(2^{-r})\). Keeping the
\(O(B)\) intermediate words and running the computation backwards makes
these evaluations reversible with \(\widetilde O(B^2)\) gates and
\(O(B^2)\) ancillas; see also~\cite{brent1976elementary}. The same applies
to \(2\operatorname{atan2}(\sqrt p,\sqrt{1-p})\), whose two inputs have
norm one. A series evaluator with \(O(B)\) terms would cost
\(\widetilde O(B^3)\) per prefix; it is used only for the constant number
of evaluations in the target correction.

\emph{(c) Angle application and error accumulation.} A \(B\)-bit angle
is applied by \(O(B)\) controlled fixed rotations. Synthesizing each to
error \(O(e/B^2)\) costs \(O(B)\) gates, giving \(\widetilde O(B^2)\)
gates and \(O(e/B)\) synthesis error per prefix. Pairing each
synthesized half-angle rotation with its exact inverse makes the
inactive control branch exactly the identity. Every evaluation depends
only on retained controls, so each compute--rotate--uncompute step
preserves the subspace in which the temporary ancillas are zero.
The \(O(B)\) step errors, each \(O(e/B)\), therefore telescope to at most
\(e\) for suitable constants; setup and its inverse are exact, and the
inverse circuit obeys the same bound. The acceptance rotation is a single
step, so probability error \(O(e^2)\) and angle error \(O(e)\) suffice,
at cost \(\widetilde O(B^2)\). No factor proportional to the number of
grid nodes or degrees appears.
\end{proof}

\paragraph{Quantum rejection sampling with acceptance flags}
\label{appendix:flagged-rejection-sampling}

The following theorem is adapted from Eqs.~(11)--(14) in \cite{ozols2012rejection}.
\begin{theorem}[Quantum rejection sampling \cite{ozols2012rejection}]
\label{thm:standard-quantum-rejection-sampling}
Let \(u\) range over a finite label set and suppose
\[
 U|0\rangle_{Q,\mathcal A}
 =\sum_u\pi_u|u\rangle_Q|g_u\rangle_{\mathcal A},
 \qquad
 \pi_u\ge0,\quad \sum_u\pi_u^2=1,
\]
where the \(|u\rangle_Q\) are orthonormal and the auxiliary states
\(|g_u\rangle_{\mathcal A}\) are normalized. For
\(0\le\varepsilon_u\le\pi_u\), a controlled rotation on a fresh flag
\(F_{\mathrm{rej}}\) produces
\[
 \sum_u|u\rangle_Q|g_u\rangle_{\mathcal A}
 \left(
 \sqrt{\pi_u^2-\varepsilon_u^2}|0\rangle_{F_{\mathrm{rej}}}
 +\varepsilon_u|1\rangle_{F_{\mathrm{rej}}}
 \right).
\]
The success probability is \(q=\sum_u\varepsilon_u^2\), and,
when \(q>0\), the normalized state conditioned on
\(F_{\mathrm{rej}}=1\) is
\[
 \frac1{\sqrt q}\sum_u\varepsilon_u
 |u\rangle_Q|g_u\rangle_{\mathcal A}.
\]
The circuit uses one call to \(U\) and one controlled rotation; the
latter's cost includes parameter evaluation, synthesis, and
uncomputation.
\end{theorem}

For \(\pi_u>0\), the required flag rotation is
\begin{equation}
 R_{\varepsilon}(u)
 :=\frac1{\pi_u}
 \begin{pmatrix}
 \sqrt{\pi_u^2-\varepsilon_u^2}&-\varepsilon_u\\
 \varepsilon_u&\sqrt{\pi_u^2-\varepsilon_u^2}
 \end{pmatrix}
 =R_y\bigl(2\arcsin(\varepsilon_u/\pi_u)\bigr),
 \qquad
 R_{\varepsilon}(u)=I\ \text{if }\pi_u=0.
 \label{eq:quantum-rejection-rotation}
\end{equation}
A \(b\)-bit approximation of the angle is applied with \(O(b)\)
controlled fixed rotations and then uncomputed, with angle error
\(O(2^{-b})\).

\begin{proof}[Proof of \Cref{prop:flagged-quantum-rejection-sampling}]
The support condition and \(Z>0\) give \(C>0\) and \(w_u\le CP_u\).
Put \(s=\sum_uP_u\), so that \(s+\|r\|^2=1\) and \(0<Z\le Cs\). The
accepted part is \(\sqrt s\,|\psi_1\rangle|1\rangle_{H_{\mathrm{prop}}}\)
with \(|\psi_1\rangle=\sum_u\sqrt{P_u/s}\,|u\rangle_Q|g_u\rangle_{\mathcal A}\).
Apply \Cref{thm:standard-quantum-rejection-sampling} to \(|\psi_1\rangle\)
with \(\varepsilon_u=\sqrt{w_u/(Cs)}\le\sqrt{P_u/s}\), controlled on
\(H_{\mathrm{prop}}=1\), call the new flag \(F_{\mathrm{corr}}\), and apply
\(e^{i\phi_u}\) on \(F_{\mathrm{corr}}=1\). The result is
\[
 \sum_u |u\rangle_Q|g_u\rangle_{\mathcal A}
 |1\rangle_{H_{\mathrm{prop}}}
 \left(
 \sqrt{P_u-\tfrac{w_u}{C}}\,|0\rangle_{F_{\mathrm{corr}}}
 +\sqrt{\tfrac{w_u}{C}}e^{i\phi_u}|1\rangle_{F_{\mathrm{corr}}}
 \right)
 +|r\rangle_{Q,\mathcal A,H_{\mathrm{prop}}}|0\rangle_{F_{\mathrm{corr}}},
\]
whose \(F_{\mathrm{corr}}=1\) component is the claimed one, with squared
norm \(Z/C\). The circuit never needs \(s\): the rotation depends only
on \(\varepsilon_u/\sqrt{P_u/s}=\sqrt{w_u/(CP_u)}=\rho_u\). Replacing \(C\)
by a known \(\bar C\ge C\) gives success probability \(Z/\bar C\).
\end{proof}

\paragraph{Pointwise comparison with the target}
\label{appendix:circular-pointwise}
Away from radius \(\sqrt n\), the target decays like a Gaussian but the
proposal only geometrically, so their ratio is largest near the target
band and is bounded by a constant.

\begin{proof}[Proof of \Cref{qht-lemma4a}]
Let \(R=\sqrt n\), \(r=h\sqrt{j^2+k^2}\), \(a=a(j,k)\), and
\(t=|a-b_n|\). From \(b_n\le R/(hd_M)<b_n+2\) and
\(a\le r/(hd_M)<a+1\), we get \(|r-R|\ge hd_M(t-2)_+\ge(t-2)_+\), since
\(hd_M\ge\sqrt\pi>1\). Also \(h(d_M+1)\le\sqrt{2\pi}+1<4\),
\(\Sigma_{b_n}\le6(b_n+1)\), and \(b_n+1\le R+1\le\sqrt2\sqrt{n+1}\).
With the radial decay bound \Cref{eq:radial-decay-bound} and
\Cref{eq:radial-grid-proposal},
\[
 \frac{w_{n,j,k}}{P_n(j,k)}
 \le\frac{h^2(d_M+1)^2\,\Sigma_{b_n}}{\sqrt{n+1}}\,2^te^{-(r-R)^2}
 \le96\sqrt2\,2^t e^{-(t-2)_+^2}
 \le384\sqrt2<544.
\]
The last step uses that over integers \(t\ge0\) the factor
\(2^te^{-(t-2)_+^2}\) is maximized at \(t=2\) with value \(4\) (it is
\(8/e<4\) at \(t=3\) and decreases afterwards). Since
\(C_*=\csc^2(\pi/82)>680\) and \(544<\tfrac{81}{100}\cdot680\), also
\(w_{n,j,k}<\tfrac{81}{100}C_*P_n(j,k)\), so the correction amplitude
\(\rho_n(j,k)\) is below \(9/10\) uniformly.
\end{proof}

\paragraph{Exact uncomputation of ancilla qubits on the successful component}
\label{appendix:circular-cleanup}

\begin{proof}[Proof of \Cref{qht-lemma3}]
\phantomsection\label{proof:circ-step5}
Apply the upper-bound version of
\Cref{prop:flagged-quantum-rejection-sampling} to the flagged output of
\Cref{qht-lemma-radial-proposal} with \(u=(j,k)\), \(P_u=P_n(j,k)\),
\(w_u=w_{n,j,k}\), \(\phi_u=-n\theta_{jk}\), and \(\bar C=C_*\). The bound
\(w_u\le C_*P_u\) is \Cref{qht-lemma4a}, and
\Cref{qht-lemma-prep-correction} implements the correction, including the
copy of the coordinates into \(A,B\). The successful coefficients are
\(f_{n,j,k}/\sqrt{C_*}\), with probability \(Z_{n,M}/C_*\). Because
\(P_n\) is the weight in the complete flagged annular state, no
normalization by \(p_{n,M}^{\mathrm{ann}}\) appears.

On \(F_{\mathrm{corr}}=1\), XOR the coordinates from \(A,B\) into \(Q\)
(sign-extending \(Q_j\)) and flip \(H_{\mathrm{prop}}\); \(T\) and
\(\mathcal R\) are already zero by \Cref{qht-lemma-radial-proposal}.
These exact operations cost \(O(B)\) gates, clear
\(\mathcal W_{\mathrm{prep}}\), and leave the \(F_{\mathrm{corr}}=0\)
component unchanged. The successful vector becomes
\[
 \frac1{\sqrt{C_*}}\sum_{j,k}f_{n,j,k}|j,k\rangle_{AB}
 =\sqrt{\frac{Z_{n,M}}{C_*}}\,
 |\chi_{n}^{(M)}\rangle_{AB},
\]
which proves \Cref{eq:rejection-output}. The total cost is
\(\widetilde O(B^3)+\widetilde O(B^3)+O(B)=\widetilde O(B^3)\) gates
with \(O(B^2)\) reused ancillas. Implementation errors add under
composition and are budgeted in the proof of \Cref{qht-preparation}.
All operations preserve \(D\), so the action extends linearly to degree
superpositions.
\end{proof}

\paragraph{Reversible scalar evaluation}
\label{appendix:circular-arithmetic}

\begin{lemma}[reversible evaluation of the factorial normalization]
\label{qht-lemma-factorial-evaluation}
Let \(p\in\mathbb N\), \(p\ge1\), \(L=\lceil\log_2(N+1)\rceil\), and \(b=p+L\).
Uniformly for \(0\le n<N\), a reversible circuit evaluates
\(\log(n!)\) to absolute error at most \(2^{-p}\), retaining \(n\)
and clearing its temporary registers, with
\(\widetilde O(b^3)\) gates and \(O(b^2)\) ancilla qubits.
In particular, the cost is \(\widetilde O(B^3)\) when \(p=O(B)\).
\end{lemma}

\begin{proof}
Small degrees are handled by a short table of constants and large degrees
by a truncated Stirling series; neither needs a loop of length \(n\).
Set \(K=p+4\). For \(n<K\), accumulate
\(\sum_{r=1}^{K-1}[r\le n]\log r\) using \(O(K)\) controlled additions of
precomputed constants \(\log r\) (the empty sum gives \(\log0!=0\)).
For \(n\ge K\),
\begin{equation}
\log(n!)
=\left(n+\tfrac12\right)\log n-n+\tfrac12\log(2\pi)
 +\sum_{k=1}^{K-1}\frac{B_{2k}}{2k(2k-1)n^{2k-1}}+R_K(n),
\label{eq:factorial-stirling}
\end{equation}
where \(B_{2k}\) are the Bernoulli numbers. The remainder is bounded by
the first omitted term~\cite{dlmfStirling}, so
\(|B_{2K}|\le4(2K)!/(2\pi)^{2K}\) and \(n\ge K\) give
\begin{equation}
|R_K(n)|
\le\frac{4(2K-2)!}{(2\pi)^{2K}n^{2K-1}}
\le\frac{4(2K)^{2K-2}}{(2\pi)^{2K}K^{2K-1}}
=\frac1{K\pi^{2K}}<2^{-p-3}.
\label{eq:factorial-remainder}
\end{equation}
To keep intermediate values bounded, write the correction sum as
\(u\sum_{k=1}^{K-1}\beta_k(u^2)^{k-1}\) with \(u=K/n\in(0,1]\) and
\(\beta_k=B_{2k}/(2k(2k-1)K^{2k-1})\), and evaluate it by Horner's rule.
Since \(|\beta_k|\le1/(K\pi^{2k})\), the coefficients sum to less than
\(1/(8K)\) and the derivative in \(u\) is below \(1/K\), so rounding to
\(w\) fractional bits contributes \(O(K2^{-w})\). For \(\log n\), write
\(n=2^e v\) with \(1\le v<2\) and use
\(\log n=e\log2+2\sum_{j\ge0}z^{2j+1}/(2j+1)\), \(z=(v-1)/(v+1)\in[0,1/3)\),
truncated after \(O(w)\) terms. Multiplication by \(n+\tfrac12\)
amplifies this error by at most \(2^L\), so \(w=p+L+O(\log(b+2))\) makes
the arithmetic error below \(2^{-p-2}\); with \Cref{eq:factorial-remainder}
and final rounding this proves the accuracy. There are \(O(b)\)
arithmetic steps on \(O(b)\)-bit words, so schoolbook reversible
arithmetic gives \(\widetilde O(b^3)\) gates; retaining the intermediate
words and reversing uses \(O(b^2)\) ancillas~\cite{haener2018arithmetic}.
The \(O(b^2)\) constant bits are part of the classical circuit
description; no table indexed by all \(N\) degrees is needed.
\end{proof}

\paragraph{Elementary functions used in the correction.}\label{sec:correction-elementary-functions}
The other scalar evaluations also cost \(\widetilde O(B^3)\) gates and
\(O(B^2)\) ancillas. Logarithms use the bounded-argument series above.
For an exponential, amplitudes below the error threshold are set to zero
and the argument is reduced by a numerically chosen integer multiple of
\(\log2\), so only a bounded remainder enters the series. The flag angle
\(2\arcsin\rho\) has a geometrically convergent series on
\(0\le\rho\le9/10\). For \(\operatorname{atan2}(k,j)\), the quadrant and
axis cases follow from exact integer signs; otherwise, with
\(v=\min(|j|,|k|)/\max(|j|,|k|)\),
\[
 \arctan v
 =2\arctan\!\left(\frac{v}{1+\sqrt{1+v^2}}\right),
 \qquad
 0\le\frac{v}{1+\sqrt{1+v^2}}\le\sqrt2-1.
\]
Each series needs \(O(B)\) terms on \(O(B)\)-bit words, and the factors
\(n\) and the grid scales need only \(O(\log N+\log M)=O(B)\) guard
bits~\cite{vedral1996arithmetic,haener2018arithmetic}.

\paragraph{Amplitude and phase correction}
\label{appendix:circular-correction}

\begin{proof}[Proof of \Cref{qht-lemma-prep-correction}]
\phantomsection\label{proof:circ-step3}
\textit{Ideal action.} Under the exact tests \(H_{\mathrm{prop}}=1\),
\(n<N\), and \(j,k\in\mathcal I_M\), copy the coordinates from \(Q\) into
\(A,B\), compute \(\rho_n(j,k)\), rotate \(F_{\mathrm{corr}}\), apply
\(e^{-in\theta_{jk}}\) on \(F_{\mathrm{corr}}=1\), and reverse the numerical
evaluations. Other inputs are untouched, so rejected candidates keep
\(A,B,F_{\mathrm{corr}}\) at zero. By \Cref{eq:target-proposal-ratio},
\(0\le\rho_n(j,k)<9/10\), and the successful amplitude of each node is
\(\sqrt{P_n(j,k)}\,\rho_n(j,k)e^{-in\theta_{jk}}=f_{n,j,k}/\sqrt{C_*}\).
(For \(n>0\) the origin has zero amplitude; for \(n=0\) use \(0^0=1\) and
phase one.)

\textit{Amplitude precision.} Working in the log domain avoids products
of huge and tiny numbers. For nonzero targets,
\begin{equation}
 \log\rho=\tfrac12\bigl[2\log h-\log\pi-\log(n!)-r_{jk}^2
 +n\log(r_{jk}^2)-\log C_*-\log P_n(j,k)\bigr],
 \label{eq:prep-log-ratio}
\end{equation}
omitting \(n\log(r_{jk}^2)\) when \(n=0\), and
\(\log P_n(j,k)=-|a(j,k)-b_n|\log2-\log\pi-2\log(d_M+1)-\log\Sigma_{b_n}\).
The band indices are exact integers and \(\Sigma_{b_n}\ge1\) is evaluated
in closed form by \Cref{eq:radial-shell-normalizer}. The factorial uses
\Cref{qht-lemma-factorial-evaluation}, and the rest is a constant number
of range-reduced elementary functions. Setting amplitudes below
\(O(e_{\rm amp})\) to zero and clipping to \([0,9/10]\), where both flag
amplitudes have bounded derivatives, uniform \(O(e_{\rm amp})\) accuracy
gives rotation error at most \(e_{\rm amp}\). The cost is
\(\widetilde O(B^3)\) gates and \(O(B^2)\) ancillas, with no loop of
length \(n\).

\textit{Phase precision.}\phantomsection\label{proof:circ-step4}
Compute \(\theta_{jk}\) to accuracy \(O(e_{\rm phase}/N)\), reduce
\(n\theta_{jk}\) modulo \(2\pi\), and store a \(b_\phi=O(B)\)-bit word
\(z=\sum_rz_r2^r\). On \(F_{\mathrm{corr}}=1\), binary phase gates apply
\begin{equation}
 \prod_r\exp\!\left(-2\pi i z_r2^r/2^{b_\phi}\right)
 =e^{-2\pi i z/2^{b_\phi}},
 \label{eq:prep-binary-phase}
\end{equation}
with error at most \(e_{\rm phase}\) and cost
\(\widetilde O(B^3)\)~\cite{vedral1996arithmetic,draper2000addition}.
Adding the amplitude and phase errors proves the claim.
\end{proof}

\paragraph{Amplitude amplification and its error analysis}
\label{appendix:circular-amplification}

\begin{theorem}[Standard amplitude amplification
{\cite[Sec.~2, Eqs.~(1) and~(8)]{brassard2000amplification}}]
\label{thm:standard-amplitude-amplification}
Let \(U\) be a unitary, \(|\mathrm{in}\rangle\) an input
quantum state, and \(\Pi\) an orthogonal projector onto the successful
subspace. Suppose
\[
 U|\mathrm{in}\rangle
 =\sin\theta\,|\mathrm{good}\rangle
  +\cos\theta\,|\mathrm{bad}\rangle,
 \qquad 0<\theta<\pi/2,
\]
where \(|\mathrm{good}\rangle\) and \(|\mathrm{bad}\rangle\)
are normalized,
\(\Pi|\mathrm{good}\rangle=|\mathrm{good}\rangle\), and
\(\Pi|\mathrm{bad}\rangle=0\).
Then, for every \(r\in\mathbb N_0\),
\[
 \Bigl[-U(I-2|\mathrm{in}\rangle\langle\mathrm{in}|)
        U^\dagger(I-2\Pi)\Bigr]^rU|\mathrm{in}\rangle
 =\sin((2r+1)\theta)\,|\mathrm{good}\rangle
        +\cos((2r+1)\theta)\,|\mathrm{bad}\rangle.
\]
The circuit uses \(r+1\) applications of \(U\), \(r\) applications
of \(U^\dagger\), and \(r\) applications of each reflection.
\end{theorem}

The success amplitude \(\sqrt{Z_{n,M}}\sin(\pi/82)\) is almost the same
for every degree, so one fixed schedule of 20 rounds rotates every
degree to (nearly) the good state at once, coherently and without
estimating \(Z_{n,M}\). Define
\[
 \Pi_{\rm in}
 :=\Bigl(\sum_{n<N}|n\rangle\langle n|_D\Bigr)
 \otimes|0\rangle\langle0|_{A,B,\mathcal W},
 \qquad
 \Pi_{\rm succ}
 :=\Bigl(\sum_{n<N}|n\rangle\langle n|_D\Bigr)\otimes I_{AB}
 \otimes|0\rangle\langle0|_{\mathcal W_{\mathrm{prep}}}
 \otimes|1\rangle\langle1|_{F_{\mathrm{corr}}},
\]
and the circuit
\begin{equation}
 X_{F_{\mathrm{corr}}}\Bigl[-U_{\rm flag}(I-2\Pi_{\rm in})U_{\rm flag}^{\dagger}
                  (I-2\Pi_{\rm succ})\Bigr]^{20}U_{\rm flag},
 \label{eq:prep-amplification-circuit}
\end{equation}
where the final \(X_{F_{\mathrm{corr}}}\) resets the success flag.
Because \(U_{\rm flag}\) preserves \(D\), the reflections act separately
in each fixed-degree subspace.

\begin{proof}[Proof of \Cref{qht-lemma-prep-normalization}]
\phantomsection\label{proof:circ-step6}
Fix \(n<N\) and let
\(|\mathrm{good}_n\rangle:=|n\rangle_D|\chi_{n}^{(M)}\rangle_{AB}
|0\rangle_{\mathcal W_{\mathrm{prep}}}|1\rangle_{F_{\mathrm{corr}}}\) and
\(|\mathrm{bad}_n\rangle\) be as in \Cref{eq:rejection-output}. By
\Cref{qht-lemma3,eq:prep-success-amplitude},
\(U_{\rm flag}|n\rangle_D|0\rangle=\sin\vartheta_n|\mathrm{good}_n\rangle+\cos\vartheta_n|\mathrm{bad}_n\rangle\)
with \(\vartheta_n=\arcsin(\sqrt{Z_{n,M}}\sin(\pi/82))\).
\Cref{thm:standard-amplitude-amplification} with \(r=20\) gives, before
the flag reset,
\begin{equation}
 \sin(41\vartheta_n)|\mathrm{good}_n\rangle
 +\cos(41\vartheta_n)|\mathrm{bad}_n\rangle,
 \label{eq:prep-amplified-state}
\end{equation}
with real amplitudes and the same phase convention for all \(n\).
If \(Z_{n,M}=1\), then \(41\vartheta_n=\pi/2\) exactly. In general,
\(\delta_{M,N}\le1/2\) and \Cref{qht-cor-circular-normalization} give
\(\sqrt{Z_{n,M}}\in[1/2,3/2]\) and \(|\sqrt{Z_{n,M}}-1|\le\delta_{M,N}\).
On \([1/2,3/2]\),
\(\bigl|\tfrac{d}{du}41\arcsin(u\sin(\pi/82))\bigr|
\le41\sin(\pi/82)/\sqrt{1-\tfrac94\sin^2(\pi/82)}<2\), so
\(|41\vartheta_n-\pi/2|\le2\delta_{M,N}\), and the distance of
\Cref{eq:prep-amplified-state} from \(|\mathrm{good}_n\rangle\) is
\(2|\sin((41\vartheta_n-\pi/2)/2)|\le2\delta_{M,N}\). This includes the
failure leakage. The flag reset maps \(|\mathrm{good}_n\rangle\) to the
target and preserves distances. Errors for different \(n\) lie in
orthogonal degree subspaces, so the same bound holds for every
superposition \(|\alpha\rangle_D\).

The circuit makes 21 calls to \(U_{\rm flag}\) and 20 to
\(U_{\rm flag}^{\dagger}\); since
\(\|\widetilde U_{\rm flag}^{\dagger}-U_{\rm flag}^{\dagger}\|=\|\widetilde U_{\rm flag}-U_{\rm flag}\|\),
telescoping adds \(41e_{\rm flag}\), proving
\Cref{eq:prep-amplification-error}.

For \Cref{eq:prep-amplification-success}, let \(|\psi\rangle\) be the
circuit output, \(|\tau\rangle\) the normalized target, and
\(e:=2\delta_{M,N}+41e_{\rm flag}\ge\||\psi\rangle-|\tau\rangle\|\).
With \(P\) the projector onto \(F_{\mathrm{corr}}=0\), \(P|\tau\rangle=|\tau\rangle\),
so \(1-\|P\psi\|^2=\|(I-P)(\psi-\tau)\|^2\le e^2\). If \(e<1\), then
\(\operatorname{Re}\langle\tau|\psi\rangle\ge1-e^2/2>0\) and
\[
 \Bigl\|\frac{P|\psi\rangle}{\|P\psi\|}-|\tau\rangle\Bigr\|^2
 =2-\frac{2\operatorname{Re}\langle\tau|\psi\rangle}{\|P\psi\|}
 \le2-2\operatorname{Re}\langle\tau|\psi\rangle
 =\||\psi\rangle-|\tau\rangle\|^2\le e^2,
\]
which gives the conditional-state bound after removing the common factor
\(|0\rangle_{F_{\mathrm{corr}}}\). Each reflection consists of exact
register-zero, degree, and flag tests followed by a sign flip, costing
\(O(B^2)\) gates; all approximation errors sit in the calls to
\(U_{\rm flag}\) and \(U_{\rm flag}^\dagger\).
\end{proof}

\section{Implementation details for the quantum Hermite transform}
\label{appendix:qht-implementation}

This appendix proves the stage lemmas of Section~\ref{sec:qht}. All the
spatial operations in Stages~2 and~3 are products of a constant number
of quadratic shears, and every shear is a diagonal phase conjugated by
Fourier transforms. We therefore (i) compile Fourier transforms and
diagonal phases efficiently; (ii) show that a constant-length product of
shears on the grid tracks the continuum rotation up to an error
exponentially small in \(M\); (iii) use this to bound degree erasure and
Hermite conversion; and (iv) build the one-dimensional ground-state
preparer that clears register \(B\).

\paragraph{Efficient compilation of Fourier transforms and shears}
\label{efficient-fourier-shear-compilation}
Every phase we need is of the form \(e^{2\pi ia/2^p}\) for an integer
\(a\) computed from the data. Adding \(a\) into a fixed ``phase-gradient''
register kicks back exactly this phase, so each layer of phase gates
costs one reversible addition, and the gradient state is prepared only
once.

\emph{Gate model.} Throughout the paper, elementary gates are
Clifford\(+T\) gates, and reversible arithmetic is exact in this gate set.
A single-qubit rotation is approximated to operator-norm accuracy
\(\zeta\) using \(O(\log(1/\zeta))\) elementary gates, for example by the
ancilla-free synthesis of Ross and Selinger~\cite{ross2016optimal}. We
call this step \emph{rotation synthesis}; it is the only source of
gate-level approximation error.

\begin{lemma}[Compilation of Fourier transforms and shear phases]
\label{qht-lemma-fast-shear-circuits}
Let \(M=2^m\), let \(0<\eta<1/2\), and put
\(b=m+\lceil\log_2(1/\eta)\rceil+1\).
A centered Fourier transform, its inverse, and each diagonal phase
\(e^{i\tau\overline x_A\overline x_B}\), for a specified classical
coefficient \(|\tau|=O(1)\) supplied or precomputed to the required
\(O(b)\)-bit accuracy, have unitary implementations with
\(O(b^2)\) elementary gates and \(O(b^2)\) ancilla qubits.
Each implementation approximates a specified unitary extension of
the desired operation on the data registers and ancilla qubits in operator
norm by at most \(\eta\). The ideal extension returns
zero-initialized ancilla qubits to zero.
The same bounds hold for controlled versions and for the mixed
shears obtained by Fourier conjugation.
\end{lemma}

\begin{proof}
For \(p\ge1\), let
\(|\gamma_p\rangle:=2^{-p/2}\sum_{z=0}^{2^p-1}e^{-2\pi iz/2^p}|z\rangle\).
Adding an integer \(a\) modulo \(2^p\) gives
\(|a\rangle|\gamma_p\rangle\mapsto e^{2\pi ia/2^p}|a\rangle|\gamma_p\rangle\),
also when the addition is controlled; a ripple-carry adder uses \(O(p)\)
gates~\cite{nam2020approximate}. The state \(|\gamma_p\rangle\) is a
product of \(p\) single-qubit states, so by rotation synthesis it is
prepared to accuracy \(\zeta\) with \(O(p\log(p/\zeta))\) gates. If
\(V,\widetilde V\) are the ideal and synthesized preparations and \(C\) is
the exact sequence of additions and data gates, then
\(\|\widetilde V^\dagger C\widetilde V-V^\dagger CV\|\le2\zeta\) on the
whole augmented space. Thus the preparation error is paid once, not once
per addition, and the bound covers residual ancilla amplitude and is
stable under composition, control, and inversion.

\emph{Fourier transform.} In the textbook QFT, the controlled phases
after the Hadamard on bit \(i\) jointly apply
\(\exp(2\pi ix_ia_i/2^{i+1})\) with \(a_i=\sum_{r<i}2^rx_r\). With
\(p=m\), this is one addition of \(2^{m-i-1}a_i\) controlled on bit
\(i\). The \(m\) additions cost \(O(m^2)\) and the gradient state
\(O(m\log(m/\eta))\), for \(O(b^2)\) in total. Reversing the circuit and
encoding signed indices modulo \(M\) gives the centered convention for
\(F\). For a controlled transform, control the Hadamards, additions, and
bit reversal, and leave the gradient preparation unconditional; the
control-zero branch is then exactly the identity.

\emph{Diagonal shear.} Since \(x_jy_k=(2\pi/M)jk\), choose
\(p=2m+O(\log(1/\eta))=O(b)\) and an integer \(c\) with
\(|\tau/M-c/2^p|\le2^{-p}\). Compute \(a=cjk\bmod2^p\) by schoolbook
multiplication in \(O(b^2)\) gates, add it to \(|\gamma_p\rangle\), and
uncompute \(a\). The phase error is at most
\(2\pi|jk|\,|\tau/M-c/2^p|\le\pi M^2/2^{p+1}\le\eta/2\) for a suitable
constant in \(p\), and the gradient preparation receives the rest of the
budget.

\emph{Mixed shears.} Each mixed shear, including
\(e^{i\tau\overline p_A\overline p_B}\), is a diagonal shear conjugated by
a constant number of centered Fourier transforms; splitting the error
budget among them proves the claim. All coefficients are classical
constants precomputed to \(O(b)\) bits; no trigonometric function is
evaluated on quantum data.
\end{proof}

Below, ideal Fourier and shear operations mean the unitary extensions of
\Cref{qht-lemma-fast-shear-circuits}, with their ancillas implicit, so the
same bounds apply to exact circuit inverses and controlled operations.

\paragraph{Finite-grid rotations and mixer compatibility}
\label{appendix:qht-rotation-simulation}
Write \(\nu_\phi=\max\{1,\lceil2|\phi|/\pi\rceil\}\) and
\(\delta_\phi=\phi/\nu_\phi\), so that \(\nu_\phi\le4\) and
\(|\delta_\phi|\le\pi/2\) for \(|\phi|\le2\pi\). Define
\begin{equation}
R_M(\phi):=
\left(
 e^{-i\tan(\delta_\phi/4)\overline x_A\overline p_B}
 e^{i\sin(\delta_\phi/2)\overline p_A\overline x_B}
 e^{-i\tan(\delta_\phi/4)\overline x_A\overline p_B}
\right)^{\nu_\phi},
\label{eq:qht-discrete-R}
\end{equation}
with each tangent shear split into three equal factors and each sine
shear into four, so that every coefficient obeys the restriction
\(|\tau|\le1/(2e)\) of \Cref{qht-lemma-shear-discretization}. For
smooth amplitudes, define the sampling map
\begin{equation}
 \mathcal T_M|\varphi\rangle_{AB}
 :=h\sum_{j,k\in\mathcal I_M}\varphi(x_j,y_k)|j,k\rangle_{AB},
 \qquad\text{so that}\qquad
 \mathcal T_M|\psi_r\rangle_A|\psi_s\rangle_B
 =|\Psi_r^{(M)}\rangle_A|\Psi_s^{(M)}\rangle_B.
 \label{eq:qht-sampled-fock-product}
\end{equation}

\begin{lemma}[finite-grid simulation of the QHT quadratic rotations]
\label{qht-lemma-rotations}
For the fixed mixer \(G=e^{-i(\pi/2)S}\), use the quantum circuit
\begin{equation*}
G_M
:=e^{-i(\sqrt2-1)\overline p_A\overline p_B}
  e^{-i\overline x_A\overline x_B/\sqrt2}
  e^{-i(\sqrt2-1)\overline p_A\overline p_B}.
\end{equation*}
For \(|\phi|\le2\pi\), let \(R_M(\phi)\) be the circuit in
\Cref{eq:qht-discrete-R} for \(e^{i\phi J}\). In particular,
\(R_M(4\pi2^s/Q)\) is the circuit used for \(R_Q^{2^s}\).
For each pair
\((U,U_M)\in\{(G,G_M),\,(G^\dagger,G_M^\dagger),\,(e^{i\phi J},R_M(\phi))\}\),
there are constants \(C_{\mathrm{rot}},C_0,\gamma_0>0\),
uniform over these angles and pairs, such that
\begin{equation}
\left\|(U_M\mathcal T_M-\mathcal T_M U)\Pi_{\le K}\right\|
\le C_0e^{-\gamma_0M},
\qquad M\ge C_{\mathrm{rot}}(K+1).
\label{eq:qht-rotation-operator-bound}
\end{equation}
Here \(K\in\mathbb N_0\), and \(\Pi_{\le K}\) projects onto the continuum span of
\(\{|\psi_r\rangle_A|\psi_s\rangle_B:r+s\le K\}\).
In particular, the conversion circuit is
\begin{equation}
G_M^\dagger
=\left(e^{i(\sqrt2-1)\overline p_A\overline p_B/3}\right)^3
  e^{i\overline x_A\overline x_B/\sqrt2}
  \left(e^{i(\sqrt2-1)\overline p_A\overline p_B/3}\right)^3.
\label{eq:qht-S-conversion-circuit}
\end{equation}
\end{lemma}

A complete rotation preserves total occupation, but individual shears
do not: an intermediate state can leak into high Fock levels, where the
grid is no longer accurate. The proof uses the fact that each circuit
has a \emph{constant} number of shears, so this leakage costs only a
constant factor in the grid size.

\begin{proof}
\textbf{Step 1: factor count and coefficients.} The factorizations
\Cref{eq:source-2-4,eq:source-2-5} give the continuum products. At
\(\vartheta=\pi/2\), \(\tan(\vartheta/4)=\sqrt2-1\) and
\(\sin(\vartheta/2)=1/\sqrt2\), which gives
\Cref{eq:qht-S-conversion-circuit} and, with signs reversed, \(G_M\). The
momentum coefficients satisfy \((\sqrt2-1)/3<1/(2e)\), and the position
shear needs no restriction (it commutes with sampling,
\Cref{qht-lemma-shear-discretization}). For a piece of
\(R_M(\phi)\), \(|\tan(\delta_\phi/4)|/3\le(\sqrt2-1)/3\) and
\(|\sin(\delta_\phi/2)|/4\le1/(4\sqrt2)<1/(2e)\). Thus \(G_M\),
\(G_M^\dagger\), and each of the \(\nu_\phi\le4\) pieces of \(R_M(\phi)\)
are products of \(r_{\mathrm{sh}}\le10\) shears from
\(\{x_Ax_B,\,p_Ap_B,\,x_Ap_B,\,p_Ax_B\}\) with coefficients at most
\(1/(2e)\), independently of \(K,M,N\).

\textbf{Step 2: basis inputs.} Write \(R_M(\phi)=P_M^{\nu_\phi}\), with
\(P_M\) the circuit for one piece \(e^{i\delta_\phi J}\), and let
\((V,V_M)\) be any of \((G,G_M)\), \((G^\dagger,G_M^\dagger)\),
\((e^{i\delta_\phi J},P_M)\). We apply Lemma~3.1 of~\cite{iyer2026sun},
whose grid dimension \(L\) and input occupation \(M\) correspond to our
\(M\) and \(r+s\). That lemma takes as input a single product Fock state
of fixed total occupation, as here, and controls the intermediate
high-occupation tails by Taylor truncations of the successive shears.
Two points in applying it need care.
\begin{itemize}
\item \emph{Grid condition.} The statement of Lemma~3.1 requires
\(L\ge c'2^{r}M\) with \(c'>1\), while its proof uses the single-shear
lemmas (their Lemmas~3.3--3.4) under the hypothesis that all
intermediate occupations are at most \(c'L\) with \(c'<1\), and ends with
a condition of the form \(L\ge2^rM/c'\). Both versions say that \(L\) is
at least a constant multiple of \(2^r\) times the occupation. Since our
\(r=r_{\mathrm{sh}}\le10\), choosing \(C_{\mathrm{rot}}\) as a
sufficiently large absolute constant (of order \(2^{10}\) times the
larger of the two constants) satisfies either version for every
\(r+s\le K\) whenever \(M\ge C_{\mathrm{rot}}(K+1)\).
\item \emph{Coefficient condition.} Lemma~3.1 is stated without a bound
on the shear coefficients, but its proof invokes the single-shear
estimates for \(p_ip_j\) and \(x_ip_j\) (\(i\ne j\)), which assume
\(|\tau|\le1/(2e)\). Step~1 guarantees this bound for every factor, and
all our mixed shears couple different modes.
\end{itemize}
The resulting error is exponentially small in \(L\); the polynomial
prefactor in the source's union bound is \(O(L)\) for two modes and is
absorbed by decreasing the rate. Hence, for \(M\ge C_{\mathrm{rot}}(K+1)\)
and \(r+s\le K\),
\[
\left\|(V_M\mathcal T_M-\mathcal T_M V)
 |\psi_r\rangle_A|\psi_s\rangle_B\right\|
\le C_1e^{-\gamma_1M},
\]
with \(C_1,\gamma_1\) uniform over the pairs and angles by Step~1. Here
\(V|\psi_r\rangle_A|\psi_s\rangle_B=\sum_{r'+s'=r+s}\beta^{rs}_{r's'}|\psi_{r'}\rangle_A|\psi_{s'}\rangle_B\),
so \(\mathcal T_MV|\psi_r\rangle_A|\psi_s\rangle_B\) is exactly the sampled
target.

\textbf{Step 3: superpositions.} The range of \(\Pi_{\le K}\) has
dimension \(d_K=(K+1)(K+2)/2\). For a state
\(f=\sum_{r+s\le K}b_{rs}|\psi_r\rangle_A|\psi_s\rangle_B\),
Cauchy--Schwarz gives
\(\|(V_M\mathcal T_M-\mathcal T_MV)f\|\le C_1\sqrt{d_K}\,e^{-\gamma_1M}\le C_2e^{-\gamma_0M}\),
since \(K=O(M)\). This proves \Cref{eq:qht-rotation-operator-bound} for
\(G\) and \(G^\dagger\).

\textbf{Step 4: angular pieces.} For
\(f\in\operatorname{ran}\Pi_{\le K}\), put
\(g_\ell:=e^{i(\ell-1)\delta_\phi J}f\); by \Cref{eq:source-3-13b}, \(J\)
preserves total occupation, so \(g_\ell\in\operatorname{ran}\Pi_{\le K}\).
Telescoping,
\[
\bigl(R_M(\phi)\mathcal T_M-\mathcal T_Me^{i\phi J}\bigr)f
=\sum_{\ell=1}^{\nu_\phi}P_M^{\nu_\phi-\ell}
 \bigl(P_M\mathcal T_M-\mathcal T_Me^{i\delta_\phi J}\bigr)g_\ell,
\]
whose norm is at most \(4C_2e^{-\gamma_0M}\). Only products of at most ten
shears enter the grid condition, so \(C_{\mathrm{rot}}\) does not depend
on the number of pieces. A controlled rotation has zero error on the
control-zero branch and the same error on the control-one branch.
\end{proof}

The lemma compares shear circuits with sampled continuum evolutions; it
does not claim exact identities for exponentials of the barred versions
of \(S\) or \(J\). Gate-synthesis error is added separately in the proof
of \Cref{thm:qht}.

For the comparison with discrete circular-mode states, let
\(a_n:=|\Psi_n^{(M)}\rangle_A|\Psi_0^{(M)}\rangle_B\) and
\(c_n:=|\chi_{n,\mathrm{raw}}^{(M)}\rangle_{AB}\). In the continuum,
\(G|\psi_n\rangle_A|\psi_0\rangle_B=|\chi_n\rangle_{AB}\) by
Lemma~\ref{qht-lemma1}.

\begin{proposition}[finite-grid mixer compatibility]
\label{qht-prop4}
There are constants \(C_0,\gamma_0>0\) such that, whenever \(n<N\le c_0M\),
\begin{equation}
\|G_Ma_n-c_n\|
\le\varepsilon_M:=C_0e^{-\gamma_0M},
\label{eq:source-7-3}
\end{equation}
and, for every \(|\phi|\le2\pi\),
\begin{equation}
\|R_M(\phi)c_n-e^{i\phi n/2}c_n\|
\le\varepsilon_M.
\label{eq:source-7-4}
\end{equation}
\end{proposition}

\begin{proof}
By \Cref{eq:qht-sampled-fock-product} and Lemma~\ref{qht-lemma1},
\(a_n=\mathcal T_M|\psi_n\rangle_A|\psi_0\rangle_B\) and
\(c_n=\mathcal T_M|\chi_n\rangle_{AB}=\mathcal T_MG|\psi_n\rangle_A|\psi_0\rangle_B\),
with \(|\chi_n\rangle_{AB}\in\operatorname{ran}\Pi_{\le n}\) by
\Cref{qht-lemma-circular-expansion}. Lemma~\ref{qht-lemma2} gives
\(e^{i\phi J}|\chi_n\rangle_{AB}=e^{i\phi n/2}|\chi_n\rangle_{AB}\).
Applying \Cref{qht-lemma-rotations} with \(K=N-1\) to \(U=G\) and
\(U=e^{i\phi J}\), and choosing \(c_0\le1/C_{\mathrm{rot}}\), proves both
bounds.
\end{proof}

\paragraph{Coherent erasure of the degree register}
\label{coherent-erasure-of-the-degree-register}
Let \(q=\lceil\log_2(2N)\rceil\), \(Q=2^q\), and
\(R_Q=e^{i(4\pi/Q)J}\). By \Cref{eq:source-3-14},
\begin{equation}
R_Q|\chi_n\rangle_{AB}
=e^{2\pi i n/Q}|\chi_n\rangle_{AB},
\label{eq:source-6-3}
\end{equation}
and since \(n<N\le Q/2\), the phase \(n/Q\) has an exact \(q\)-bit
expansion. In the continuum, the eraser
\(\mathsf{ERASE}=\mathsf{PE}^\dagger\,\mathsf{XOR}_{E\to D}\,\mathsf{PE}\)
therefore acts as
\begin{align}
|n\rangle_D|\chi_n\rangle_{AB}|0^q\rangle_E
&\xrightarrow{\ \mathsf{PE}\ }
|n\rangle_D|\chi_n\rangle_{AB}|n\rangle_E,
\label{eq:source-6-A1}\\
&\xrightarrow{\ \mathsf{XOR}\ }
|0\rangle_D|\chi_n\rangle_{AB}|n\rangle_E,
\label{eq:source-6-A2}\\
&\xrightarrow{\ \mathsf{PE}^\dagger\ }
|0\rangle_D|\chi_n\rangle_{AB}|0^q\rangle_E,
\label{eq:source-6-A3}
\end{align}
and by linearity it erases the label on every superposition. Each
controlled power \(R_Q^{2^s}=e^{i\phi_sJ}\), \(\phi_s=4\pi2^s/Q\), is
compiled directly as \(R_M(\phi_s)\) with a constant number of shears,
rather than as \(2^s\) repetitions of \(R_Q\); this is the
fast-forwarding step. We do not assume
\(R_M(\phi_s)=R_M(4\pi/Q)^{2^s}\).

\begin{algorithm}[H]
\caption{\(\mathsf{EraseDegree}\) by directly compiled angular rotations}
\label{alg:erase-degree}
\small
\begin{algorithmic}[1]
\Require Discrete circular-mode quantum state on registers $A,B$, correlated
  with degree register $D$; $E=|0^q\rangle$;
  $q_D=\lceil\log_2N\rceil$, $q=\lceil\log_2(2N)\rceil$, $Q=2^q$.
\Ensure Degree and phase registers are cleared up to the error in \Cref{eq:source-6-14}.
\State Apply $H^{\otimes q}$ to $E$.
\For{$s=0,\ldots,q-1$}
  \State Controlled by bit $s$ of $E$, apply the directly compiled circuit
    $\widetilde R_M(4\pi2^s/Q)$ on $A,B$.
\EndFor
\State Apply the inverse $q$-qubit QFT to $E$.
\State XOR the lowest $q_D$ bits of $E$ into $D$.
\State Reverse the phase-estimation steps to reset $E$.
\end{algorithmic}
\end{algorithm}

\paragraph{Finite-grid error analysis}
\label{formal-finite-grid-error-analysis}
On the grid, \(|\chi_n^{(M)}\rangle\) is only an approximate eigenstate of
\(R_M(\phi)\), and different degrees need not be exactly orthogonal. We
therefore bound the error degree by degree and then sum coherently.

\begin{lemma}[approximate angular eigenphase]
\label{qht-lemma4b}
For every \(n<N\) and \(|\phi|\le2\pi\),
\begin{equation}
\left\|
R_M(\phi)|\chi_{n}^{(M)}\rangle
-e^{i\phi n/2}|\chi_{n}^{(M)}\rangle
\right\|
\le4\varepsilon_M.
\label{eq:source-6-10}
\end{equation}
\end{lemma}

\begin{proof}
Divide \Cref{eq:source-7-4} by \(\|c_n\|\ge1/2\)
(\Cref{qht-cor-circular-normalization}); this gives
\(2\varepsilon_M\le4\varepsilon_M\).
\end{proof}

If the synthesized \(\widetilde R_M(\phi_s)\) is within
\(\eta_{\mathrm{rot},s}\) of \(R_M(\phi_s)\) in operator norm, put
\begin{equation}
\rho_s:=4\varepsilon_M+\eta_{\mathrm{rot},s},
\qquad
\rho:=\max_s\rho_s;
\label{eq:source-6-11}
\end{equation}
the same bound holds for the controlled versions.

\begin{lemma}[phase-estimation telescoping bound]
\label{qht-lemma5}
Let \(\widetilde{\mathsf{PE}}\) be the implemented \(q\)-bit
phase-estimation circuit, and let \(\eta_{\mathrm{QFT}}\) bound the
operator error in the phase-register Fourier transform. Then, for every
\(n<N\),
\begin{equation}
\left\|
\widetilde{\mathsf{PE}}
\left(|\chi_{n}^{(M)}\rangle|0^q\rangle_E\right)
-
|\chi_{n}^{(M)}\rangle|n\rangle_E
\right\|
\le
\eta_{\mathrm{PE}}
:=q\rho+\eta_{\mathrm{QFT}}.
\label{eq:source-6-12}
\end{equation}
The inverse phase-estimation circuit obeys the same bound.
\end{lemma}

\begin{proof}
For fixed \(n\), compare with the circuit in which each controlled
spatial rotation is replaced by the phase gate \(e^{2\pi in2^s/Q}\) on its
control qubit. By the hybrid argument
\(\|U_q\cdots U_1\psi-V_q\cdots V_1\psi\|\le\sum_s\|(U_s-V_s)\psi_s\|\),
with \(\psi_s\) the ideal intermediate states, each replacement costs at
most \(\rho\) and the QFT costs \(\eta_{\mathrm{QFT}}\). The comparison
circuit is exact phase estimation, which outputs \(|n\rangle_E\) because
\(n/Q\) has an exact \(q\)-bit expansion.
\end{proof}

\begin{lemma}[finite-grid eraser bound]
\label{qht-lemma6}
For every \(n<N\),
\begin{equation}
\Bigl\|\widetilde{\mathsf{ERASE}}
 \bigl[|n\rangle_D|\chi_{n}^{(M)}\rangle_{AB}|0^q\rangle_E\bigr]
 -|0\rangle_D|\chi_{n}^{(M)}\rangle_{AB}|0^q\rangle_E\Bigr\|
 \le2\eta_{\mathrm{PE}}.
\label{eq:source-6-13}
\end{equation}
\end{lemma}

\begin{proof}
The XOR is exact and unitary, so the forward and inverse
phase-estimation errors add, each at most \(\eta_{\mathrm{PE}}\).
\end{proof}

For an input \(|\alpha\rangle_D=\sum_{n<N}\alpha_n|n\rangle_D\), let
\(e_n\) be the error vector in \Cref{eq:source-6-13}. Cauchy--Schwarz,
\(\|\sum_n\alpha_ne_n\|\le(\sum_n|\alpha_n|^2)^{1/2}(\sum_n\|e_n\|^2)^{1/2}\),
gives
\begin{equation}
\Biggl\|
\widetilde{\mathsf{ERASE}}
 \Bigl[\sum_{n=0}^{N-1}\alpha_n|n\rangle_D
 |\chi_{n}^{(M)}\rangle_{AB}|0^q\rangle_E\Bigr]
- |0\rangle_D\otimes
 \sum_{n=0}^{N-1}\alpha_n
 |\chi_{n}^{(M)}\rangle_{AB}
 \otimes|0^q\rangle_E
\Biggr\|
\le2\sqrt N\,\eta_{\mathrm{PE}},
\label{eq:source-6-14}
\end{equation}
without assuming orthogonality of the circular states.

\paragraph{Cost of degree erasure}
\label{complexity-of-algorithm-2}
Algorithm~\ref{alg:erase-degree} uses \(q=O(\log N)\) phase qubits and
\(2q\) controlled rotations (forward and inverse). Each rotation is a
constant number of shears, each costing \(O(B^2)\) gates by
\Cref{qht-lemma-fast-shear-circuits} when its error budget is
\(O(\epsilon/(\sqrt N\log N))\). The two QFTs on \(E\) cost
\(O(q^2+q\log(q/\eta_{\mathrm{QFT}}))\) and the XOR \(O(\log N)\). The
total is
\begin{equation}
\widetilde O(B^2\log N)
\label{eq:source-6-16}
\end{equation}
gates, with \(O(B^2)\) reusable ancillas.

\paragraph{Fixed conversion and ground-register uncomputation}
\label{fixed-conversion-and-ground-register-cleanup}
Since \(G_M\) is unitary, \Cref{eq:source-7-3} gives
\begin{equation}
\|G_M^\dagger c_n-a_n\|\le\varepsilon_M,
\label{eq:source-7-5}
\end{equation}
and dividing by \(\|c_n\|\ge1/2\),
\begin{equation}
\Bigl\|G_M^\dagger|\chi_{n}^{(M)}\rangle-\frac{a_n}{\|c_n\|}\Bigr\|
\le2\varepsilon_M.
\label{eq:source-7-6}
\end{equation}
Let \(|\widehat\Psi_n^{(M)}\rangle:=|\Psi_n^{(M)}\rangle/\|\Psi_n^{(M)}\|\).
By \Cref{eq:source-2-2,qht-cor-circular-normalization},
\(\|\Psi_n^{(M)}\|\in[\sqrt{1-\delta_{M,N}},\sqrt{1+\delta_{M,N}}]\), so
\(\|a_n\|\) and \(\|c_n\|\) both lie in
\([1-\delta_{M,N},1+\delta_{M,N}]\). For \(\delta_{M,N}\le1/4\), this gives
\(\bigl\|a_n/\|c_n\|-a_n/\|a_n\|\bigr\|=\bigl|\|a_n\|/\|c_n\|-1\bigr|\le4\delta_{M,N}\),
and hence
\begin{equation}
\left\|
G_M^\dagger|\chi_{n}^{(M)}\rangle
-
|\widehat\Psi_n^{(M)}\rangle_A
|\widehat\Psi_0^{(M)}\rangle_B
\right\|
\le
2\varepsilon_M+4\delta_{M,N}.
\label{eq:source-7-7}
\end{equation}

\begin{proposition}[operator-norm circular-mode-to-Hermite conversion]
\label{qht-prop5}
Under the hypotheses of Proposition~\ref{qht-prop4},
if \(\delta_{M,N}\le1/4\), then for every input quantum state
\(|\alpha\rangle_D=\sum_{n=0}^{N-1}\alpha_n|n\rangle_D\),
\begin{equation}
\Biggl\|G_M^\dagger
 \Bigl(\sum_{n=0}^{N-1}\alpha_n
 |\chi_{n}^{(M)}\rangle_{AB}\Bigr)
 -\bigl(\Phi_{M,N}|\alpha\rangle_D\bigr)
   \otimes|\widehat\Psi_0^{(M)}\rangle_B\Biggr\|
 \le\sqrt N\bigl(2\varepsilon_M+5\delta_{M,N}\bigr).
\label{eq:source-7-17}
\end{equation}
\end{proposition}

\begin{proof}
Since \(\bigl\||\widehat\Psi_n^{(M)}\rangle-|\Psi_n^{(M)}\rangle\bigr\|=|1-\|\Psi_n^{(M)}\||\le\delta_{M,N}\),
\Cref{eq:source-7-7} bounds each column error
\(e_n:=G_M^\dagger|\chi_{n}^{(M)}\rangle-|\Psi_n^{(M)}\rangle_A|\widehat\Psi_0^{(M)}\rangle_B\)
by \(2\varepsilon_M+5\delta_{M,N}\). Cauchy--Schwarz over \(n\), as in
\Cref{eq:source-6-14}, gives the claim.
\end{proof}

It remains to reset register \(B\), which holds (approximately) the
sampled Gaussian. We unprepare it by running a one-dimensional version of
the circular-state preparer in reverse: a signed geometric proposal, one
rejection step, and one round of amplitude amplification. The target
weights are
\begin{equation}
h|\psi_0(y_k)|^2
=\frac h{\sqrt\pi}e^{-y_k^2},
\label{eq:source-7-18}
\end{equation}
and the proposal is
\begin{equation}
 q_\lambda(k)=
 \begin{cases}
 Z(\lambda)^{-1},&k=0,\\
 e^{-\lambda|k|}/(2Z(\lambda)),&0<|k|\le M-1,
 \end{cases}
 \qquad
 Z(\lambda)=\frac{1-e^{-\lambda M}}{1-e^{-\lambda}},
 \quad 0<\lambda\le1.
 \label{eq:geometric-proposal}
\end{equation}
Its magnitude part is the product state
\(Z(\lambda)^{-1/2}\sum_{a=0}^{M-1}e^{-\lambda a/2}|a\rangle
=\bigotimes_{r=0}^{m-1}(|0\rangle+e^{-\lambda2^r/2}|1\rangle)/\sqrt{1+e^{-\lambda2^r}}\),
and the sign is chosen uniformly when the magnitude is nonzero. Since
\(Z(\lambda)\le2/\lambda\),
\begin{equation}
 q_\lambda(k)\ge\frac{\lambda}{4}e^{-\lambda|k|},
 \qquad |k|\le M-1,
 \label{eq:geometric-lower-bound}
\end{equation}
and with \(\lambda=h\), using \(h|k|=|y_k|\),
\begin{equation}
\frac{h|\psi_0(y_k)|^2}{q_h(k)}
\le
\frac4{\sqrt\pi}e^{-y_k^2+|y_k|}
\le
\frac{4e^{1/4}}{\sqrt\pi}.
\label{eq:source-7-19}
\end{equation}

\begin{lemma}[ground-state preparation and uncomputation]
\label{qht-lemma-ground-preparation}
Suppose \(M\ge8\) and \(\delta_{M,N}\le1/2\), and let
\(0<e_{\rm g}<1/2\) bound the operator error of one flagged preparation
call. There is a unitary circuit \(U_0\), with ancilla registers
\(\mathcal W=(\mathcal R,F)\), such that
\[
 \left\|U_0|0\rangle_{B,\mathcal W}
 -|\widehat\Psi_0^{(M)}\rangle_B|0\rangle_{\mathcal W}\right\|
 \le2\delta_{M,N}+3e_{\rm g},
 \qquad
 \left\|U_0^\dagger
 \bigl(|\widehat\Psi_0^{(M)}\rangle_B|0\rangle_{\mathcal W}\bigr)
 -|0\rangle_{B,\mathcal W}\right\|
 \le2\delta_{M,N}+3e_{\rm g}.
\]
For \(B=\Theta(\log M+\log(1/e_{\rm g}))\), preparation and its
inverse each use \(\widetilde O(B^3)\) gates and \(O(B^2)\) ancilla
qubits. Both bounds hold unchanged when the displayed input and target
are tensored with any quantum state on registers that the circuit
leaves untouched.
\end{lemma}

\begin{proof}
Prepare \(q_h\), reject indices outside \(\mathcal I_M\), and on the rest
rotate a flag with amplitude
\(\rho_k=\sqrt{h|\psi_0(y_k)|^2/(4q_h(k))}\); by \Cref{eq:source-7-19},
\(\rho_k^2\le e^{1/4}/\sqrt\pi<81/100\). Copy the accepted index into
\(B\) and erase its signed encoding on success, as in \Cref{qht-lemma3}.
The clean successful component is
\(\tfrac12|\Psi_0^{(M)}\rangle_B|0\rangle_{\mathcal R}|1\rangle_F
=\tfrac{\|\Psi_0^{(M)}\|}{2}|\widehat\Psi_0^{(M)}\rangle_B|0\rangle_{\mathcal R}|1\rangle_F\).
The \(m\) product-state angles and the normalization are precomputed, so
the proposal costs \(\widetilde O(B^2)\) gates; the flag rotation and its
uncomputation cost \(\widetilde O(B^3)\) gates and \(O(B^2)\) ancillas by
the elementary-function estimates in
``\nameref{appendix:circular-arithmetic}''.

The nominal success amplitude is \(1/2=\sin(\pi/6)\), so one
amplitude-amplification round (as in
\Cref{eq:prep-amplification-circuit}) rotates the angle to \(\pi/2\). For
the actual amplitude \(\sin\theta=\|\Psi_0^{(M)}\|/2\), with
\(\bigl|\|\Psi_0^{(M)}\|^2-1\bigr|\le\delta_{M,N}\), the mean value theorem
gives \(|3\theta-\pi/2|\le2\delta_{M,N}\), which bounds the full-state
error after amplification and flag reset. The round makes three calls to
the flagged unitary, adding \(3e_{\rm g}\). The inverse bound follows by
applying \(U_0^\dagger\), and tensoring with untouched registers preserves
norms, so no factor of \(N\) appears.
\end{proof}

\paragraph{Proofs of the degree-erasure and conversion guarantees}
\label{appendix:qht-stage-proofs}

\begin{proof}[Proof of \Cref{qht-stage-erasure}]
Apply Algorithm~\ref{alg:erase-degree} with tolerances
\(\eta_{\mathrm{rot}}\) and \(\eta_{\mathrm{QFT}}\). Substituting
\(\rho\le4\varepsilon_M+\eta_{\mathrm{rot}}\) into \Cref{eq:source-6-14}
gives \(\eta_E\). The compiler bounds of
\Cref{qht-lemma-fast-shear-circuits} hold on the full register space, so
residual ancilla amplitude is included, and the inverse QPE is the exact
inverse of the implemented circuit. The cost is
\Cref{eq:source-6-16} with precision \(B_E\).
\end{proof}

\begin{proof}[Proof of \Cref{qht-stage-conversion}]
Let \(U_0\) be as in \Cref{qht-lemma-ground-preparation}, and set
\(U_H=U_0^\dagger\widetilde G_M^\dagger\) and \(V_H=U_0^\dagger G_M^\dagger\),
so that \(\|U_H-V_H\|\le\eta_{\mathrm{mix}}\). With
\[
 |\zeta_\alpha\rangle
 :=|0\rangle_{D,\mathcal W}\otimes
 \sum_{n=0}^{N-1}\alpha_n
 |\chi_{n}^{(M)}\rangle_{AB},
 \qquad
 |\vartheta_\alpha\rangle
 :=|0\rangle_{D,B,\mathcal W}\otimes\Phi_{M,N}|\alpha\rangle_D,
\]
\Cref{qht-prop5,qht-lemma-ground-preparation} and
\(\|\Phi_{M,N}\|\le\sqrt{1+\delta_{M,N}}\) give
\(\|V_H|\zeta_\alpha\rangle-|\vartheta_\alpha\rangle\|\le\eta_H+\sqrt{1+\delta_{M,N}}\,\eta_0\).
For any state \(|\xi\rangle\),
\[
 \|U_H|\xi\rangle-|\vartheta_\alpha\rangle\|
 \le\eta_{\mathrm{mix}}
 +\||\xi\rangle-|\zeta_\alpha\rangle\|
 +\|V_H|\zeta_\alpha\rangle-|\vartheta_\alpha\rangle\|,
\]
which is the claim; it does not require \(|\zeta_\alpha\rangle\) to have
unit norm. The mixer costs \(O(B_H^2)\) gates and the ground-state
unpreparation \(\widetilde O(B_H^3)\) gates, with \(O(B_H^2)\) ancillas.
\end{proof}

\paragraph{Register sizes and arithmetic}
\label{complexity}
The degree register has \(q_D=\lceil\log_2N\rceil\) qubits and the phase
register \(q=\lceil\log_2(2N)\rceil\). Each position register has \(m\)
qubits, the band register \(\lceil m/2\rceil\), and the candidate
registers \(Q_j,Q_k\) have \(m+2\) and \(m\) signed bits. The integers
\(\nu_n\), band boundaries, and squared radii use \(O(\log M+\log N)\)
bits, and the flags a constant number of qubits. Physical coordinates are
bounded by \(2hM=2\sqrt{2\pi M}\), so their integer parts need
\(O(\log M)\) bits; the phase \(n\theta\) needs angle precision
\(O(\epsilon/N)\), so \(O(\log N+\log M+\log(1/\epsilon))=O(B)\)
fractional bits suffice. Every arithmetic word therefore has \(O(B)\)
bits, and reversible arithmetic uses \(O(B^2)\) ancillas.

No step loops over \(n\), \(N\), bands, columns, or grid nodes: the
amplitude and phase come from the closed formula of
\Cref{qht-lemma-recurrence}, the band, column, and row loaders use closed
forms (\Cref{qht-lemma-prefix-implementation}), and \(\log(n!)\) uses
\Cref{qht-lemma-factorial-evaluation}. The construction applies to the
Fourier-compatible grid \(x_j=j\sqrt{2\pi/M}\), \(y_k=k\sqrt{2\pi/M}\);
we make no claim for arbitrary quadrature nodes.

\clearpage
\paragraph{Dependency graph for QHT correctness and complexity}
\label{qht-dependency-graph}

The graph groups the supporting results by the three formal stage
guarantees used in the proof of \Cref{thm:qht}. Arrows indicate
dependencies between the displayed groups. The shared sampling and
normalization estimates are \Cref{eq:source-2-2,qht-cor-circular-normalization}.
The ground-state construction uses the arithmetic routines in
\nameref{appendix:circular-arithmetic}
(Appendix~\ref{appendix:circular-implementation}) and
\Cref{thm:standard-amplitude-amplification}, together with the
uncomputation step indicated below.

\begin{figure}[H]
\centering
\begingroup
\hypersetup{linkcolor=black}
\begin{tikzpicture}[
  x=1cm,y=1cm,
  dep/.style={->,draw=black!60,line width=.5pt,rounded corners=2pt},
  reuse/.style={dep,dashed,draw=black!55},
  base/.style={draw,rounded corners=2pt,align=center,text width=4.35cm,
    inner xsep=4pt,inner ysep=5pt,minimum height=1.18cm,
    font=\fontsize{9}{10.8}\selectfont\hyphenpenalty10000\relax},
  result/.style={base,draw=blue!50!black,fill=blue!5},
  shared/.style={base,draw=teal!60!black,fill=teal!6},
  stage/.style={base,draw=orange!65!black,fill=orange!10,
    minimum height=1.65cm},
  target/.style={base,draw=blue!45!black,fill=blue!55!black,text=white,
    text width=15.1cm,minimum height=1.5cm,
    font=\fontsize{9}{11}\selectfont}
]
\node[font=\sffamily\bfseries\fontsize{9}{11}\selectfont,align=center]
  at (0,0) {CIRCULAR-MODE QUANTUM\\STATE PREPARATION};
\node[font=\sffamily\bfseries\fontsize{9}{11}\selectfont,align=center]
  at (5.4,0) {DEGREE\\ERASURE};
\node[font=\sffamily\bfseries\fontsize{9}{11}\selectfont,align=center]
  at (10.8,0) {HERMITE CONVERSION\\AND UNCOMPUTATION};

\node[result] (annular) at (0,-1.35)
  {\textbf{Annular preparation}\\
   \textbf{and target bound}\\
   \Cref{qht-lemma-radial-proposal,qht-lemma4a}\\
   Target evaluation: \Cref{qht-lemma-recurrence}};
\node[result] (compatibility) at (5.4,-1.35)
  {\textbf{Finite-grid compatibility}\\
   \Cref{qht-prop4}\\
   From \Cref{qht-lemma1,qht-lemma2,qht-lemma-rotations}};
\node[result] (conversion) at (10.8,-1.35)
  {\textbf{Sampled Hermite conversion}\\
   \Cref{qht-prop5}\\
   Sampling and normalization};

\node[result] (flagged) at (0,-3.65)
  {\textbf{Flagged correction}\\
   \textbf{and uncomputation}\\
   \Cref{prop:flagged-quantum-rejection-sampling}\\
   \Cref{qht-lemma-prep-correction,qht-lemma3}};
\node[result] (angular) at (5.4,-3.65)
  {\textbf{Angular-phase and erasure bounds}\\
   Lemmas~\ref{qht-lemma4b}
   \(\longrightarrow\) \ref{qht-lemma5}
   \(\longrightarrow\) \ref{qht-lemma6}\\
   Eigenphase error and QPE};
\node[result] (ground) at (10.8,-3.65)
  {\textbf{Ground-state preparation}\\
   \textbf{and uncomputation}\\
   \Cref{qht-lemma-ground-preparation}\\
   One-dimensional construction};

\node[result] (amplified) at (0,-6.0)
  {\textbf{Amplified preparation}\\
   \Cref{qht-lemma-prep-normalization}\\
   \Cref{qht-cor-circular-normalization}
   and \Cref{thm:standard-amplitude-amplification}};
\node[shared,text width=4.25cm] (compiler) at (8.1,-6.0)
  {\textbf{Fourier/shear compilation}\\
   \Cref{qht-lemma-fast-shear-circuits}\\
   Synthesis errors and resources};

\node[stage] (stage1) at (0,-8.55)
  {\textbf{Stage 1: circular-mode}\\
   \textbf{quantum state preparation}\\
   \Cref{qht-preparation}\\
   Algorithm~\ref{alg:prepare-circular}\\
   \(\widetilde O(B_C^3)\) gates,
   \(O(B_C^2)\) ancilla qubits};
\node[stage] (stage2) at (5.4,-8.55)
  {\textbf{Stage 2: degree erasure}\\
   \Cref{qht-stage-erasure}\\
   Algorithm~\ref{alg:erase-degree}\\
   \(\widetilde O(B_E^2\log N)\) gates,
   \(O(B_E^2)\) ancilla qubits};
\node[stage] (stage3) at (10.8,-8.55)
  {\textbf{Stage 3: Hermite conversion}\\
   \textbf{and uncomputation}\\
   \Cref{qht-stage-conversion}\\
   \(\widetilde O(B_H^3)\) gates,
   \(O(B_H^2)\) ancilla qubits};

\node[target] (theorem) at (5.4,-11.15)
  {{\color{white}\hypersetup{linkcolor=white}
   \textbf{Theorem~\ref{thm:qht}: QHT correctness and complexity}\\
   Algorithm~\ref{alg:qht-circ}: \(U_HU_EU_C\), with error \(\le\epsilon\).\\
   \(M=\Theta(N+\log(N/\epsilon))\),
   \(\widetilde O(B^3)\) gates, and \(O(B^2)\) ancilla qubits}};

\draw[dep] (annular.south) -- (flagged.north);
\draw[dep] (flagged.south) -- (amplified.north);
\draw[dep] (amplified.south) -- (stage1.north);
\draw[dep] (compatibility.south) -- (angular.north);
\draw[dep] (angular.south) -- (stage2.north);
\draw[dep] (compatibility.east) -- (conversion.west);
\draw[reuse] (flagged.east) -- (2.65,-3.65) -- (2.65,-4.85)
  -- (8.2,-4.85) -- (8.2,-3.65) -- (ground.west);
\node[fill=white,inner sep=1.5pt,font=\fontsize{8}{9.5}\selectfont]
  at (7.0,-4.85) {uncomputation step};
\draw[dep] (conversion.east) -- (13.35,-1.35)
  -- (13.35,-8.55) -- (stage3.east);
\draw[dep] (ground.south) -- (10.8,-4.85)
  -- (12.95,-4.85) -- (12.95,-7.35)
  -- (stage3.north east);
\draw[dep] (compiler.south west) -- (stage2.north east);
\draw[dep] (compiler.south east) -- (stage3.north west);
\draw[dep] (stage1.south) -- ([xshift=-5.4cm]theorem.north);
\draw[dep] (stage2.south) -- (theorem.north);
\draw[dep] (stage3.south) -- ([xshift=5.4cm]theorem.north);
\end{tikzpicture}
\endgroup

\vspace{2mm}
{\fontsize{8}{10}\selectfont
Blue: supporting results. Teal: shared compiler. Orange: formal stage
guarantees. The dashed arrow identifies the reused uncomputation
step from \Cref{qht-lemma3}.\par}
\caption{Stage dependencies for QHT correctness and complexity.
The final theorem combines the three stage guarantees and chooses
the grid and precision using
\Cref{eq:source-2-2,qht-lemma-rotations,eq:qht-stage-budgets}.
Shared sampling estimates and elementary arithmetic routines are not
drawn as separate nodes.}
\label{fig:qht-dependencies}
\end{figure}
\clearpage

\section{Position and Momentum Operators}\label{apx:ladder_operators}
The ladder identities \Cref{eq:source-3-2} follow from two standard facts
about Hermite functions: the three-term recurrence and a derivative
identity. Recall
\[
\psi_n(x)
=\frac{H_n(x)e^{-x^2/2}}{\pi^{1/4}\sqrt{2^n n!}},
\qquad
\sqrt{n+1}\,\psi_{n+1}(x)
=\sqrt2\,x\psi_n(x)-\sqrt n\,\psi_{n-1}(x).
\]
Differentiating and using \(H_n'=2nH_{n-1}\) gives
\begin{equation}
\partial_x\psi_n(x)=\sqrt{2n}\,\psi_{n-1}(x)-x\psi_n(x),
\qquad n\ge0,
\label{eq:source-3-1}
\end{equation}
with \(\psi_{-1}:=0\). Substituting into \Cref{eq:source-3-0b} and using
the recurrence,
\[
{}_A\langle x|a_A^\dagger|\psi_n\rangle_A
=\frac{x-\partial_x}{\sqrt2}\psi_n(x)
=\sqrt2\,x\psi_n(x)-\sqrt n\,\psi_{n-1}(x)
=\sqrt{n+1}\,\psi_{n+1}(x),
\]
and, since \(a_A=(\hat x_A+i\hat p_A)/\sqrt2\) acts as \((x+\partial_x)/\sqrt2\),
\[
{}_A\langle x|a_A|\psi_n\rangle_A
=\frac{x+\partial_x}{\sqrt2}\psi_n(x)
=\sqrt n\,\psi_{n-1}(x).
\]
These are the ladder identities \Cref{eq:source-3-2}, and the case
\(n=0\) gives \(a_A|\psi_0\rangle_A=0\). Consequently
\(a_Aa_A^\dagger|\psi_n\rangle_A=(n+1)|\psi_n\rangle_A\) and
\(a_A^\dagger a_A|\psi_n\rangle_A=n|\psi_n\rangle_A\) for all \(n\ge0\), so
\([a_A,a_A^\dagger]=I_A\) on the span of the Hermite states. The same
argument for mode \(B\) proves \Cref{eq:cartesian-commutators}, and on the
two-mode space each commutator acts as the identity on every Cartesian
Fock state \(|r,s\rangle_{AB}^{\mathrm{Fock}}\), hence on
\(\mathcal D_{\mathrm{Fock}}\).

\end{document}